\documentclass[11pt,a4paper]{article}
\pdfoutput=1
\usepackage[T1]{fontenc}
\usepackage{lmodern}
\usepackage[utf8]{inputenc}
\usepackage{amsmath,amssymb}
\usepackage[margin=2.5cm]{geometry}
\usepackage{booktabs}
\usepackage{cite}
\usepackage{xcolor}
\usepackage[colorlinks=true,linkcolor=blue,citecolor=blue,urlcolor=blue]{hyperref}

\usepackage{tikz}
\usetikzlibrary{positioning}
\usepackage{pgfplots}
\pgfplotsset{compat=1.18}
\definecolor{cvmblue}{HTML}{257DE0}
\definecolor{cvmorange}{HTML}{F47230}
\definecolor{cvmaqua}{HTML}{00B894}
\definecolor{cvmrampa}{HTML}{84B9F3}
\definecolor{cvmrampb}{HTML}{519CED}
\definecolor{cvmrampc}{HTML}{257DE0}
\definecolor{cvmrampd}{HTML}{1B64BE}
\definecolor{cvmrampe}{HTML}{0E3D7E}
\pgfplotsset{
  cvmplot/.style={width=7.7cm, height=6.1cm,
    tick label style={font=\footnotesize}, label style={font=\footnotesize},
    axis line style={draw=black!55, line width=0.4pt}, tick style={draw=black!55, line width=0.4pt}, tick align=outside,
    xtick pos=bottom, ytick pos=left,
    grid=major, major grid style={draw=black!10, line width=0.3pt},
    legend style={font=\footnotesize, draw=none, fill=white, fill opacity=0.85, text opacity=1}, legend cell align=left,
    every axis plot/.append style={line width=0.9pt}},
  cvmA/.style={only marks, mark=*, mark size=2.0pt, mark options={draw=white, fill=cvmblue, line width=0.25pt}},
  cvmB/.style={only marks, mark=square*, mark size=1.9pt, mark options={draw=white, fill=cvmorange, line width=0.25pt}},
  cvmC/.style={only marks, mark=diamond*, mark size=2.6pt, mark options={draw=white, fill=cvmorange, line width=0.25pt}},
  cvmD/.style={only marks, mark=triangle*, mark size=2.5pt, mark options={draw=white, fill=cvmaqua, line width=0.25pt}}}
\newcommand{\sqcluster}[2][0.3]{%
\begin{tikzpicture}[x={(#1cm,0cm)}, y={(0cm,#1cm)}, baseline={([yshift=-0.6ex]current bounding box.center)}]
  \foreach \xa/\ya in {#2} {\foreach \xb/\yb in {#2} {%
    \pgfmathtruncatemacro{\nn}{(\xa-\xb)*(\xa-\xb)+(\ya-\yb)*(\ya-\yb)}%
    \ifnum\nn=1 \draw[line width=0.5pt] (\xa,\ya)--(\xb,\yb);\fi}}
  \foreach \xa/\ya in {#2} {\fill (\xa,\ya) circle[radius=#1*4.2pt];}
\end{tikzpicture}}
\newcommand{\sqdiag}[2][0.3]{%
\begin{tikzpicture}[x={(#1cm,0cm)}, y={(0cm,#1cm)}, baseline={([yshift=-0.6ex]current bounding box.center)}]
  \foreach \xa/\ya [count=\i] in {#2} {\ifnum\i=1 \xdef\cvmfx{\xa}\xdef\cvmfy{\ya}\fi \xdef\cvmlx{\xa}\xdef\cvmly{\ya}}
  \draw[line width=0.4pt, densely dashed] (\cvmfx,\cvmfy)--(\cvmlx,\cvmly);
  \foreach \xa/\ya in {#2} {\fill (\xa,\ya) circle[radius=#1*4.2pt];}
\end{tikzpicture}}
\newcommand{\tricluster}[2][0.3]{%
\begin{tikzpicture}[x={(#1cm,0cm)}, y={(-0.5*#1cm,0.866025*#1cm)}, baseline={([yshift=-0.6ex]current bounding box.center)}]
  \foreach \xa/\ya in {#2} {\foreach \xb/\yb in {#2} {%
    \pgfmathtruncatemacro{\nn}{(\xa-\xb)*(\xa-\xb)-(\xa-\xb)*(\ya-\yb)+(\ya-\yb)*(\ya-\yb)}%
    \ifnum\nn=1 \draw[line width=0.5pt] (\xa,\ya)--(\xb,\yb);\fi}}
  \foreach \xa/\ya in {#2} {\fill (\xa,\ya) circle[radius=#1*4.2pt];}
\end{tikzpicture}}
\newcommand{\tridiag}[2][0.3]{%
\begin{tikzpicture}[x={(#1cm,0cm)}, y={(-0.5*#1cm,0.866025*#1cm)}, baseline={([yshift=-0.6ex]current bounding box.center)}]
  \foreach \xa/\ya [count=\i] in {#2} {\ifnum\i=1 \xdef\cvmfx{\xa}\xdef\cvmfy{\ya}\fi \xdef\cvmlx{\xa}\xdef\cvmly{\ya}}
  \draw[line width=0.4pt, densely dashed] (\cvmfx,\cvmfy)--(\cvmlx,\cvmly);
  \foreach \xa/\ya in {#2} {\fill (\xa,\ya) circle[radius=#1*4.2pt];}
\end{tikzpicture}}
\newcommand{\trilattice}[5]{%
\begin{tikzpicture}[x={(0.5cm,0cm)}, y={(-0.25cm,0.433013cm)}, baseline={(current bounding box.center)}]
  \begin{scope}
  \clip (#1-0.35,#3-0.35)--(#2+0.35,#3-0.35)--(#2+0.35,#4+0.35)--(#1-0.35,#4+0.35)--cycle;
  \foreach \k in {-9,...,9} {\draw[gray!45,line width=0.3pt] (-10,\k)--(10,\k) (\k,-10)--(\k,10) (\k-10,-10)--(\k+10,10);}
  \end{scope}
  \foreach \xa/\ya in {#5} {\foreach \xb/\yb in {#5} {%
    \pgfmathtruncatemacro{\nn}{(\xa-\xb)*(\xa-\xb)-(\xa-\xb)*(\ya-\yb)+(\ya-\yb)*(\ya-\yb)}%
    \ifnum\nn=1 \draw[line width=1.0pt] (\xa,\ya)--(\xb,\yb);\fi}}
  \foreach \xa/\ya in {#5} {\fill (\xa,\ya) circle[radius=2.0pt];}
\end{tikzpicture}}
\newcommand{\cubcluster}[2][0.5]{%
\begin{tikzpicture}[x={(#1cm,0cm)}, y={(0.48*#1cm,0.30*#1cm)}, z={(0cm,#1cm)}, baseline={([yshift=-0.6ex]current bounding box.center)}]
  \foreach \xa/\ya/\za in {#2} {\foreach \xb/\yb/\zb in {#2} {%
    \pgfmathtruncatemacro{\nn}{(\xa-\xb)*(\xa-\xb)+(\ya-\yb)*(\ya-\yb)+(\za-\zb)*(\za-\zb)}%
    \ifnum\nn=1 \draw[line width=0.4pt] (\xa,\ya,\za)--(\xb,\yb,\zb);\fi}}
  \foreach \xa/\ya/\za in {#2} {\fill (\xa,\ya,\za) circle[radius=#1*2.3pt];}
\end{tikzpicture}}

\newcommand{\bxi}{\boldsymbol{\xi}}
\newcommand{\bfeta}{\boldsymbol{\eta}}
\newcommand{\bth}{\boldsymbol{\theta}}
\newcommand{\D}{\mathbf{D}}
\newcommand{\cl}[1]{\bigl[\begin{smallmatrix}#1\end{smallmatrix}\bigr]}
\newcommand{\oo}{\circ}
\newcommand{\xx}{\cdot}

\title{A universal cluster variation solver in the Hadamard basis:\\
controlled accuracy for the Ising model in two and three dimensions}
\author{E.~V.~Votyakov\thanks{Independent researcher; e-mail: karaul@gmail.com}}
\date{}

\newcommand{\cvmtocappendix}{\renewcommand{\numberline}[1]{Appendix ##1.\enspace}}
\begin{document}
\maketitle

\begin{abstract}
The cluster variation method (CVM) improves on the pair approximation, but
each approximation has needed its own derivation and code. We describe one
algorithm and one open package, \texttt{cvm-bulk}, for any set of basic
clusters on the square, triangular and simple cubic lattices. Cluster
probabilities are parametrised through the Hadamard matrix by correlation
functions $\xi$, which make overlapping clusters consistent, and by cluster
effective fields $\eta$; equilibrium reads $\Delta\eta_\nu=-\beta v_\nu$.
Overlaps, M\"obius coefficients and types follow from the list of sites; the
equations are solved by Newton's method. Along the strips $2\times n$
($n\le11$, $8\times10^{5}$ unknowns) the pair correlations at the critical
point approach the exact ones as $1/n$, and the magnetisation exponent
brackets $1/8$ within $1.5\%$. On the simple cubic lattice isotropic sets of
20 and 23 sites ($2^{23}\approx8.4\times10^{6}$ configurations,
$3.5\times10^{5}$ unknowns) give the critical point within $0.5\%$ of Monte
Carlo. Everything ran on single cores of a laptop; the passes over
configurations parallelise trivially. New results: an overlap identity that
tells which sets work, and a map of the region inside the binodal where the
solution at a given density is lost, by a fold or at an edge of the domain of
probabilities at a finite field. For the strip $2\times4$ the metastable
structure is fully described: interfaces are expelled from the cluster, and
the approximation builds the lever rule itself; non-convergence of generalised
belief propagation there is physics. Against belief propagation (BP) with
loop-cluster corrections, the $2\times2$ plaquette, solved in closed form, is
3--5 times more accurate than BP corrected to weight ten between the Bethe and
exact critical points, and $2\times8$ two to three orders: the plaquette, not
the pair, should be the baseline.
\end{abstract}

\tableofcontents

\section{Introduction}

Lattice-gas models with lateral interactions are the working language of the
theory of adsorption and of elementary processes on surfaces. In the great
majority of applications the correlations between adsorbed particles are
treated in the quasi-chemical approximation (QCA), which keeps only the
direct correlations inside a nearest-neighbour pair
\cite{FowlerGuggenheim,Tovbin1990}. Its accuracy is limited: on the square
lattice the QCA critical temperature differs from Onsager's exact value
\cite{Onsager} by about 21\%.

The cluster variation method (CVM) of Kikuchi \cite{Kikuchi1951} is the natural
continuation of QCA: the pair is replaced by a larger basic cluster, and the
entropy is written as a combination of the entropies of the basic cluster and
of the subclusters along which basic clusters overlap. The method has been
used for decades, and large clusters have been treated before (see the review
\cite{Pelizzola2005}). The practical obstacle is that each approximation has
been built separately: its own set of cluster probabilities, its own
consistency constraints with Lagrange multipliers, its own program.

In Ref.~\cite{VT2022} a way around this obstacle was proposed for the Ising
model: cluster probabilities were expanded in correlation factors defined on
all subclusters of the basic cluster, which removes the Lagrange multipliers
and gives equations of the same form for any cluster size. With one program,
eleven coexistence curves for clusters from 4 to 16 sites were obtained on the
square lattice. The same algorithm was subsequently used for the metastable
states inside the binodal \cite{VT2023meta}, for the vapour--liquid interface
and its surface tension \cite{VT2023het,VT2023st}, and for the rates of
elementary surface processes \cite{VT2023kin}.

The description of cluster probabilities by multisite correlation functions
goes back to Sanchez and de Fontaine \cite{SdF1978}, who used it for the fcc
Ising model with clusters up to the double tetrahedron--octahedron. It
was generalised to $M$ components by Sanchez, Ducastelle and Gratias
\cite{SDG1984}, and Cenedese and Gratias \cite{CG1991} gave the single-site
basis a geometric interpretation. These two papers are theoretical: they
give the formalism---an orthogonal basis of cluster functions, the
equilibrium conditions as projections of the logarithms of the cluster
probabilities on this basis, the free energy---and contain no calculations.
The Hadamard structure of the matrices, the Helmert matrix and the fast
transforms are not mentioned in them. In practice the basis of
Ref.~\cite{SDG1984} became the standard basis of cluster expansions of alloy
energies. In alloy theory the paper is well known, but CVM calculations
there are done with a few standard approximations, each programmed for its
own cluster, without using the general formalism. The lack of a fast general
solver is felt there: correlation functions of the CVM are even approximated
by machine-learning models trained on solved cases instead of being computed
\cite{Thakur2022}. The review \cite{Pelizzola2005} does not use the general formalism either: there the
CVM is written in cluster probabilities with Lagrange multipliers and solved
by message passing or by variational algorithms. Together with the work of
Kikuchi \cite{Kikuchi1951}, Ref.~\cite{SDG1984} was the motivation for the
practical implementation of the CVM algorithm presented here. To the author's
knowledge, no program before it has treated several different
approximations at once: the program described here does so for arbitrary
basic clusters on the square, triangular and simple cubic lattices, in two
and three dimensions, with one set of equations.

The present paper is the first of a series intended to make this algorithm
usable by others. The work behind it began in the mid-1990s, when the author
first read about the CVM and set out to write one program for an arbitrary
basic cluster, and it has continued for more than thirty years.

The paper has two parts of equal weight, the method and the program. The
program is the open package \texttt{cvm-bulk}
(\url{https://github.com/karaul/cvm-bulk}), described in
Sec.~\ref{sec:package}. Its user gives a lattice and the basic clusters as
lists of sites. Orientations, overlaps, M\"obius coefficients, the types of
the correlation functions and the tables of the solver are then built
automatically, on the square, triangular and simple cubic lattices alike. The
critical point of a 12-site cluster takes about a second, and $8\times10^{5}$
unknowns are solved on one processor core. Every table of this paper and
every picture of a cluster is produced by a script of the package, which is
shipped together with its output. A reader who only wants to use the method
can go straight to Sec.~\ref{sec:package}.

Relative to Ref.~\cite{VT2022} the paper contains the following.
\begin{enumerate}
\item The matrix that connects the probabilities with the correlation
factors is shown to be the Hadamard matrix of Sylvester
(Sec.~\ref{sec:hadamard}). Both expansions are then Walsh--Hadamard
transforms.
\item The two expansions are treated on an equal footing
(Secs.~\ref{sec:hadamard}, \ref{sec:types}). The arithmetic factors $\xi$ are
the same on every cluster that contains a given subcluster. The geometric
factors $\eta$ are not: they depend on the cluster and on the position of the
subcluster inside it. This difference is what the whole construction rests on.
\item The equilibrium conditions are reduced to the single statement
$\Delta\eta_\nu=-\beta v_\nu$ (Sec.~\ref{sec:equil}).
\item The relation between approximations with different basic clusters is
made explicit (Sec.~\ref{sec:consistency}): effective fields set to zero give
the maximum-entropy extension of a small-cluster solution to a larger
cluster.
\item The Jacobian of the equations is analytic and is assembled from tables
fixed by the geometry, so that it never limits the calculation
(Sec.~\ref{sec:jacobian}); for the largest clusters the linear system is
solved without storing a matrix (Newton--Krylov), which brings $8\times10^{5}$
unknowns within reach of a single processor core.
\item On this basis a sequential procedure is formulated
(Sec.~\ref{sec:sequential}), in which the cluster grows until a prescribed
accuracy is reached.
\item Along the chain $2\times n$ the cluster length acts as a
finite-size scaling variable (Sec.~\ref{sec:scaling}), as was observed for
the zigzag series of Kikuchi and Brush \cite{KikuchiBrush1967,Pelizzola2005}.
Their strip series, for which the free energy is proved to decrease
monotonically to the exact one \cite{Schlijper1985}, is computed here up to
22 sites and the zigzag series up to 21: at the critical point
the deviations of the pair correlations from the exact solution decrease as
$1/n$ and the magnetisation as a power law whose exponent, $0.1215$ in the
variable $n$ and $0.127$ in the variable $(\beta J)_c-(\beta J)_c(n)$,
brackets the exact $1/8$; away from the critical point the convergence
is exponential with the exact correlation length. The effective fields of interior sites of a
cluster are found to coincide with the bare interaction parameters
(Sec.~\ref{sec:etascaling}), as they must in the exact solution.
\item The region inside the binodal in which the solution at a given density
is lost \cite{VT2023meta} is recomputed and its mechanism identified
(Sec.~\ref{sec:deg}): the branch that starts from a coexisting phase ends
either in a fold (a turning point) or at an edge of the domain of cluster
probabilities, reached at a finite distance and at a finite field; for the
strip $2\times4$ the whole metastable structure inside the binodal is
described (Sec.~\ref{sec:meta24}). For the regular sets this region lies below the critical
temperature and approaches it as the cluster grows; for an elongated cluster
taken in both orientations\footnote{Here and below a cluster ``in both
orientations'' means a set of two basic clusters: on the square lattice the
rectangles $m\times n$ and $n\times m$ (written $m\times n+n\times m$ in
Table~\ref{tab:degboth}), on the triangular lattice the triangles pointing up
and down. This is not a single rectangle with isotropy imposed on its
correlation functions: the types of subclusters are classified differently in
the two cases, and the results differ slightly.} it cuts the coexistence curve, which is what makes
such sets fail (Sec.~\ref{sec:which}).
\end{enumerate}
In the language of probabilistic graphical models the CVM is equivalent to
generalised belief propagation \cite{YFW2005,Pelizzola2005}; the algorithm
described here finds the fixed points of generalised belief propagation for
arbitrary regions, in the Hadamard parametrisation and by Newton's method
rather than by message passing. The dictionary between the two languages is
given in Sec.~\ref{sec:gbp}. In that language the region of degeneracy is the
place where no fixed point with positive beliefs exists: for the plaquette
approximation the messages diverge there, and the solution of the equations
continues with a negative probability of an unlike pair. We suggest this as
the origin of the non-positive quantities reported for generalised belief
propagation.

The closed-form solution available for the smallest closed cluster ($2\times2$
on the square lattice and its analogues on other lattices) is the subject of a
companion paper \cite{PaperII} (see also Ref.~\cite{VT2023alg}); the results needed here are quoted without
derivation. The vapour--liquid interface is not considered in this paper.

\section{Probabilities and correlation factors in the Hadamard basis}
\label{sec:hadamard}

\subsection{Notation}
\label{sec:notation}

Consider a cluster $\alpha$ of $n_\alpha$ lattice sites with Ising variables
$\sigma_k=\pm1$, $k=1,\dots,n_\alpha$ ($\sigma_k=+1$: site occupied, species
$A$; $\sigma_k=-1$: vacant, species $B$, in lattice-gas language). A
configuration is encoded by the integer
$\sigma=\sum_k b_k2^{k-1}$ with bits $b_k=(1-\sigma_k)/2$, so that
$0\le\sigma\le2^{n_\alpha}-1$. A subcluster of $\alpha$ is any subset
$s\subseteq\alpha$, including the empty set and $\alpha$ itself; it is encoded
in the same way by an integer $0\le s\le 2^{n_\alpha}-1$ whose $k$th bit
$s_k$ equals 1 if site $k$ belongs to the subcluster and 0 if it has been
summed over. (In Ref.~\cite{VT2022} the bits $s_k$ were introduced through the
auxiliary ``hat'' variables $\hat\sigma_k$.) The number of configurations and
the number of subclusters are both $2^{n_\alpha}$.

\subsection{Marginal probabilities and consistency of subclusters}
\label{sec:marginals}

Let $\theta_f(\sigma_f)$ be the probability of the state $\sigma_f$ of site
$f$, $\theta_{fg}(\sigma_f,\sigma_g)$ the probability of the states of a pair
of sites, $\theta_{fgh}(\sigma_f,\sigma_g,\sigma_h)$ that of a triple, and so
on. Summation over the states of a site removes this site from the cluster,
which gives a hierarchy of normalisation relations,
\begin{equation}
1=\sum_{\sigma_f}\theta_f(\sigma_f),\qquad
\theta_f(\sigma_f)=\sum_{\sigma_g}\theta_{fg}(\sigma_f,\sigma_g),\qquad
\theta_{fg}(\sigma_f,\sigma_g)=\sum_{\sigma_h}\theta_{fgh}(\sigma_f,\sigma_g,\sigma_h),
\qquad\dots
\label{eq:hier}
\end{equation}
On a uniform lattice the probabilities of a subcluster must not depend on the
position of the subcluster or on the larger cluster from which they have been
obtained by Eq.~\eqref{eq:hier}. This requirement is the \emph{consistency}
of the subcluster description, and it is the reason why separate versions of
the CVM, with their own explicit consistency equations, exist for every
lattice and every shape of the basic cluster. Consistency can be enforced in
two ways. In the first, the probabilities of the largest cluster are the
independent variables and the relations \eqref{eq:hier} are imposed through
Lagrange multipliers \cite{Kikuchi1951}. In the second, one passes to
variables in which Eq.~\eqref{eq:hier} holds identically. These variables are
constructed below site by site; the construction shows where the Hadamard
matrix comes from.

\subsection{From one site to a cluster: how the Hadamard matrix arises}
\label{sec:construction}

\paragraph{One site.} A site has two states, and its two probabilities are
subject to one normalisation condition, so one free parameter remains. Write
\begin{equation}
\renewcommand{\arraystretch}{1.4}
\theta_f(\sigma_f)=\tfrac12\bigl(1+\sigma_f\,\xi_f\bigr),
\qquad\text{i.e.}\qquad
\begin{pmatrix}\theta_f^{A}\\ \theta_f^{B}\end{pmatrix}
=\frac12\begin{pmatrix}1&1\\1&-1\end{pmatrix}
\begin{pmatrix}1\\ \xi_f\end{pmatrix}.
\label{eq:onesite}
\end{equation}
The normalisation $\theta_f^{A}+\theta_f^{B}=1$ holds for any $\xi_f$, and
\begin{equation}
\xi_f=\theta_f^{A}-\theta_f^{B}=\sum_{\sigma_f}\sigma_f\,\theta_f(\sigma_f)
=\langle\sigma_f\rangle
\label{eq:xione}
\end{equation}
is the magnetisation of the site.

\paragraph{Two sites.} The four probabilities of a pair must reproduce the
single-site probabilities of both sites, which are already expressed through
$\xi_f$ and $\xi_g$; one new parameter remains, and it enters with the
product of the two spins:
\begin{equation}
\theta_{fg}(\sigma_f,\sigma_g)=\frac1{2^{2}}
\bigl(1+\sigma_f\,\xi_f+\sigma_g\,\xi_g+\sigma_f\sigma_g\,\xi_{fg}\bigr),
\label{eq:twosites}
\end{equation}
or, with the states ordered according to the integer code of
Sec.~\ref{sec:notation},
\begin{equation}
\renewcommand{\arraystretch}{1.4}
\begin{pmatrix}\theta_{fg}^{AA}\\ \theta_{fg}^{BA}\\ \theta_{fg}^{AB}\\ \theta_{fg}^{BB}\end{pmatrix}
=\frac14
\begin{pmatrix}
1&\phantom{-}1&\phantom{-}1&\phantom{-}1\\
1&-1&\phantom{-}1&-1\\
1&\phantom{-}1&-1&-1\\
1&-1&-1&\phantom{-}1
\end{pmatrix}
\begin{pmatrix}1\\ \xi_f\\ \xi_g\\ \xi_{fg}\end{pmatrix}.
\label{eq:twomatrix}
\end{equation}
The relations \eqref{eq:hier} are again satisfied for any value of the new
parameter: the sum of Eq.~\eqref{eq:twosites} over $\sigma_g$ removes every
term that contains $\sigma_g$ and doubles the others, which gives back
Eq.~\eqref{eq:onesite}; e.g.\ $\theta_{fg}^{AA}+\theta_{fg}^{AB}=\theta_f^{A}$.
Inverting Eq.~\eqref{eq:twomatrix},
\begin{equation}
\xi_{fg}=\theta_{fg}^{AA}-\theta_{fg}^{AB}-\theta_{fg}^{BA}+\theta_{fg}^{BB}
=\sum_{\sigma_f,\sigma_g}\sigma_f\sigma_g\,\theta_{fg}(\sigma_f,\sigma_g)
=\langle\sigma_f\sigma_g\rangle ,
\label{eq:xitwo}
\end{equation}
so that the new parameter is the pair correlation function; for nearest
neighbours it determines the energy of the Ising model.

\paragraph{Three and more sites.} For a triple the single new parameter
appears as the last term,
\begin{equation}
\theta_{fgh}=\frac1{2^{3}}\bigl(1+\sigma_f\xi_f+\sigma_g\xi_g+\sigma_h\xi_h
+\sigma_f\sigma_g\xi_{fg}+\sigma_f\sigma_h\xi_{fh}+\sigma_g\sigma_h\xi_{gh}
+\sigma_f\sigma_g\sigma_h\,\xi_{fgh}\bigr),
\label{eq:threesites}
\end{equation}
and the procedure continues: every subcluster $s$ of a cluster contributes one
term, the product of the spins of its sites multiplied by its own correlation
function,
\begin{equation}
\theta_\alpha(\sigma)=\frac1{2^{n_\alpha}}\sum_{s\subseteq\alpha}
\Bigl[\prod_{k\in s}\sigma_k\Bigr]\xi(s),
\qquad
\xi(s)=\sum_{\sigma}\Bigl[\prod_{k\in s}\sigma_k\Bigr]\theta_\alpha(\sigma)
=\Bigl\langle\prod_{k\in s}\sigma_k\Bigr\rangle .
\label{eq:general}
\end{equation}
The number of terms, $2^{n_\alpha}$, equals the number of configurations, so
that Eq.~\eqref{eq:general} is a change of variables and not an
approximation.

\paragraph{The matrix.} The coefficient in Eq.~\eqref{eq:general} is
\begin{equation}
d_\alpha(\sigma,s)=\prod_{k\in s}\sigma_k=\prod_{k=1}^{n_\alpha}(-1)^{b_ks_k}.
\label{eq:d}
\end{equation}
Adding a site $n+1$ to a cluster of $n$ sites doubles both the list of
configurations (the new site is $A$ or $B$) and the list of subclusters (the
new site is absent or present). If the new site is absent from $s$ the
coefficient does not change; if it is present, the coefficient is multiplied
by $\sigma_{n+1}=\pm1$. Hence
\begin{equation}
\D_{n+1}=\begin{pmatrix}\D_n&\phantom{-}\D_n\\ \D_n&-\D_n\end{pmatrix}
=\mathbf H\otimes\D_n,\qquad \D_0=1,
\label{eq:sylvester}
\end{equation}
which is Sylvester's construction of the Hadamard matrices:
Eq.~\eqref{eq:onesite} contains $\D_1=\mathbf H$ and
Eq.~\eqref{eq:twomatrix} contains $\D_2=\mathbf H\otimes\mathbf H$. The
$2^{n_\alpha}\times2^{n_\alpha}$ matrix $\D_\alpha$ with elements
$d_\alpha(\sigma,s)$ is therefore the Sylvester--Hadamard matrix,
\begin{equation}
\D_\alpha=\mathbf{H}^{\otimes n_\alpha},\qquad
\mathbf{H}=\begin{pmatrix}1&1\\1&-1\end{pmatrix},\qquad
\D_\alpha^{T}=\D_\alpha,\qquad
\D_\alpha\D_\alpha^{T}=2^{n_\alpha}\mathbf{I},
\label{eq:H}
\end{equation}
and its columns are the Walsh functions on the configurations of the cluster.
For $M$ components the matrices of Refs.~\cite{SDG1984,CG1991} are built in
the same way, as tensor products of a single-site matrix; for $M=2$ they are
therefore Hadamard matrices, although this is not said there and the fast
transform is not used.
The orthogonality follows from $\sigma_k^2=1$: the product of two columns is
$d_\alpha(\sigma,s)\,d_\alpha(\sigma,s')=\prod_{k\in s\oplus s'}\sigma_k$,
where $s\oplus s'$ is the set of sites that belong to exactly one of the two
subclusters, and the sum of a product of spins over all configurations
vanishes unless the product is empty,
\begin{equation}
\frac1{2^{n_\alpha}}\sum_{\sigma}d_\alpha(\sigma,s)\,d_\alpha(\sigma,s')=\delta_{s,s'} .
\label{eq:orth}
\end{equation}
In particular, summing a column over $\sigma$ gives $2^{n_\alpha}$ for
$s=\emptyset$ and zero otherwise.

The construction does not rest on the site having two states. For a lattice
gas with $M$ states per site, $\mathbf H$ is replaced by an $M\times M$ matrix
with mutually orthogonal columns, the first of them constant, and
$\D_\alpha$ is again its Kronecker power. A convenient real choice is the
Helmert matrix, which for $M=2$ is $\mathbf H$
(Appendix~\ref{app:multi}).

\subsection{Arithmetic correlation factors}

Let $\theta_\alpha(\sigma)$ be the probability of configuration $\sigma$ of
the cluster. In matrix notation Eq.~\eqref{eq:general} takes a compact form.
The \emph{arithmetic correlation factor} of the subcluster $s$ is
the average of the product of its spins,
\begin{equation}
\xi_\alpha(s)=\sum_\sigma d_\alpha(\sigma,s)\,\theta_\alpha(\sigma)
=\Bigl\langle\prod_{k\in s}\sigma_k\Bigr\rangle,
\qquad
\bxi_\alpha=\D_\alpha^{T}\bth_\alpha ,
\label{eq:xi}
\end{equation}
and, by Eq.~\eqref{eq:H},
\begin{equation}
\bth_\alpha=\frac{1}{2^{n_\alpha}}\D_\alpha\bxi_\alpha .
\label{eq:theta}
\end{equation}
Normalisation is $\xi_\alpha(\emptyset)=1$; $\xi$ of a single site is the
magnetisation $m=\theta^A-\theta^B$.

The decisive property of $\xi$ is that it refers to the subcluster and not to
the cluster in which the subcluster is embedded. If $\gamma\subset\alpha$ and
$\theta_\gamma$ is the marginal of $\theta_\alpha$, then for every
$s\subseteq\gamma$
\begin{equation}
\xi_\gamma(s)=\xi_\alpha(s).
\label{eq:consist}
\end{equation}
Hence the marginal of a cluster is obtained by simply discarding the
components of $\bxi_\alpha$ whose subclusters do not fit into $\gamma$, and
the consistency of all overlapping clusters---the requirement that in the
conventional formulation of the CVM is imposed through Lagrange
multipliers---is satisfied identically once all clusters are built from one
common set of $\xi$.

\subsection{Geometric correlation factors (cluster effective fields)}

Any function of the configuration can be expanded in the columns of
$\D_\alpha$. Expanding the logarithm of the probability,
\begin{equation}
\ln\theta_\alpha(\sigma)=\sum_{s\subseteq\alpha}d_\alpha(\sigma,s)\,\eta_\alpha(s),
\qquad
\bfeta_\alpha=\frac{1}{2^{n_\alpha}}\D_\alpha^{T}\ln\bth_\alpha ,
\label{eq:eta}
\end{equation}
defines the \emph{geometric correlation factors} $\eta_\alpha(s)$: while $\xi$
is an arithmetic mean of spin products weighted with the probabilities,
$\eta$ is a signed arithmetic mean of log-probabilities, i.e.\ the logarithm
of a ratio of geometric means of the probabilities. Written out,
\begin{equation}
\theta_\alpha(\sigma)=\exp\Bigl[\eta_\alpha(\emptyset)
+\sum_{k}\eta_\alpha(k)\,\sigma_k
+\sum_{k<l}\eta_\alpha(kl)\,\sigma_k\sigma_l
+\sum_{k<l<p}\eta_\alpha(klp)\,\sigma_k\sigma_l\sigma_p+\dots\Bigr],
\label{eq:effH}
\end{equation}
so that $-\eta_\alpha(s)$ are the coupling constants of an effective
Hamiltonian of the isolated cluster which reproduces its probability
distribution exactly: $\eta_\alpha(k)$ is the effective field on site $k$,
$\eta_\alpha(kl)$ the effective pair coupling, and so on up to the
$n_\alpha$-spin coupling. We therefore also call $\eta$ the \emph{cluster
effective fields}.

In contrast to Eq.~\eqref{eq:consist}, $\eta$ is a property of the pair
(cluster, subcluster):
\begin{equation}
\eta_\gamma(s)\neq\eta_\alpha(s)\quad\text{in general},
\label{eq:noconsist}
\end{equation}
because summing Eq.~\eqref{eq:effH} over the sites outside $\gamma$
renormalises all couplings. Moreover, two subclusters of the same shape placed
differently inside one cluster have different $\eta$ (an example is given in
Sec.~\ref{sec:2x3}).

\subsection{Entropy of a cluster}

With Eqs.~\eqref{eq:theta}, \eqref{eq:eta} and the orthogonality
\eqref{eq:H}, the entropy of a cluster (in units of $k_{\rm B}$) is the scalar
product of the two sets of factors,
\begin{equation}
S_\alpha=-\sum_\sigma\theta_\alpha(\sigma)\ln\theta_\alpha(\sigma)
=-\frac{1}{2^{n_\alpha}}\bxi_\alpha^{T}\D_\alpha^{T}\D_\alpha\bfeta_\alpha
=-(\bxi_\alpha\cdot\bfeta_\alpha).
\label{eq:S}
\end{equation}
Its derivative is equally simple. Since
$\partial\theta_\alpha(\sigma)/\partial\xi_\alpha(s)=2^{-n_\alpha}d_\alpha(\sigma,s)$,
\begin{equation}
\frac{\partial S_\alpha}{\partial\xi_\alpha(s)}
=-\frac{1}{2^{n_\alpha}}\sum_\sigma d_\alpha(\sigma,s)\bigl[\ln\theta_\alpha(\sigma)+1\bigr]
=-\eta_\alpha(s)\qquad(s\neq\emptyset).
\label{eq:dS}
\end{equation}
Thus $\xi$ and $-\eta$ are conjugate variables with respect to the cluster
entropy. Note the sign: in Ref.~\cite{VT2022} the symbol $S$ denoted the sum
$\sum_\sigma\theta\ln\theta$ without the minus sign; here $S$ is the entropy with
its physical sign throughout.

\section{Types of subclusters}
\label{sec:types}

On a homogeneous lattice, subclusters that are mapped onto each other by
lattice translations and by the point symmetry of the lattice have equal
$\xi$. We call such an equivalence class a \emph{type} $\nu$; a type is
specified by the number of sites and their mutual arrangement. The
independent variables of the problem are the $\xi_\nu$, one per type that fits
into the basic cluster, with $\xi_0\equiv1$ for the empty type.

For a cluster $\beta$ let $\nu(\beta)$ denote the set of placements of type
$\nu$ in $\beta$ and $w^\beta_\nu=|\nu(\beta)|$ their number. For the
$2\times2$ cluster there are six types: empty ($w=1$), site (4),
nearest-neighbour pair (4), diagonal pair (2), triple (4) and the full square
(1); hence five unknowns. For the $2\times3$ cluster there are 20 types
(Table~1 of Ref.~\cite{VT2022}) and 19 unknowns, while the number of
configurations is 64. For the $4\times4$ cluster the number of types reaches
7625 at $2^{16}$ configurations (Table~\ref{tab:bc}).

The classification of subclusters into types, and the tables that scatter the
$\xi_\nu$ into the regular arrays $\xi_\beta(s)$, depend only on the geometry
of the cluster. They are constructed once per cluster and stored.

In terms of types, Eq.~\eqref{eq:S} reads
\begin{equation}
S_\beta=-\sum_{\nu}\xi_\nu\sum_{p\in\nu(\beta)}\eta_\beta(p),
\label{eq:Stypes}
\end{equation}
where the inner sum cannot in general be replaced by
$w^\beta_\nu\eta^\beta_\nu$, because of Eq.~\eqref{eq:noconsist}: placements
related by a symmetry of the cluster $\beta$ itself have equal $\eta_\beta$,
but placements of one type that are not related by such a symmetry do not.

\section{Geometry: lattices, groups, types}
\label{sec:geometry}
Everything that depends on the lattice is collected in one object, which
gives the solver four things: the canonical form of a subcluster, the list
of clusters with their coefficients, the origin, and one pair of nearest
neighbours for each direction of the lattice. This section describes how
they are built from the list of sites of the basic clusters.

\subsection{Lattices and point groups}
A site is a tuple of $d$ integers, and the translations of the lattice are
the integer shifts of the coordinates. On the square ($d=2$) and simple cubic
($d=3$) lattices the bonds run along the $d$ unit vectors, and the operations
of the point group are the signed permutations of the coordinates. The
triangular lattice is the square lattice with one diagonal added, with the
bonds along $(1,0)$, $(0,1)$ and $(1,1)$; its group is described in
Sec.~\ref{sec:tri}. In all cases an operation is an integer $d\times d$
matrix, and a group is given by its name or by an explicit list of matrices,
for example the stabiliser of a cluster. The groups used in this paper are
listed in Table~\ref{tab:groups}.

\begin{table}[ht]
\centering
\caption{Lattices, point groups (order in parentheses) and sum rules per
site: sites, bonds, elementary cells (plaquettes; on the triangular lattice,
elementary triangles).}
\label{tab:groups}
\begin{tabular}{lcllc}
\toprule
Lattice & $z$ & full group & subgroups used & sum rules \\
\midrule
square & 4 & $D_4$ (8) & $D_2$ (4): reflections in the axes; & $(1,2,1)$ \\
 & & & $D_{2d}$ (4): reflections in the diagonals & \\
triangular & 6 & $D_6$ (12) & $D_3$ (6): triangle of one orientation; & $(1,3,2)$ \\
 & & & $C_2$ (2): parallelogram & \\
simple cubic & 6 & $O_h$ (48) & $D_{4h}$ (16): operations that keep the $z$ axis & $(1,3,3)$ \\
\bottomrule
\end{tabular}
\end{table}

\subsection{An approximation: basic clusters and their orientations}
An approximation is specified by a list of basic clusters, each a list of
sites, and by the group of the lattice. The group plays two roles, which
should be distinguished. First, it decides which clusters are basic: a
cluster may be taken \emph{in all orientations}, that is, together with all
its images under the group, or \emph{in one orientation}, as it is given.
Second, it decides which subclusters are counted as one type
(Sec.~\ref{sec:types}): subclusters that are mapped onto each other by a
translation or by an operation of the group share one correlation factor.

\begin{figure}[ht]
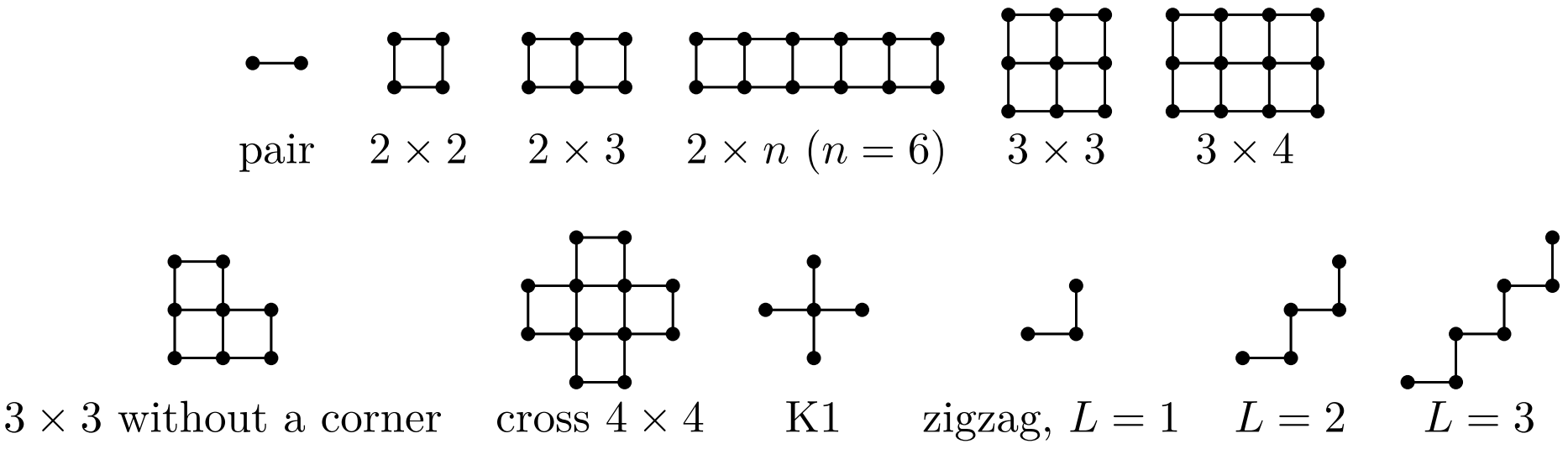

\centering
\begin{tabular}{cccccc}
\sqcluster[0.38]{0/0,1/0} & \sqcluster[0.38]{0/0,0/1,1/0,1/1} & \sqcluster[0.38]{0/0,0/1,1/0,1/1,2/0,2/1} & \sqcluster[0.38]{0/0,0/1,1/0,1/1,2/0,2/1,3/0,3/1,4/0,4/1,5/0,5/1} & \sqcluster[0.38]{0/0,0/1,0/2,1/0,1/1,1/2,2/0,2/1,2/2} & \sqcluster[0.38]{0/0,0/1,0/2,1/0,1/1,1/2,2/0,2/1,2/2,3/0,3/1,3/2} \\[6pt]
{\small pair} & {\small $2\times2$} & {\small $2\times3$} & {\small $2\times n$ ($n=6$)} & {\small $3\times3$} & {\small $3\times4$}
\end{tabular}

\vspace{10pt}
\begin{tabular}{cccccc}
\sqcluster[0.38]{0/0,0/1,0/2,1/0,1/1,1/2,2/0,2/1} & \sqcluster[0.38]{0/1,0/2,1/0,1/1,1/2,1/3,2/0,2/1,2/2,2/3,3/1,3/2} & \sqcluster[0.38]{0/1,1/0,1/1,1/2,2/1} & \sqcluster[0.38]{0/0,1/0,1/1} & \sqcluster[0.38]{0/0,1/0,1/1,2/1,2/2} & \sqcluster[0.38]{0/0,1/0,1/1,2/1,2/2,3/2,3/3} \\[6pt]
{\small $3\times3$ without a corner} & {\small cross $4\times4$} & {\small K1} & {\small zigzag, $L=1$} & {\small $L=2$} & {\small $L=3$}
\end{tabular}
\caption{Basic clusters on the square lattice used in this paper. Strips and rectangles are taken in one
orientation, compact clusters in all orientations; the zigzag of $2L+1$ sites (series B of
Ref.~\cite{KikuchiBrush1967}) is taken along one diagonal in its two phases. The pictures are drawn from the lists
of sites that define the clusters in the package.}
\label{fig:sqclusters}
\end{figure}

Compact clusters are taken in all orientations with the full group. Elongated
clusters are taken in one orientation; taking them in all orientations ruins
the approximation (Secs.~\ref{sec:which} and~\ref{sec:deg}). For the strips
and rectangles on the square lattice the types are nevertheless formed with
the full group $D_4$, so that the two directions of the bonds have one
correlation factor; this adds a condition to the approximation of one
orientation, whose effect is in the fifth digit of the critical point
(Sec.~\ref{sec:which}). For the zigzag along a diagonal the group is $D_{2d}$,
for the 18-site cluster on the simple cubic lattice $D_{4h}$, and for the
strips and the large triangles on the triangular lattice $C_2$ and $D_3$;
in these cases the approximation is anisotropic. The basic clusters used on
the three lattices are shown in Figs.~\ref{fig:sqclusters},
\ref{fig:triclusters} and \ref{fig:scclusters}.

\subsection{Overlaps and M\"obius coefficients for an arbitrary set}
The entropy \eqref{eq:scvm} needs the clusters along which the basic clusters
overlap and their coefficients. For an arbitrary set they are found as
follows \cite{An1988,Morita1957}. Every known cluster is intersected with all
translations of the basic clusters; new intersections are added until the
list stops growing (closure under intersection). The clusters are then taken
from the larger to the smaller ones, and
\begin{equation}
a_\alpha=1-\sum_{\beta\supset\alpha}q_{\beta\alpha}\,a_\beta ,
\label{eq:mobius}
\end{equation}
where $q_{\beta\alpha}$ is the number of translations of the cluster $\beta$
that contain $\alpha$; every cluster is thereby counted once. Clusters with
$a_\alpha=0$ are dropped, clusters equivalent under the group are merged,
and their coefficients are added. The result is a short list: four lines for
a rectangle [Eq.~\eqref{eq:a}], five for the cross $4\times4$, 33 for the
four cubes of Sec.~\ref{sec:sc}. For the star K1 on the square lattice the
recursion gives $a=-1$ for the two kinds of pairs it contains and $a=4$ for
the site; for K1 with the square, $a=-1$ for the corner triple and $a=+1$ for
the pair of nearest neighbours. The formulas of all sets are collected in
Appendix~\ref{app:entropy}, and a relation between the formulas of different
sets is given in Sec.~\ref{sec:which}.

\paragraph{Sum rules.} The coefficients are checked by counting per lattice
site: $\sum_\alpha a_\alpha N(\alpha)$ must be 1 when $N$ is the number of
sites of a cluster, $z/2$ when it is the number of its bonds, and the number
of elementary cells per site when it is the number of its cells
(Table~\ref{tab:groups}). The first two rules are the counting property
\eqref{eq:count} and hold for every set. The third is a diagnostic: it is
violated when no cluster of the set contains an elementary cell, as for the
star taken alone (0 instead of 1 on the square lattice and instead of 3 on
the cubic one) and for the elementary triangle in one orientation (1 instead
of 2).

\subsection{Types and tables}
A subcluster and a configuration of a cluster of $n$ sites are coded by the
same integer: bit $k$ refers to site $k$. For every cluster of the list and
every one of its $2^n$ masks the subcluster is brought to a canonical form
(the smallest image under the operations of the group, after a shift to the
corner), and the number of its type is looked up in a dictionary. The
dictionary is common to all clusters. This is what makes the consistency of
overlapping clusters automatic: a subcluster has one correlation factor
wherever it is placed, and no Lagrange multipliers are needed. Type 0 is the
empty set ($\xi_0=1$), type 1 the site, and the next types are the pairs of
nearest neighbours, one for each direction of the bonds not related by the
group. The output is a table $t_\alpha[s]$ for every cluster, which scatters
the $\xi_\nu$ into the array of $2^n$ correlation factors of the cluster.
When the largest extent $L$ of the clusters satisfies $L^d\le64$, the
canonical forms are computed for all masks at once as integer codes on a
grid; otherwise the subclusters are enumerated one by one.

\subsection{Structure of the calculation}
\begin{figure}[ht]
\centering
\begin{tikzpicture}[>=stealth, node distance=5mm,
  box/.style={draw, rounded corners=2pt, align=left, text width=10.6cm, inner sep=5pt, font=\small}]
\node[box] (a) {\textbf{1. Geometry.} Lists of sites of the basic clusters and the group of the lattice
  $\to$ closure under intersection, M\"obius coefficients $a_\alpha$, sum rules.};
\node[box, below=of a] (b) {\textbf{2. Types.} Canonical form of every subcluster, common dictionary
  $\to$ tables $t_\alpha[s]$, number of unknowns.};
\node[box, below=of b] (c) {\textbf{3. Equations at a point $(\beta J,h)$.} For every cluster:
  $\theta_\alpha=\mathrm{H}\,\xi[t_\alpha]/2^{n}$; $\eta_\alpha=\mathrm{H}\ln\theta_\alpha/2^{n}$;
  $\Delta\eta_\nu$ collected with the weights $a_\alpha$; residual $\Delta\eta_\nu+\beta v_\nu$;
  $\beta f=\Delta\eta_0$.};
\node[box, below=of c] (d) {\textbf{4. Newton step.} Jacobian as a matrix or as an operator
  (conjugate gradients); the step is shortened until all probabilities are positive.};
\node[box, below=of d] (e) {\textbf{5. Path in the parameters.} Continuation in $\beta J$ or $h$;
  fixed magnetisation; critical point as the zero of $h/m$; enlargement of the cluster.};
\draw[->] (a) -- (b); \draw[->] (b) -- (c); \draw[->] (c) -- (d); \draw[->] (d) -- (e);
\draw[->] (d.east) -- ++(0.6,0) |- (c.east);
\draw[->] (e.west) -- ++(-0.6,0) |- (c.west);
\end{tikzpicture}
\caption{Structure of the calculation. $\mathrm{H}$ is the fast Walsh--Hadamard transform. Stages 1 and 2 are done
once for a set of basic clusters; stage 3 is repeated inside the Newton iterations (stage 4), and these are repeated
along the path in the parameters (stage 5).}
\label{fig:flow}
\end{figure}
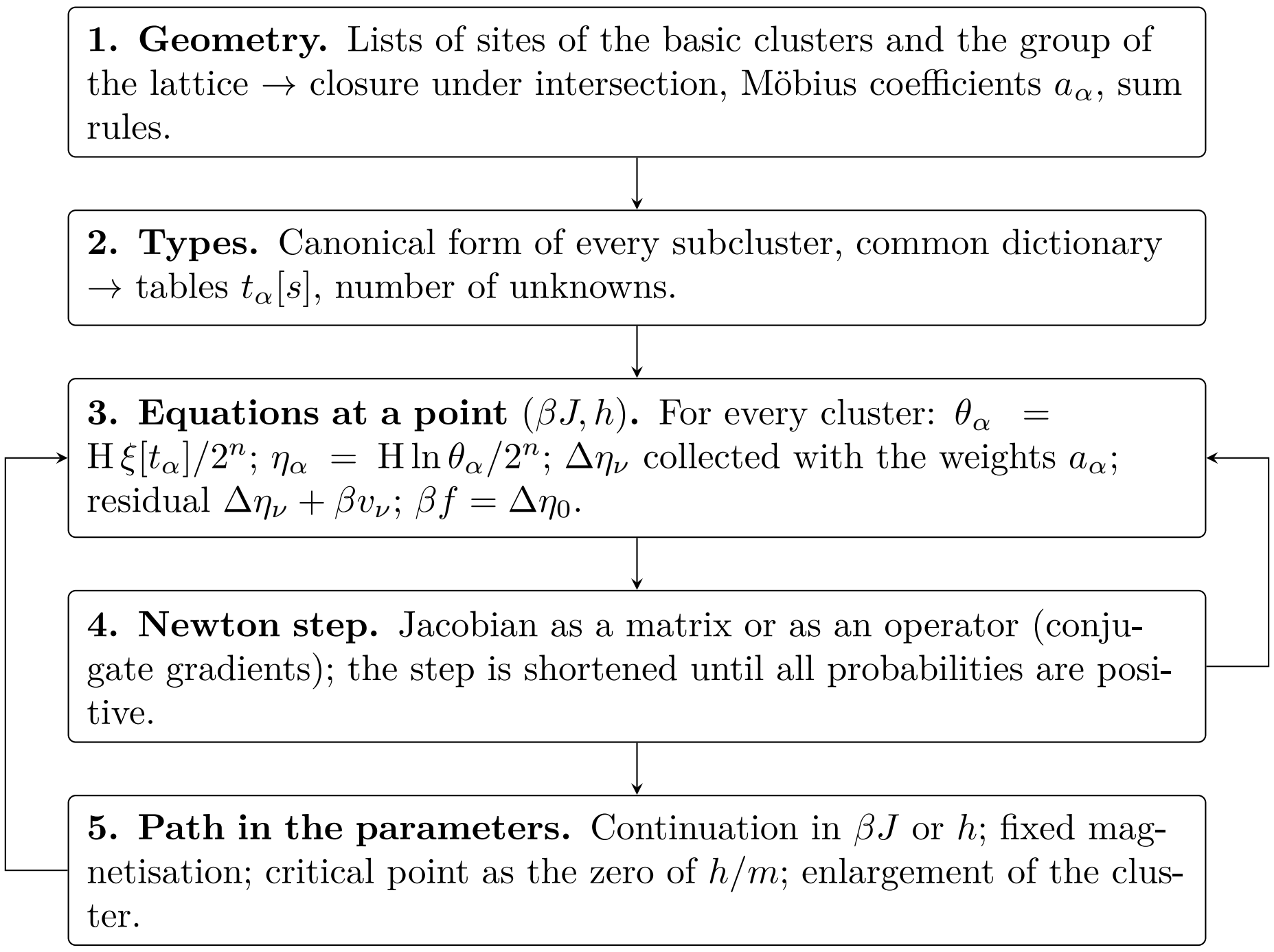

The calculation is a chain of five stages (Fig.~\ref{fig:flow}). The first
two are done once for a given set of basic clusters; the others are repeated
at every point $(\beta J,h)$. The cost of the geometry is negligible: the
closure and the recursion \eqref{eq:mobius} enumerate shifts, and the tables
need $2^n$ canonical forms per cluster. One evaluation of the equations
costs $n2^n$ operations per cluster (Sec.~\ref{sec:sequential}).

\section{Free energy and equilibrium conditions}
\label{sec:equil}

\subsection{CVM entropy}
\label{sec:cvmentropy}

In the CVM with basic cluster $\alpha$ the entropy per lattice site is
\begin{equation}
s=\sum_{\beta\le\alpha}a_\beta S_\beta ,
\label{eq:scvm}
\end{equation}
where the sum runs over the basic cluster and the subclusters along which
basic clusters overlap, and the integer coefficients $a_\beta$ ensure that
every subcluster is counted once. For the rectangular cluster $m\times n$ on
the square lattice \cite{VT2022}
\begin{equation}
a_{m\times n}=a_{(m-1)\times(n-1)}=1,\qquad
a_{(m-1)\times n}=a_{m\times(n-1)}=-1,
\label{eq:a}
\end{equation}
and all other coefficients vanish ($2\times2$ gives Kikuchi's square
approximation, and the degenerate case $2\times1$ gives QCA). The counting
property of the coefficients can be stated as
\begin{equation}
\sum_{\beta\le\alpha}a_\beta w^\beta_\nu=N_\nu ,
\label{eq:count}
\end{equation}
where $N_\nu$ is the number of subclusters of type $\nu$ per lattice site:
$N_1=1$ for sites and $N_2=z/2$ for nearest-neighbour pairs ($z=4$).

Substituting Eq.~\eqref{eq:Stypes} into Eq.~\eqref{eq:scvm},
\begin{equation}
s=-\sum_{\nu}\xi_\nu\,\Delta\eta_\nu,\qquad
\Delta\eta_\nu=\sum_{\beta\le\alpha}a_\beta\sum_{p\in\nu(\beta)}\eta_\beta(p).
\label{eq:Deta}
\end{equation}
The quantity $\Delta\eta_\nu$ collects the effective fields of type $\nu$ from
all overlapping clusters, with the same signs with which their entropies enter
Eq.~\eqref{eq:scvm}. For example, for $\alpha=2\times3$ it contains the
contributions of $2\times3$ and $1\times2$ with the plus sign and those of
$2\times2$ and $1\times3$ with the minus sign.

\subsection{Energy}

The energy per site is a linear function of the correlation factors,
\begin{equation}
e=\sum_\nu v_\nu\xi_\nu ,\qquad v_\nu=\frac{\partial e}{\partial\xi_\nu},
\label{eq:e}
\end{equation}
where $v_\nu$ is the interaction parameter conjugate to type $\nu$; it
vanishes for all types that are larger than the range of the interactions.
For the Ising model with the Hamiltonian
$H=-J\sum_{\langle fg\rangle}\sigma_f\sigma_g-h\sum_f\sigma_f$,
\begin{equation}
v_1=-h,\qquad v_2=-\frac{z}{2}J,\qquad v_\nu=0\ \text{otherwise}.
\label{eq:vIsing}
\end{equation}
In the lattice-gas language of Ref.~\cite{VT2023meta} a site is occupied by a
particle A (spin up) or B (spin down, or a vacancy). The number densities are
$\theta_A=(1+m)/2$ and $\theta_B=(1-m)/2$, the probability of an unlike pair
of neighbours is $\theta_{AB}=(1-\xi_2)/4$, and the temperature enters
through $a=e^{-2\beta J}$ and $\tau=T/T_c=\beta_c/\beta$. If
$\varepsilon_{ij}$ is the energy gained by a pair $ij$ of nearest neighbours
and $\mu_i$ are the chemical potentials, then
\begin{equation}
J=\frac{\varepsilon_{AA}+\varepsilon_{BB}-2\varepsilon_{AB}}{4},\qquad
h=\frac{\mu_A-\mu_B}{2}+\frac{z}{4}\,(\varepsilon_{AA}-\varepsilon_{BB}) ;
\label{eq:dictionary}
\end{equation}
the choice $\varepsilon_{AA}=\varepsilon_{BB}=-\varepsilon_{AB}=J$ of that
paper is the Ising model itself. For a one-component lattice gas with the
attraction $\varepsilon$ between neighbouring particles (B is a vacancy)
$J=\varepsilon/4$ and $h=\mu/2+zJ$: the coexistence line $h=0$ is
$\mu=-z\varepsilon/2$, and the isotherm $h(m)$ is the isotherm
$\mu(\theta_A)$ of the layer.
Longer-range pair interactions and many-body interactions only add non-zero
$v_\nu$ for the corresponding types.

\subsection{Equilibrium}

The free energy per site is
\begin{equation}
\beta f=\beta e-s=\sum_\nu\xi_\nu\bigl[\beta v_\nu+\Delta\eta_\nu\bigr].
\label{eq:f}
\end{equation}
Differentiating with respect to $\xi_\nu$, $\nu\neq0$, and using
Eq.~\eqref{eq:dS} for every cluster in Eq.~\eqref{eq:scvm} gives
$\partial s/\partial\xi_\nu=-\Delta\eta_\nu$, and therefore the equilibrium
conditions
\begin{equation}
\boxed{\;\Delta\eta_\nu=-\beta v_\nu\;}\qquad\text{for every type }\nu\neq0 .
\label{eq:eq}
\end{equation}
For the Ising model,
\begin{equation}
\Delta\eta_1=\beta h,\qquad
\Delta\eta_2=\frac{z}{2}\,\beta J,\qquad
\Delta\eta_\nu=0\quad\text{for all other types.}
\label{eq:eqIsing}
\end{equation}
At equilibrium all terms of Eq.~\eqref{eq:f} with $\nu\neq0$ vanish, and the
free energy is given by the single remaining term,
\begin{equation}
\beta f=\Delta\eta_0=\sum_{\beta\le\alpha}a_\beta\,\eta_\beta(\emptyset).
\label{eq:f0}
\end{equation}
In the formalism of Ref.~\cite{SDG1984} the same conditions and the same
free energy appear in general form, as M\"obius-weighted projections of
$\ln\rho_\beta$ on the orthogonal basis (Eqs.~(40), (41), (49) and (50)
there), and $\ln\rho_\alpha$ is interpreted as the effective Hamiltonian of
the cluster in the mean field of the crystal (Sec.~4 there). What is added
here is the working form: the geometric factors $\eta$ as Walsh--Hadamard
transforms of the logarithms of the probabilities, their dependence on the
cluster and on the position of the subcluster in it, and the solution of
Eq.~\eqref{eq:eq} with a fast analytic Jacobian (Sec.~\ref{sec:jacobian}).

Equations~\eqref{eq:eq} contain the whole physics of the approximation in a
form that does not depend on the cluster: the net effective field of every
type, summed over the overlapping clusters, equals the bare interaction of
that type. Net effective fields of all types beyond the range of the
interaction vanish, but the individual $\eta_\beta(p)$ entering them do not.
This is how short-range interactions generate long-range correlations inside
the cluster.

\subsection{Why the equations are not trivial}

Equation~\eqref{eq:eq} is linear in $\eta$, and one might try to solve it by
assigning to every placement the same value $\eta_\beta(p)=-\beta v_\nu/N_\nu$;
by Eq.~\eqref{eq:count} this satisfies Eq.~\eqref{eq:eq}. But the
$\eta_\beta$ of different clusters are not independent variables: all of them
are functions of the same set $\{\xi_\nu\}$ through Eqs.~\eqref{eq:theta} and
\eqref{eq:eta}, and the assignment above is incompatible with
Eq.~\eqref{eq:consist}. The number of unknowns $\xi_\nu$ equals the number of
equations \eqref{eq:eq}, and the system is nonlinear in $\xi$.

\section{Examples on the square lattice}
\label{sec:examples}

The examples of this section and of the next one are given for the square
lattice. It was the main lattice in the development of the method and of the
package: the algorithm was debugged on it, and most of the illustrations of
the paper refer to it. Neither the algorithm nor the structure of the package
is tied to the square lattice. A lattice enters only through its sites, its
bonds and its point group (Sec.~\ref{sec:geometry}), and other lattices and
other dimensions are treated by the same code; the triangular and the simple
cubic lattices are considered in Secs.~\ref{sec:tri} and~\ref{sec:sc}. The
only limitation is memory, which is set by the number of configurations of
the basic cluster.

\subsection{The $2\times2$ cluster}
\label{sec:2x2}

Number the sites of the square $\cl{1&2\\3&4}$. The types that do not fit
into any overlap cluster (pair or site) are the diagonal pair, the triple and
the full square. All placements of each of these types are related by the
symmetry of the square, so Eq.~\eqref{eq:eqIsing} gives for them
\begin{equation}
\eta_{2\times2}\cl{\oo&\xx\\ \xx&\oo}=0,\qquad
\eta_{2\times2}\cl{\oo&\oo\\ \oo&\xx}=0,\qquad
\eta_{2\times2}\cl{\oo&\oo\\ \oo&\oo}=0 .
\label{eq:2x2zero}
\end{equation}
The equilibrium probability of the square therefore has the form of an Ising
weight with an effective field and an effective nearest-neighbour coupling
only,
\begin{equation}
\theta_{2\times2}(\sigma)=\exp\Bigl[\eta^{\square}_0
+\eta^{\square}_1\sum_{k=1}^{4}\sigma_k
+\eta^{\square}_2\,(\sigma_1\sigma_2+\sigma_3\sigma_4+\sigma_1\sigma_3+\sigma_2\sigma_4)\Bigr].
\label{eq:sq}
\end{equation}
The two remaining conditions of Eq.~\eqref{eq:eqIsing} relate
$\eta^{\square}_{1,2}$ to the effective fields of the pair ($\eta^{p}$) and of
the site ($\eta^{s}$):
\begin{equation}
4\eta^{\square}_2-2\eta^{p}_2=2\beta J,\qquad
4\eta^{\square}_1-4\eta^{p}_1+\eta^{s}_1=\beta h .
\label{eq:sqcond}
\end{equation}
Eliminating $\eta^{\square}_{1,2}$ from Eq.~\eqref{eq:sq} and recognising the
expansions \eqref{eq:effH} of the pair and site probabilities, one obtains the
factorisation of the square into its pairs and sites,
\begin{equation}
\theta_{2\times2}(\sigma_1\sigma_2\sigma_3\sigma_4)=C\,
\frac{\bigl[\theta_p(\sigma_1\sigma_2)\theta_p(\sigma_3\sigma_4)
\theta_p(\sigma_1\sigma_3)\theta_p(\sigma_2\sigma_4)\bigr]^{1/2}}
{\bigl[\theta_s(\sigma_1)\theta_s(\sigma_2)\theta_s(\sigma_3)\theta_s(\sigma_4)\bigr]^{1/4}}
\exp\Bigl[\frac{\beta J}{2}\sum_{\langle kl\rangle}\sigma_k\sigma_l
+\frac{\beta h}{4}\sum_k\sigma_k\Bigr],
\label{eq:sqfact}
\end{equation}
where, by Eq.~\eqref{eq:f0}, the constant is $C=e^{\beta f}$. This is the starting point of the
closed-form solution of the $2\times2$ approximation; that solution, its
analogues for other lattices and the derivation of QCA as the limit of an
infinitely long ring are given in Ref.~\cite{PaperII} and are not repeated
here.

\subsection{The $2\times3$ cluster}
\label{sec:2x3}

For the cluster $\cl{1&2&3\\4&5&6}$ the overlap clusters are the two
$2\times2$ squares, the row $1\times3$ and the pair $1\times2$. Twelve of the
nineteen non-empty types have the whole $2\times3$ rectangle as their bounding
box (for instance $\cl{\oo&\xx&\xx\\ \xx&\xx&\oo}$,
$\cl{\oo&\xx&\oo\\ \xx&\oo&\xx}$ and all types with five or six sites). They
fit into no overlap cluster, their placements are related by the reflections
of the rectangle, and Eq.~\eqref{eq:eqIsing} gives
\begin{equation}
\eta_{2\times3}(s)=0\quad\text{for every $s$ whose bounding box is the whole cluster.}
\label{eq:2x3zero}
\end{equation}
This statement is general: for any rectangular basic cluster, the effective
fields of all subclusters that span the whole cluster vanish at equilibrium,
provided the interactions themselves fit into the overlap clusters.

The seven remaining types (site; nearest-neighbour pair; diagonal pair; the
pair $\cl{\oo&\xx&\oo}$; the triple $\cl{\oo&\oo\\ \oo&\xx}$; the row triple
$\cl{\oo&\oo&\oo}$; the square) have non-zero effective fields, and these are
position dependent. For example, the single-site fields at a corner and in
the middle of the long side,
\begin{equation}
\eta_{2\times3}\cl{\oo&\xx&\xx\\ \xx&\xx&\xx}\neq
\eta_{2\times3}\cl{\xx&\oo&\xx\\ \xx&\xx&\xx},
\label{eq:corner}
\end{equation}
are different although $\xi_1$ is the same at both sites, and the same holds
for the vertical pair at the edge and in the middle. For this reason no
compact factorisation of the type \eqref{eq:sqfact} exists for clusters larger
than $2\times2$, and the equations are solved numerically
(Sec.~\ref{sec:numerics}).

\subsection{Non-rectangular basic clusters}

The formalism does not require the basic cluster to be a rectangle. An
example is the approximation K1s, in which the basic clusters are the
five-site cross (a site with its four neighbours) and the $2\times2$ square.
We use it below only as a reference point for the critical temperature
(Table~\ref{tab:bc}); a detailed account of K1s will be given in a separate
paper.

\section{Consistency of large and small clusters on the square lattice}
\label{sec:consistency}

As in Sec.~\ref{sec:examples}, the square lattice serves here as the
illustration; the construction itself uses only the covering of a cluster by
its subclusters and holds for any lattice and any dimension.

\subsection{Maximum-entropy extension}

Let a cluster $\alpha$ be covered by two subclusters $A$ and $B$ with the
intersection $C=A\cap B$, and suppose that the probabilities $\theta_A$ and
$\theta_B$ are known and have the same marginal $\theta_C$. Among all
distributions on $\alpha$ with these marginals, the entropy is maximal for
\begin{equation}
\theta_\alpha(\sigma)=\frac{\theta_A(\sigma_A)\,\theta_B(\sigma_B)}{\theta_C(\sigma_C)} ,
\label{eq:ext}
\end{equation}
which is normalised, reproduces $\theta_A$ and $\theta_B$ exactly, and has
the entropy $S_\alpha=S_A+S_B-S_C$. Taking the logarithm of
Eq.~\eqref{eq:ext} and comparing with Eq.~\eqref{eq:eta}, the effective fields
of the extended cluster are
\begin{equation}
\eta_\alpha(s)=\eta_A(s)\,[s\subseteq A]+\eta_B(s)\,[s\subseteq B]-\eta_C(s)\,[s\subseteq C],
\label{eq:exteta}
\end{equation}
where $[\,\cdot\,]$ equals 1 if the condition holds and 0 otherwise. In
particular
\begin{equation}
\eta_\alpha(s)=0\quad\text{for every $s$ that fits neither into $A$ nor into $B$.}
\label{eq:extzero}
\end{equation}
Conversely, any distribution on $\alpha$ satisfying Eq.~\eqref{eq:extzero} has
the form $F(\sigma_A)G(\sigma_B)$ and therefore coincides with
Eq.~\eqref{eq:ext} built from its own marginals. So \emph{setting to zero the
effective fields that belong to the large cluster only is the same as taking
the maximum-entropy extension of the smaller clusters}. This is the precise
sense in which Eq.~\eqref{eq:ext} is the best estimate of the probability of
a large cluster when only smaller clusters are known.

For rectangular clusters, with $A$ the first $n$ columns, $B$ the last $n$
columns and $C$ the $n-1$ columns in between,
\begin{equation}
\theta_{m\times(n+1)}=\frac{\theta_{m\times n}\,\theta_{m\times n}}{\theta_{m\times(n-1)}} ,
\label{eq:grow}
\end{equation}
and similarly for adding a row. The first step of this chain,
\begin{equation}
\theta_{2\times3}(\sigma_1\dots\sigma_6)=
\frac{\theta_{2\times2}(\sigma_1\sigma_2\sigma_4\sigma_5)\,
\theta_{2\times2}(\sigma_2\sigma_3\sigma_5\sigma_6)}
{\theta_{2\times1}(\sigma_2\sigma_5)} ,
\label{eq:2x3ext}
\end{equation}
uses only the $2\times2$ solution.

The distribution \eqref{eq:ext} is positive by construction. The unknowns of
the method, however, are one correlation factor per type, and the reduction of
the full set $\D^{T}\bth$ to types requires that all placements of a type
carry the same value. For the chain $2\times n\to2\times(n+1)$ this holds
identically: every type of the new cluster either fits into $A$ or $B$, and
then keeps its old value at every placement, or spans all $n+1$ columns, and
then its placements are related by the reflections of the cluster. In the
other cases---a row is added, or the cluster has three or more rows---some
types have inequivalent placements (for example in an edge row and in a
middle row of $3\times4$, or rotated by $90^\circ$ after a row has been
added), which receive slightly different values; the correlation factor of
such a type is taken as the average over its placements. The averaged set no
longer corresponds to the single distribution \eqref{eq:ext} and can give
slightly negative probabilities for the least probable configurations (of
the order of $-10^{-7}$ in the example $3\times3\to3\times4$ at
$\beta J=0.50$). Positivity is then restored by an admixture of the uniform
distribution, i.e.\ by multiplying all $\xi_\nu$, $\nu\neq0$, by a factor
$1-\epsilon$ with $\epsilon=10^{-4}$--$10^{-2}$.

\subsection{Hierarchy of approximations}

Equations~\eqref{eq:2x3zero} and \eqref{eq:extzero} show how the
approximations with different basic clusters are related. In the equilibrium
$2\times3$ solution the effective fields vanish for the subclusters spanning
the whole rectangle; the fields of the subclusters that fit into a $2\times2$
block or into a row are free. If, in addition, the fields of the two types
that fit into the row only (its end pair and the row triple) are suppressed,
the rectangle becomes the extension \eqref{eq:2x3ext} of its squares and the
description is reduced to the $2\times2$ level; suppressing next the fields
of the square, of the triples and of the diagonal pairs brings it down to
QCA, where only site and pair fields remain. Enlarging the basic cluster is thus the same as releasing
the effective fields of the next larger subclusters, and each release
increases the degree to which correlations are taken into account.

How close two neighbouring levels are can be stated exactly. On the
extension \eqref{eq:2x3ext} of a distribution of the square the entropy of
the rectangle is $2S_{2\times2}-S_{2\times1}$, and the entropy per site of
the $2\times3$ approximation,
$S_{2\times3}-S_{2\times2}-S_{1\times3}+S_{1\times2}$, becomes
\begin{equation}
s_{2\times3}=s_{2\times2}+\delta,\qquad
\delta=2S_{1\times2}-S_{1}-S_{1\times3}\ge0 ,
\label{eq:delta}
\end{equation}
where $s_{2\times2}=S_{2\times2}-S_{2\times1}-S_{1\times2}+S_{1}$ and
$S_{1\times3}$ is the entropy of the row of the extended rectangle; the
energy is the same. The quantity $\delta$ is the amount by which this row
falls short of a Markov chain, that is, the mutual information of its two end
sites at a fixed middle site. Without correlations $\delta=0$, and the
$2\times3$ approximation turns into the $2\times2$ one identically. With
correlations the two differ, because the end sites of the row are connected
not only through the middle site but also through the other row, and the
difference decreases as the temperature grows: the path through the other row
has four bonds, so that $\delta\simeq\tfrac12\tanh^{8}\beta J$ at high
temperatures. For the $2\times2$ solution in zero field
$\delta=5.1\times10^{-9}$, $1.3\times10^{-6}$, $3.7\times10^{-5}$ and
$4.0\times10^{-4}$ at $\beta J=0.1$, $0.2$, $0.3$ and $0.4$, against
$4.9\times10^{-9}$, $1.2\times10^{-6}$, $2.6\times10^{-5}$ and
$2.2\times10^{-4}$ of the estimate.

The same holds at every step of the chain. On the extension \eqref{eq:grow}
of the $2\times n$ solution the free energy per site of the $2\times(n+1)$
approximation equals $\beta f_n-\delta_n$, where
$\delta_n=2S_{1\times n}-S_{1\times(n-1)}-S_{1\times(n+1)}\ge0$ refers to the
end sites of a row of $n+1$ sites at fixed sites between them. The extension
is an admissible state of the larger approximation, hence
\begin{equation}
\beta f_{n+1}\le\beta f_n-\delta_n .
\label{eq:gain}
\end{equation}
This is the monotonic decrease of the free energy along the series, proved in
Ref.~\cite{Schlijper1985}, together with a lower bound for the gain of each
step. The gain itself is about twice the bound: the ratio
$(\beta f_n-\beta f_{n+1})/\delta_n$ is $2.02$ at $\beta J=0.1$, $2.23$ at
$0.3$ and $2.49$ at $0.4$ for $n=2$, and the same within $0.02$ for $n=3$.

\section{Sequential enlargement of the basic cluster}
\label{sec:sequential}

The extension \eqref{eq:grow} turns the family of rectangular approximations
into a single automatic procedure for computing the state of the model at
given temperature and field (or at given density) with a prescribed accuracy.
\begin{enumerate}
\item Take the starting point from the algebraic solution of the smallest
closed cluster, $2\times2$ on the square lattice and the triangle on the
triangular one \cite{VT2023alg,PaperII}. This solution is written in closed
form for any temperature and field, or density, and needs no iterations. Far
from the critical point it is already sufficient.
\item Choose the next cluster of the trajectory, e.g.\
$2\times2\to2\times3\to2\times4\to\dots$ or $2\times3\to3\times3\to\dots$
\item Build the probability of the new cluster from the current solution by
Eq.~\eqref{eq:grow}; equivalently, by Eq.~\eqref{eq:exteta}, take the
effective fields of the old cluster and set the unknown fields of the new one
to zero.
\item Compute $\bxi=\D^{T}\bth$ of the new cluster and read off the values of
all its types $\xi_\nu$ (averaging over the placements of a type if
necessary, Sec.~\ref{sec:consistency}). The old types keep their values, the
new types receive their maximum-entropy estimates. This is the initial
approximation.
\item Solve Eqs.~\eqref{eq:eq} for the new cluster by Newton's method
(Sec.~\ref{sec:numerics}).
\item Compare the quantities of interest with the previous step; stop if the
change is below the tolerance, otherwise return to step 2.
\end{enumerate}
For the chain $2\times n$ the initial approximation of step 4 is an exactly
consistent set of correlation factors, since it is derived from a single
probability distribution of the new cluster; with the repair described in
Sec.~\ref{sec:consistency} the extended start also works for clusters of three
rows (4--11 iterations for $3\times3\to3\times4$ against 12--23 from a generic
start). Besides saving iterations, the extension keeps the solution on the
branch of the smaller cluster, which matters in the ordered phase: a generic
start there requires a guess of the magnetisation, and for large clusters the
uncorrelated state used as such a guess may itself be unrepresentable in
double precision (its smallest probability is $[(1-m)/2]^{N}$).

Table~\ref{tab:seq} illustrates the procedure for the chain
$2\times2\to2\times3\to\dots\to2\times6$ in zero field, where the result can
be compared with the exact solution \cite{Onsager}. Two features are seen.
First, the deviation from the exact value decreases geometrically along the
chain: by a factor of 5--6 per step far from the critical point
($\beta J=0.30$), by about 3 in the ordered phase at $\beta J=0.50$, and by
about 2 close to the critical point. Second, starting from the extended
solution, Newton's method needs 2--5 iterations, against 6--22 iterations from
a generic initial approximation, and this number does not grow with the
cluster.

\begin{table}[ht]
\centering
\caption{Sequential enlargement of the basic cluster at $h=0$: deviation of
the nearest-neighbour correlation $\xi_2$ from the exact value and, for
$\beta J>(\beta J)_c$, of the spontaneous magnetisation $\xi_1$ (in
parentheses the number of Newton iterations from the extended solution of the
previous cluster / from a generic initial approximation; for $2\times2$ the
algebraic solution needs none). Exact values:
$\xi_2=0.352250$, $0.553040$, $0.790589$, $0.872782$ and $\xi_1=0.814638$,
$0.911319$ for the last two columns.}
\label{tab:seq}
\small\setlength{\tabcolsep}{2.4pt}
\renewcommand{\arraystretch}{1.6}
\begin{tabular}{lcccccc}
\toprule
 & $\beta J=0.30$ & $\beta J=0.40$ & \multicolumn{2}{c}{$\beta J=0.46$} & \multicolumn{2}{c}{$\beta J=0.50$} \\
Cluster & $\delta\xi_2$ & $\delta\xi_2$ & $\delta\xi_2$ & $\delta\xi_1$ & $\delta\xi_2$ & $\delta\xi_1$ \\
\midrule
$2\times2$ & $-1.4\cdot10^{-3}$ (--/6) & $-1.9\cdot10^{-2}$ (--/7) & $5.6\cdot10^{-3}$ (--/12) & $2.1\cdot10^{-2}$ & $8.3\cdot10^{-4}$ (--/10) & $2.1\cdot10^{-3}$ \\
$2\times3$ & $-2.3\cdot10^{-4}$ (3/8) & $-7.8\cdot10^{-3}$ (4/8) & $2.4\cdot10^{-3}$ (5/15) & $1.1\cdot10^{-2}$ & $2.3\cdot10^{-4}$ (5/13) & $7.0\cdot10^{-4}$ \\
$2\times4$ & $-4.0\cdot10^{-5}$ (3/8) & $-3.7\cdot10^{-3}$ (4/10) & $1.2\cdot10^{-3}$ (5/18) & $6.0\cdot10^{-3}$ & $7.0\cdot10^{-5}$ (4/16) & $2.4\cdot10^{-4}$ \\
$2\times5$ & $-7.6\cdot10^{-6}$ (3/9) & $-1.9\cdot10^{-3}$ (3/12) & $6.1\cdot10^{-4}$ (5/20) & $3.5\cdot10^{-3}$ & $2.3\cdot10^{-5}$ (4/18) & $8.7\cdot10^{-5}$ \\
$2\times6$ & $-1.5\cdot10^{-6}$ (2/10) & $-9.9\cdot10^{-4}$ (3/12) & $3.4\cdot10^{-4}$ (4/22) & $2.2\cdot10^{-3}$ & $8.2\cdot10^{-6}$ (5/21) & $3.4\cdot10^{-5}$ \\
\bottomrule
\end{tabular}
\end{table}

\paragraph{Stopping criterion.} The exact answer is not available to the
user, so the accuracy has to be judged from the sequence itself. Since the
convergence is geometric, the error of the last cluster is estimated from the
last two differences: if $q_k$ is the quantity of interest at step $k$,
$\Delta_k=q_k-q_{k-1}$ and $r=\Delta_k/\Delta_{k-1}$ with $0<r<1$, the
remaining error is $\Delta_k\,r/(1-r)$, and the sequence is stopped when this
estimate is below the tolerance. For the data of Table~\ref{tab:seq} the
estimate amounts to 70--90\% of the true deviation at every step from
$2\times4$ on, i.e.\ it gives the right magnitude and errs slightly on the
optimistic side.

\paragraph{Cost.} One evaluation of the equations for a cluster of $N$ sites
requires of the order of $2^N$ operations, so the cost grows exponentially
along the trajectory. Away from the critical point the sequence converges
after one or two steps; near the critical point convergence is slow, and the
statement ``any temperature and field'' is to be understood with this
reservation.

\paragraph{Inside the binodal.} At given field the procedure meets no
difficulty at any temperature. At given density inside the binodal there is
a region in which the equations have no solution with positive probabilities
\cite{VT2023meta}; this region widens as the cluster grows. Its boundary is
known in closed form for the $2\times2$ cluster \cite{PaperII};
Section~\ref{sec:deg} is devoted to it.

\subsection{Scaling with the cluster size}
\label{sec:scaling}

The geometric convergence seen in Table~\ref{tab:seq} is one side of a more
general regularity: along the chain $2\times n$ the length $n$ of the cluster
plays the role of the system size in finite-size scaling. We examined the
magnetisation, the nearest-neighbour, diagonal and next-nearest (along a row)
pair correlations, and the three-site correlations of the bent
$\cl{\oo&\oo\\ \oo&\xx}$ and straight $\cl{\oo&\oo&\oo}$ triples for
$n=2,\dots,6$ at twelve temperatures on both sides of the critical point, in
zero field; the nearest-neighbour correlation and the magnetisation at
$\beta J=0.20$, $0.30$, $0.36$ and at $0.46$, $0.50$, $0.55$, $0.60$ for $n$
up to 7--11; and all quantities at the exact critical point for $n$ up to 11
($788\,734$ unknowns). The exact values used for comparison are the nearest-neighbour
correlation and the spontaneous magnetisation \cite{Onsager}, and the diagonal
correlation and the correlation length \cite{McCoyWu}.

\begin{figure}[htbp]
\centering
\begin{tikzpicture}
\begin{axis}[cvmplot, xmin=0.405, xmax=0.520, ymin=0, ymax=1.00, xlabel={$\beta J$}, ylabel={magnetisation $\xi_1$},
  xticklabel style={/pgf/number format/.cd, fixed, fixed zerofill, precision=2}, legend pos=south east]
\addplot[cvmrampa] coordinates {(0.412258,0.00000) (0.412278,0.03030) (0.412308,0.04784) (0.412358,0.06756) (0.412458,0.09529) (0.412608,0.12556) (0.412758,0.14950) (0.413008,0.18195) (0.413258,0.20881) (0.413758,0.25268) (0.414258,0.28840) (0.415258,0.34544) (0.416258,0.39059) (0.417258,0.42807) (0.418758,0.47455) (0.420258,0.51283) (0.422258,0.55502) (0.424758,0.59779) (0.427258,0.63279) (0.432258,0.68729) (0.437258,0.72826) (0.442258,0.76046) (0.447258,0.78657) (0.452258,0.80822) (0.462258,0.84218) (0.472258,0.86765) (0.482258,0.88745) (0.492258,0.90326) (0.502258,0.91615) (0.512258,0.92682) (0.522258,0.93577)};
\addlegendentry{$2\times2$}
\addplot[cvmrampb] coordinates {(0.420842,0.00000) (0.420862,0.03272) (0.420892,0.05196) (0.420942,0.07350) (0.421042,0.10374) (0.421192,0.13669) (0.421342,0.16271) (0.421592,0.19790) (0.421842,0.22696) (0.422342,0.27425) (0.422842,0.31255) (0.423842,0.37328) (0.424842,0.42087) (0.425842,0.46000) (0.427342,0.50797) (0.428842,0.54695) (0.430842,0.58930) (0.433342,0.63154) (0.435842,0.66555) (0.440842,0.71750) (0.445842,0.75575) (0.450842,0.78535) (0.455842,0.80907) (0.460842,0.82859) (0.470842,0.85894) (0.480842,0.88156) (0.490842,0.89909) (0.500842,0.91309) (0.510842,0.92450) (0.520842,0.93397)};
\addlegendentry{$2\times3$}
\addplot[cvmrampc] coordinates {(0.425464,0.00000) (0.425484,0.03571) (0.425514,0.05643) (0.425564,0.07968) (0.425664,0.11229) (0.425814,0.14778) (0.425964,0.17573) (0.426214,0.21341) (0.426464,0.24439) (0.426964,0.29450) (0.427464,0.33479) (0.428464,0.39801) (0.429464,0.44693) (0.430464,0.48671) (0.431964,0.53488) (0.433464,0.57354) (0.435464,0.61503) (0.437964,0.65589) (0.440464,0.68842) (0.445464,0.73748) (0.450464,0.77318) (0.455464,0.80061) (0.460464,0.82250) (0.465464,0.84047) (0.475464,0.86838) (0.485464,0.88918) (0.495464,0.90535) (0.505464,0.91829) (0.515464,0.92887)};
\addlegendentry{$2\times4$}
\addplot[cvmrampd] coordinates {(0.430297,0.00000) (0.430317,0.04033) (0.430347,0.06392) (0.430397,0.09029) (0.430497,0.12715) (0.430647,0.16704) (0.430797,0.19827) (0.431047,0.24006) (0.431297,0.27409) (0.431797,0.32848) (0.432297,0.37152) (0.433297,0.43767) (0.434297,0.48762) (0.435297,0.52740) (0.436797,0.57457) (0.438297,0.61163) (0.440297,0.65065) (0.442797,0.68838) (0.445297,0.71797) (0.450297,0.76202) (0.455297,0.79377) (0.460297,0.81808) (0.465297,0.83749) (0.470297,0.85345) (0.480297,0.87837) (0.490297,0.89709) (0.500297,0.91174) (0.510297,0.92355) (0.520297,0.93326)};
\addlegendentry{$2\times6$}
\addplot[cvmrampe] coordinates {(0.432783,0.00000) (0.432803,0.04519) (0.432833,0.07081) (0.432883,0.09959) (0.432983,0.13980) (0.433133,0.18316) (0.433283,0.21691) (0.433533,0.26176) (0.433783,0.29799) (0.434283,0.35519) (0.434783,0.39979) (0.435783,0.46712) (0.436783,0.51689) (0.437783,0.55587) (0.439283,0.60133) (0.440783,0.63652) (0.442783,0.67312) (0.445283,0.70813) (0.447783,0.73540) (0.452783,0.77582) (0.457783,0.80494) (0.462783,0.82732) (0.467783,0.84526) (0.472783,0.86009) (0.482783,0.88338) (0.492783,0.90100) (0.502783,0.91489) (0.512783,0.92612) (0.522783,0.93540)};
\addlegendentry{$2\times8$}
\addplot[black, line width=1.1pt] coordinates {(0.440687,0.00000) (0.440687,0.18059) (0.440687,0.18515) (0.440687,0.18983) (0.440687,0.19462) (0.440687,0.19953) (0.440687,0.20457) (0.440687,0.20974) (0.440687,0.21503) (0.440687,0.22046) (0.440687,0.22603) (0.440688,0.23174) (0.440688,0.23759) (0.440688,0.24359) (0.440688,0.24974) (0.440688,0.25604) (0.440689,0.26251) (0.440689,0.26913) (0.440690,0.27593) (0.440690,0.28289) (0.440691,0.29004) (0.440692,0.29736) (0.440693,0.30487) (0.440695,0.31257) (0.440697,0.32046) (0.440699,0.32855) (0.440701,0.33684) (0.440705,0.34535) (0.440709,0.35406) (0.440713,0.36300) (0.440719,0.37217) (0.440727,0.38156) (0.440735,0.39119) (0.440746,0.40107) (0.440759,0.41119) (0.440775,0.42156) (0.440794,0.43220) (0.440818,0.44311) (0.440847,0.45428) (0.440883,0.46574) (0.440926,0.47748) (0.440979,0.48952) (0.441043,0.50185) (0.441122,0.51449) (0.441218,0.52744) (0.441335,0.54071) (0.441478,0.55430) (0.441653,0.56821) (0.441867,0.58246) (0.442127,0.59704) (0.442445,0.61196) (0.442833,0.62722) (0.443307,0.64282) (0.443885,0.65875) (0.444591,0.67501) (0.445454,0.69158) (0.446506,0.70846) (0.447791,0.72562) (0.449359,0.74304) (0.451273,0.76068) (0.453610,0.77849) (0.456464,0.79642) (0.459947,0.81439) (0.464199,0.83232) (0.469389,0.85010) (0.475726,0.86761) (0.483462,0.88469) (0.492905,0.90118) (0.504433,0.91690) (0.518507,0.93164)};
\addlegendentry{exact}
\node[anchor=north west, font=\footnotesize] at (rel axis cs:0.03,0.97) {(a)};
\end{axis}
\end{tikzpicture}
\hfill
\begin{tikzpicture}
\begin{axis}[cvmplot, xmin=0.408, xmax=0.446, ymin=0, ymax=0.82, xlabel={$\beta J$}, ylabel={magnetisation $\xi_1$},
  xticklabel style={/pgf/number format/.cd, fixed, fixed zerofill, precision=2}, legend pos=south east]
\addplot[cvmrampa] coordinates {(0.412258,0.00000) (0.412278,0.03030) (0.412308,0.04784) (0.412358,0.06756) (0.412458,0.09529) (0.412608,0.12556) (0.412758,0.14950) (0.413008,0.18195) (0.413258,0.20881) (0.413758,0.25268) (0.414258,0.28840) (0.415258,0.34544) (0.416258,0.39059) (0.417258,0.42807) (0.418758,0.47455) (0.420258,0.51283) (0.422258,0.55502) (0.424758,0.59779) (0.427258,0.63279) (0.432258,0.68729) (0.437258,0.72826) (0.442258,0.76046) (0.447258,0.78657)};
\addplot[cvmrampb] coordinates {(0.420842,0.00000) (0.420862,0.03272) (0.420892,0.05196) (0.420942,0.07350) (0.421042,0.10374) (0.421192,0.13669) (0.421342,0.16271) (0.421592,0.19790) (0.421842,0.22696) (0.422342,0.27425) (0.422842,0.31255) (0.423842,0.37328) (0.424842,0.42087) (0.425842,0.46000) (0.427342,0.50797) (0.428842,0.54695) (0.430842,0.58930) (0.433342,0.63154) (0.435842,0.66555) (0.440842,0.71750) (0.445842,0.75575)};
\addplot[cvmrampc] coordinates {(0.425464,0.00000) (0.425484,0.03571) (0.425514,0.05643) (0.425564,0.07968) (0.425664,0.11229) (0.425814,0.14778) (0.425964,0.17573) (0.426214,0.21341) (0.426464,0.24439) (0.426964,0.29450) (0.427464,0.33479) (0.428464,0.39801) (0.429464,0.44693) (0.430464,0.48671) (0.431964,0.53488) (0.433464,0.57354) (0.435464,0.61503) (0.437964,0.65589) (0.440464,0.68842) (0.445464,0.73748)};
\addplot[cvmrampd] coordinates {(0.430297,0.00000) (0.430317,0.04033) (0.430347,0.06392) (0.430397,0.09029) (0.430497,0.12715) (0.430647,0.16704) (0.430797,0.19827) (0.431047,0.24006) (0.431297,0.27409) (0.431797,0.32848) (0.432297,0.37152) (0.433297,0.43767) (0.434297,0.48762) (0.435297,0.52740) (0.436797,0.57457) (0.438297,0.61163) (0.440297,0.65065) (0.442797,0.68838) (0.445297,0.71797)};
\addplot[cvmrampe] coordinates {(0.432783,0.00000) (0.432803,0.04519) (0.432833,0.07081) (0.432883,0.09959) (0.432983,0.13980) (0.433133,0.18316) (0.433283,0.21691) (0.433533,0.26176) (0.433783,0.29799) (0.434283,0.35519) (0.434783,0.39979) (0.435783,0.46712) (0.436783,0.51689) (0.437783,0.55587) (0.439283,0.60133) (0.440783,0.63652) (0.442783,0.67312) (0.445283,0.70813) (0.447783,0.73540)};
\addplot[black, line width=1.1pt] coordinates {(0.440687,0.00000) (0.440687,0.18059) (0.440687,0.18515) (0.440687,0.18983) (0.440687,0.19462) (0.440687,0.19953) (0.440687,0.20457) (0.440687,0.20974) (0.440687,0.21503) (0.440687,0.22046) (0.440687,0.22603) (0.440688,0.23174) (0.440688,0.23759) (0.440688,0.24359) (0.440688,0.24974) (0.440688,0.25604) (0.440689,0.26251) (0.440689,0.26913) (0.440690,0.27593) (0.440690,0.28289) (0.440691,0.29004) (0.440692,0.29736) (0.440693,0.30487) (0.440695,0.31257) (0.440697,0.32046) (0.440699,0.32855) (0.440701,0.33684) (0.440705,0.34535) (0.440709,0.35406) (0.440713,0.36300) (0.440719,0.37217) (0.440727,0.38156) (0.440735,0.39119) (0.440746,0.40107) (0.440759,0.41119) (0.440775,0.42156) (0.440794,0.43220) (0.440818,0.44311) (0.440847,0.45428) (0.440883,0.46574) (0.440926,0.47748) (0.440979,0.48952) (0.441043,0.50185) (0.441122,0.51449) (0.441218,0.52744) (0.441335,0.54071) (0.441478,0.55430) (0.441653,0.56821) (0.441867,0.58246) (0.442127,0.59704) (0.442445,0.61196) (0.442833,0.62722) (0.443307,0.64282) (0.443885,0.65875) (0.444591,0.67501) (0.445454,0.69158) (0.446506,0.70846) (0.447791,0.72562) (0.449359,0.74304)};
\addplot[only marks, mark=o, mark size=1.3pt, black, line width=0.5pt] coordinates {(0.440687,0.75110) (0.440687,0.71613) (0.440687,0.69100) (0.440687,0.67215) (0.440687,0.65722) (0.440687,0.64493) (0.440687,0.63450) (0.440687,0.62546) (0.440687,0.61750) (0.440687,0.61039)};
\node[anchor=north west, font=\footnotesize] at (rel axis cs:0.03,0.97) {(b)};
\end{axis}
\end{tikzpicture}
\caption{Convergence of the spontaneous magnetisation to the exact solution
\cite{Onsager}. (a) Strips $2\times n$ in one orientation for $n=2,3,4,6,8$
(from light to dark) and the exact curve (black). (b) The critical region,
the same curves. Circles, from top to bottom: magnetisation of the strips
$n=2,\dots,11$ at the exact critical point, the quantity of
Eq.~\eqref{eq:mfss}.}
\label{fig:mcurves}
\end{figure}
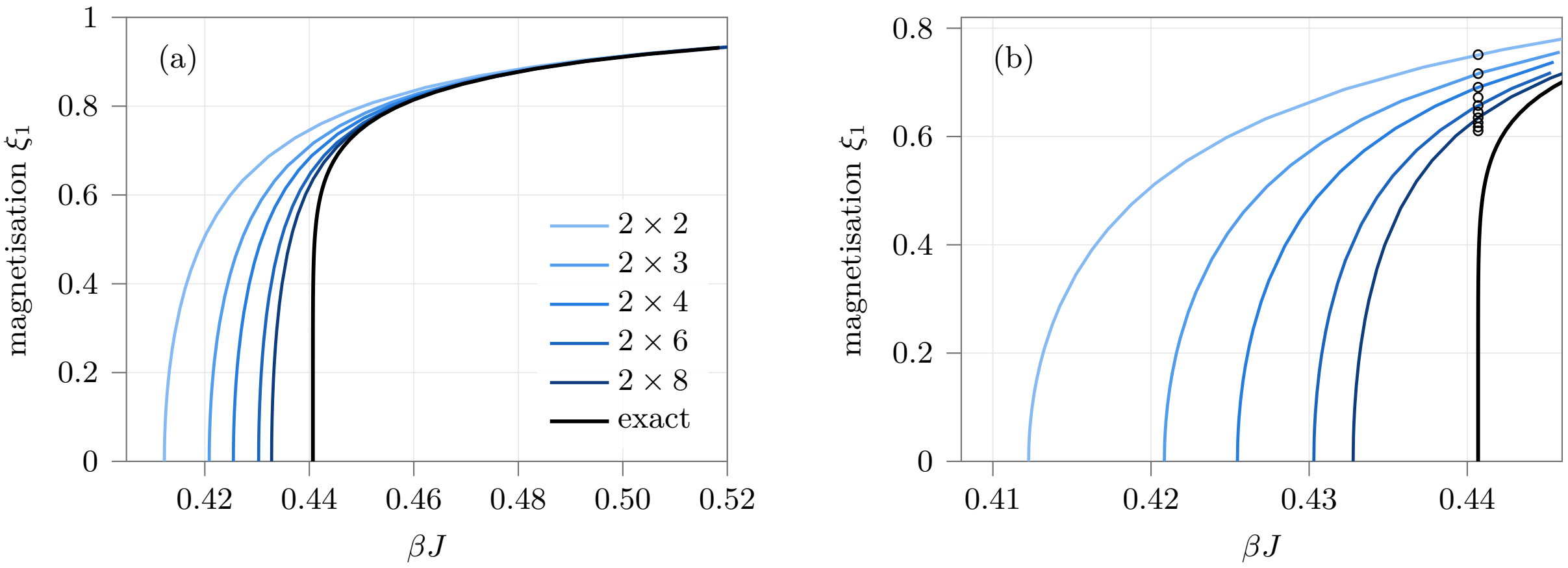

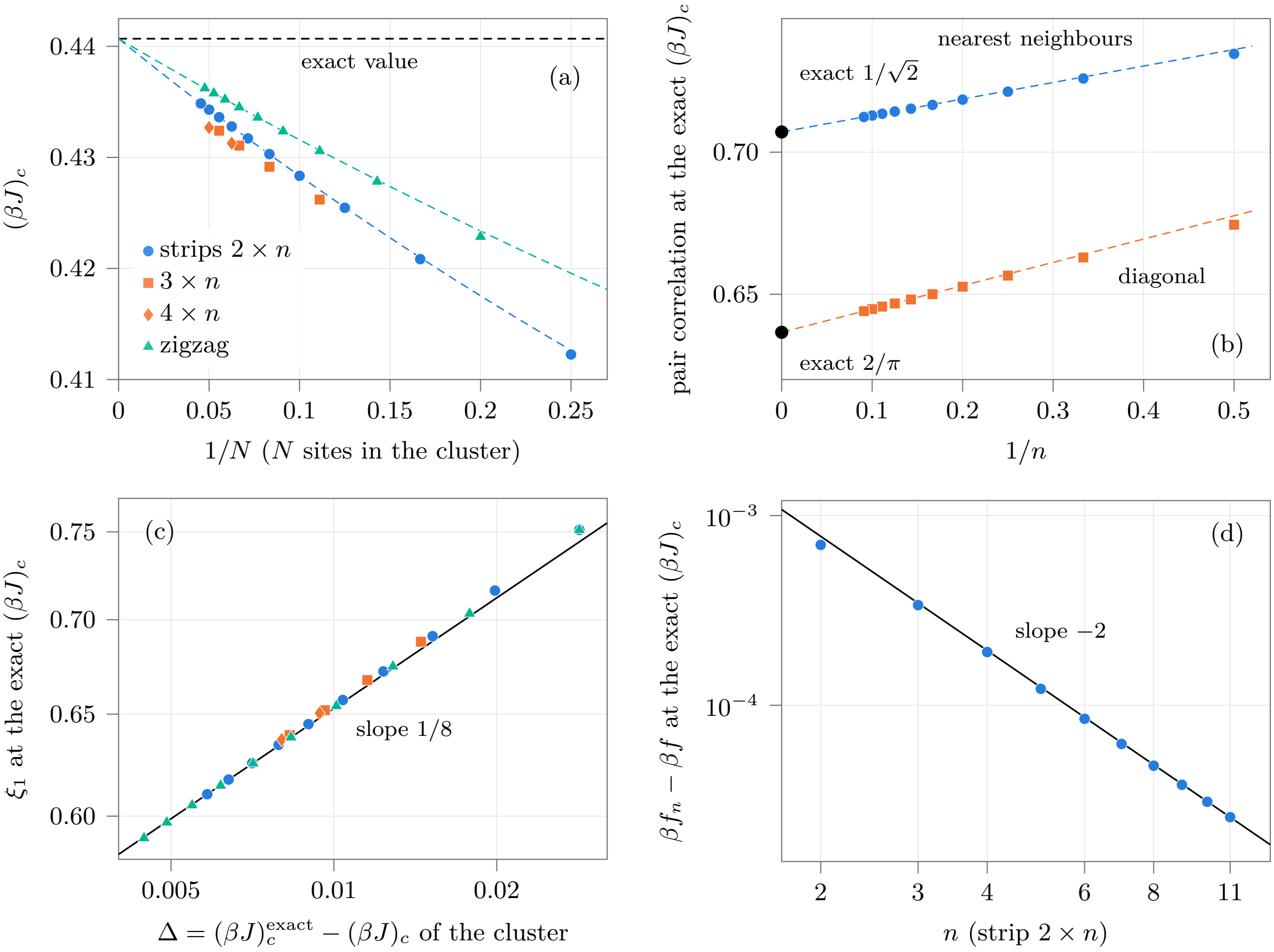
\begin{figure}[htbp]
\centering
\begin{tikzpicture}
\begin{axis}[cvmplot, xmin=0, xmax=0.27, ymin=0.410, ymax=0.4425, xlabel={$1/N$ ($N$ sites in the cluster)}, ylabel={$(\beta J)_c$},
  xticklabel style={/pgf/number format/.cd, fixed, precision=2}, yticklabel style={/pgf/number format/.cd, fixed, fixed zerofill, precision=2},
  legend pos=south west]
\addplot[black, densely dashed, line width=0.6pt, forget plot] coordinates {(0,0.440687) (0.27,0.440687)};
\addplot[cvmblue, densely dashed, line width=0.5pt, forget plot, domain=0:0.25, samples=50] {0.440687 - x/(7.5529 + 5.438*x)};
\addplot[cvmaqua, densely dashed, line width=0.5pt, forget plot, domain=0:0.334, samples=50] {0.440687 - x/(10.4125 + 5.707*x)};
\addplot[cvmA] coordinates {(0.25000,0.412258) (0.16667,0.420842) (0.12500,0.425464) (0.10000,0.428341) (0.08333,0.430297) (0.07143,0.431712) (0.06250,0.432783) (0.05556,0.433622) (0.05000,0.434298) (0.04545,0.434854)};
\addlegendentry{strips $2\times n$}
\addplot[cvmB] coordinates {(0.11111,0.426203) (0.08333,0.429159) (0.06667,0.431064) (0.05556,0.432403)};
\addlegendentry{$3\times n$}
\addplot[cvmC] coordinates {(0.06250,0.431277) (0.05000,0.432678)};
\addlegendentry{$4\times n$}
\addplot[cvmD] coordinates {(0.33333,0.412258) (0.20000,0.422863) (0.14286,0.427828) (0.11111,0.430581) (0.09091,0.432356) (0.07692,0.433595) (0.06667,0.434511) (0.05882,0.435215) (0.05263,0.435774) (0.04762,0.436229)};
\addlegendentry{zigzag}
\node[anchor=north west, font=\scriptsize] at (axis cs:0.095,0.440387) {exact value};
\node[anchor=north east, font=\footnotesize] at (rel axis cs:0.97,0.90) {(a)};
\end{axis}
\end{tikzpicture}
\hfill
\begin{tikzpicture}
\begin{axis}[cvmplot, xmin=0, xmax=0.54, ymin=0.620, ymax=0.747, xlabel={$1/n$}, ylabel={pair correlation at the exact $(\beta J)_c$},
  xticklabel style={/pgf/number format/.cd, fixed, precision=1}, yticklabel style={/pgf/number format/.cd, fixed, fixed zerofill, precision=2}]
\addplot[cvmblue, densely dashed, line width=0.5pt, domain=0:0.52, samples=2] {0.707107 + 0.058*x};
\addplot[cvmorange, densely dashed, line width=0.5pt, domain=0:0.52, samples=2] {0.636620 + 0.082*x};
\addplot[cvmA] coordinates {(0.50000,0.734591) (0.33333,0.725921) (0.25000,0.721283) (0.20000,0.718485) (0.16667,0.716621) (0.14286,0.715290) (0.12500,0.714290) (0.11111,0.713512) (0.10000,0.712889) (0.09091,0.712377)};
\addplot[cvmB] coordinates {(0.50000,0.674465) (0.33333,0.662959) (0.25000,0.656571) (0.20000,0.652664) (0.16667,0.650048) (0.14286,0.648175) (0.12500,0.646768) (0.11111,0.645671) (0.10000,0.644791) (0.09091,0.644069)};
\addplot[black, only marks, mark=*, mark size=1.9pt] coordinates {(0,0.707107) (0,0.636620)};
\node[anchor=south west, font=\scriptsize] at (axis cs:0.008,0.7196) {exact $1/\sqrt2$};
\node[anchor=north west, font=\scriptsize] at (axis cs:0.008,0.6331) {exact $2/\pi$};
\node[anchor=south east, font=\scriptsize] at (axis cs:0.40,0.7323) {nearest neighbours};
\node[anchor=north west, font=\scriptsize] at (axis cs:0.36,0.6631) {diagonal};
\node[anchor=south east, font=\footnotesize] at (rel axis cs:0.97,0.03) {(b)};
\end{axis}
\end{tikzpicture}
\\[6pt]
\begin{tikzpicture}
\begin{axis}[cvmplot, xmode=log, ymode=log, xmin=0.004, xmax=0.032, ymin=0.58, ymax=0.77,
  xlabel={$\Delta=(\beta J)_c^{\rm exact}-(\beta J)_c$ of the cluster}, ylabel={$\xi_1$ at the exact $(\beta J)_c$},
  xtick={0.005,0.01,0.02}, xticklabels={0.005,0.01,0.02}, ytick={0.60,0.65,0.70,0.75}, yticklabels={0.60,0.65,0.70,0.75}, minor tick style={draw=none}]
\addplot[black, line width=0.6pt, domain=0.004:0.032, samples=2] {1.16110*x^0.125};
\addplot[cvmA] coordinates {(0.028425,0.75110) (0.019845,0.71613) (0.015223,0.69100) (0.012346,0.67215) (0.010390,0.65722) (0.008975,0.64493) (0.007905,0.63450) (0.007065,0.62546) (0.006389,0.61750) (0.005833,0.61039)};
\addplot[cvmB] coordinates {(0.014484,0.6880) (0.011527,0.6676) (0.009623,0.6520) (0.008284,0.6394)};
\addplot[cvmC] coordinates {(0.009410,0.6505) (0.008009,0.6371)};
\addplot[cvmD] coordinates {(0.028425,0.7511) (0.017822,0.7034) (0.012858,0.6748) (0.010106,0.6542) (0.008331,0.6383) (0.007091,0.6254) (0.006176,0.6146) (0.005471,0.6052) (0.004912,0.5971) (0.004458,0.5898)};
\node[anchor=north west, font=\scriptsize] at (axis cs:0.0105,0.6529) {slope $1/8$};
\node[anchor=north west, font=\footnotesize] at (rel axis cs:0.03,0.97) {(c)};
\end{axis}
\end{tikzpicture}
\hfill
\begin{tikzpicture}
\begin{axis}[cvmplot, xmode=log, ymode=log, xmin=1.7, xmax=13, ymin=1.5e-5, ymax=1.2e-3,
  xlabel={$n$ (strip $2\times n$)}, ylabel={$\beta f_n-\beta f$ at the exact $(\beta J)_c$},
  xtick={2,3,4,6,8,11}, xticklabels={2,3,4,6,8,11}, minor tick style={draw=none}]
\addplot[black, line width=0.6pt, domain=1.7:13, samples=2] {3.109695e-03/x^2};
\addplot[cvmA] coordinates {(2,7.0068e-04) (3,3.3732e-04) (4,1.9088e-04) (5,1.2206e-04) (6,8.4848e-05) (7,6.2501e-05) (8,4.8020e-05) (9,3.8089e-05) (10,3.0975e-05) (11,2.5700e-05)};
\node[anchor=south west, font=\scriptsize] at (axis cs:4.3,1.884e-04) {slope $-2$};
\node[anchor=north east, font=\footnotesize] at (rel axis cs:0.97,0.97) {(d)};
\end{axis}
\end{tikzpicture}
\caption{Scaling with the size of the cluster. (a) Critical point against the
inverse number of sites for the strips $2\times n$ ($n\le11$), the rectangles
$3\times n$ ($3\le n\le6$) and $4\times n$ ($n=4,5$) and the zigzag series
($N\le21$). Horizontal line: the exact value. Dashed curves: $1/\Delta$
linear in the number of sites, $7.55N+5.4$ for the strips (the fit quoted in
the text) and $10.41N+5.7$ for the zigzag (fit to its last five points).
(b) Nearest-neighbour and diagonal pair correlations of the strips at the
exact critical point. Black points: the exact values. Dashed lines:
Eq.~\eqref{eq:fss} with $A=0.058$ and $0.082$. (c) Magnetisation at the exact
critical point against the shift of the critical point, logarithmic scales,
symbols as in (a); the strip $2\times2$ and the first zigzag are the same
approximation. Line: slope $1/8$, drawn through the point $2\times11$.
(d) Excess of the free energy of the strips over the exact value at the exact
critical point, logarithmic scales. Line: slope $-2$, drawn through the point
$n=11$.}
\label{fig:fss}
\end{figure}

Figures~\ref{fig:mcurves} and \ref{fig:fss} show the convergence to the exact
solution. The spontaneous magnetisation of the strips
(Fig.~\ref{fig:mcurves}) approaches the exact curve from above, because every
approximation orders at a smaller $\beta J$ than the exact model. Away from
the critical point the convergence is fast: at $\beta J=0.50$ the excess over
the exact magnetisation is $2\times10^{-3}$ for $2\times2$,
$2\times10^{-4}$ for $2\times4$ and $6\times10^{-6}$ for $2\times8$. At the
exact critical point it is slow: there the magnetisation must vanish in the
limit, and it is still $0.61$ for $n=11$ (circles in
Fig.~\ref{fig:mcurves}b). The four panels of Fig.~\ref{fig:fss} show the
quantities analysed below: the critical point, the pair correlations, the
magnetisation and the free energy.

\paragraph{At the exact critical point} $\beta J=\tfrac12\ln(1+\sqrt2)$
every approximation of the chain is already in its ordered phase, and we take
its stable (ordered) solution. The deviation of a pair correlation from its
exact value decreases as a power of the cluster length,
\begin{equation}
\delta\xi(n)\simeq\frac{A}{n},
\label{eq:fss}
\end{equation}
with $A\approx0.058$ for the nearest-neighbour pair (exact value
$1/\sqrt2$) and $A\approx0.082$ for the diagonal pair (exact value $2/\pi$);
the products $n\,\delta\xi$ change by less than $3\%$ between $n=4$ and $n=11$
(Table~\ref{tab:fss}). The exponent 1 is the scaling dimension of the
energy operator of the two-dimensional Ising model, $d-1/\nu$ with $\nu=1$.
The critical point of the approximation shifts in the same way,
$(\beta J)_c-(\beta J)_c(n)\propto n^{-1/\nu}=n^{-1}$; for $4\le n\le11$ the shift is described by
$\Delta(n)\simeq 0.0662/(n+0.36)$ (third column of
Table~\ref{tab:fss}), which explains why the linear extrapolation in $1/n$
used in Ref.~\cite{VT2022} works. The magnetisation of the approximation at
the exact critical point, which must vanish in the limit, decreases as
\begin{equation}
\xi_1(n)\propto n^{-\beta/\nu},
\label{eq:mfss}
\end{equation}
with the local exponent between $0.1215$ and $0.1242$ for all successive pairs of clusters
from $n=3,4$ to $n=10,11$ (fifth column of Table~\ref{tab:fss}), to be compared with the
exact $\beta/\nu=1/8$.

The free energy converges faster. At the exact critical point its exact value
is $\beta f=-\tfrac12\ln2-2G/\pi=-0.929695$, where $G$ is Catalan's constant.
The free energy of the strip lies above it for every $n$, as
Eq.~\eqref{eq:schlijper} below requires, and the excess decreases as $n^{-2}$:
it is $7.0\times10^{-4}$ for $n=2$ and $2.6\times10^{-5}$ for $n=11$, and the
product $n^2(\beta f_n-\beta f)$ stays between $0.00304$ and $0.00311$ for
$3\le n\le11$ (Fig.~\ref{fig:fss}d; the local exponent is $1.96$--$2.00$).
The exponent 2 is the dimension of the lattice: this is the decay $L^{-d}$ of
the finite-size correction to the free energy per site at a critical point.

Both regularities have a history. Kikuchi and Brush
\cite{KikuchiBrush1967} introduced two anisotropic hierarchies for the
square lattice: series B, whose basic cluster is a zigzag of $2L+1$ sites
along one diagonal, and series C, whose basic cluster is the strip
$2\times n$ in one orientation (their C$_2$ is the rectangle $2\times3$).
They computed B$_2$ and B$_4$, observed that the critical temperature is
linear in the inverse number of sites, and noted that it is sufficient to
increase the cluster in one dimension. Pelizzola \cite{Pelizzola2005}
extended series B to $L=6$ (13 sites) and found for the magnetisation at the
exact critical point the exponent $0.1247(7)$.

The mathematical basis of these hierarchies is due to Schlijper. In
Ref.~\cite{Schlijper1983} he proved the monotonic convergence of hierarchies
built on the conditional entropy of one site. In Ref.~\cite{Schlijper1984} he
showed that the entropy per site of a translation-invariant equilibrium state
is fixed by the restriction of the state to a double row of the lattice (in
$d$ dimensions, to a slab that is infinite in $d-1$ directions and as thick
as the range of the interaction). This is why the clusters need to grow in
$d-1$ dimensions only. In Ref.~\cite{Schlijper1985} he proved for series C,
for interactions inside the elementary square, that
\begin{equation}
f_n\ge f_{n+1}\ge f,\qquad \lim_{n\to\infty}f_n=f ,
\label{eq:schlijper}
\end{equation}
where $f_n$ is the free energy of the strip $2\times n$ and $f$ is the exact
one. The proof extends the distribution of the strip to a
translation-invariant state of the whole lattice, by a Markov chain along
the strip and then across it, and shows that the entropy of this state is
not smaller than the CVM entropy. Series C is thus the exact variational
principle on a restricted set of states, with a lower bound in place of the
entropy. The same paper remarks that the hierarchy of W-shaped clusters of
Ref.~\cite{KikuchiBrush1967} (series B) can be treated by the same technique,
without doing so. These papers contain no numerical data, and the only
statement about the rate is a bound of order $1/n$ for a related hierarchy
\cite{Schlijper1984}, whose entropy per site is
$(S_{2\times n}-S_{1\times n})/n$ and which approaches the exact free energy
from below.

The strips of the present paper are series C, which,
to our knowledge, has not been computed beyond its first members; the
present data carry it to 22 sites and series B to 21 sites. They obey
Eq.~\eqref{eq:schlijper}: at $\beta J=0.30$ the excess of $\beta f$ over the
exact value is $93.8$, $11.65$, $1.66$ and $0.26$ in units of $10^{-6}$ for
$n=2,\dots,5$ (Table~\ref{tab:overlap}).

The larger clusters show how accurately the exponent of the magnetisation is
determined. Its
value depends on the choice of the scaling variable. In the variable $n$ the
local exponent decreases from $0.124$ to $0.1215$ at $n=10,11$
(Table~\ref{tab:fss}). The cluster size can be eliminated altogether: since
$\Delta(n)\propto n^{-1}$ and $\xi_1\propto n^{-\beta/\nu}$, one has
$\xi_1\propto\Delta^{\beta}$ at the exact critical point, with no reference
to $n$ or to its shift $n_0$. In this variable the local exponent
$d\ln\xi_1/d\ln\Delta$ decreases from $0.135$ at $n=3,4$ to $0.1272$ at
$n=10,11$. The exact value $1/8$ lies between the two estimates, which must
merge as $n$ grows; the exponent is thus recovered to $\pm2.5\%$. Fits with a
free shift of the variable are not reliable at these sizes: for $n\ge4$ the
form $B(n+n_0)^{-x}$ reproduces the data within $5\times10^{-6}$ in
$\ln\xi_1$ with $x=0.1195$ and $n_0=-0.16$, a shift of the opposite sign to
the one that describes the critical point. The agreement of the small
clusters with $1/8$ to three digits, $0.1247(7)$ in
Ref.~\cite{Pelizzola2005} and $0.124(1)$ here when the smallest cluster is
included, is therefore better than the series warrants.
The exponent of the energy-like quantities, by contrast, is 1 within
the accuracy of the data. The use of sequences of cluster
approximations as a scaling variable goes back to the coherent-anomaly method
\cite{Suzuki1986,KatoriSuzuki1987}; the present algorithm provides such
sequences for the CVM in an automatic way and for arbitrary cluster shapes.

\paragraph{Two-variable series.} The entropy of the approximation $m\times n$
in one orientation is the mixed second difference of the cluster entropy in
both sizes,
\begin{equation}
s=S_{m\times n}-S_{m\times(n-1)}-S_{(m-1)\times n}+S_{(m-1)\times(n-1)},
\label{eq:mixed}
\end{equation}
so that the rectangles form a two-parameter family symmetric in $m$ and $n$.
Table~\ref{tab:mxn} gives the series $3\times n$ ($n\le6$) and $4\times n$
($n\le5$) next to the strips. Three observations follow.
First, in the variable $n$ the local exponent of the magnetisation depends
strongly on the series ($0.12$ for $m=2$, $0.10$--$0.11$ for $m=3$,
$0.09$ for $m=4$), while in the variable $\Delta$ all three series give
$0.124$--$0.135$: the low values are an effect of the shift of the variable,
which grows with $m$. Second, the magnetisation at the exact critical point
is, to within $0.25\%$, a function of $\Delta$ alone: the points of the
series $m=3$ and $m=4$ lie $0.17$--$0.25\%$ above the curve $\xi_1(\Delta)$ of
the strips. One effective length therefore governs both quantities; this is
the relation between the classical amplitude and the shift of the critical
point on which the coherent-anomaly method is based
\cite{Suzuki1986,KatoriSuzuki1987}. Third, this length is described within
$1.7\%$ for all sixteen clusters from 4 to 22 sites by
\begin{equation}
\frac{1}{\Delta(m,n)}\simeq 10.30\,(m+n)+2.40\,mn-15.05 ,
\label{eq:leff}
\end{equation}
which is dominated by the half-perimeter (a fit without the cluster
$4\times5$ predicted $1/\Delta=126.4$ for it; the computed value is $124.9$). At a
given number of sites it is largest for the thinnest cluster
($1/\Delta=141.5$ for $2\times9$ against $120.7$ for $3\times6$; $156.5$ for
$2\times10$ against $124.9$ for $4\times5$), in agreement with the observation of
Kikuchi and Brush \cite{KikuchiBrush1967} that the clusters need to grow in
$d-1$ dimensions only. A third and a fourth row improve the amplitude of the
$1/n$ law ($0.066$, $0.057$, $0.050$ for $m=2,3,4$) at the price of a factor
$2^{n}$ in the cost per row.

\begin{table}[ht]
\centering
\caption{Rectangles $m\times n$ in one orientation: critical point, inverse
shift $1/\Delta=[(\beta J)_c-(\beta J)_c(m,n)]^{-1}$, magnetisation at the
exact critical point and its local exponent between $n-1$ and $n$ in the
variables $n$ and $\Delta$ (exact $1/8$). The values of $(\beta J)_c$ for
$2\times10$ and $2\times11$ are given to six digits, which limits the last
two exponents in $\Delta$ to $\pm2\times10^{-4}$. For $4\times5$
(233\,185 unknowns) the ordered solution was entered from the paramagnetic
state through a sequence of states with fixed magnetisation; the same route
reproduces the values for $3\times4$, $3\times5$ and $4\times4$ in all
digits. Its residual, $4\times10^{-10}$, is at the rounding limit (smallest
probability $3\times10^{-15}$); $\xi_1=0.637138$.}
\label{tab:mxn}
\begin{tabular}{lcccccc}
\toprule
Cluster & sites & $(\beta J)_c$ & $1/\Delta$ & $\xi_1$ & exp.\ in $n$ & exp.\ in $\Delta$ \\
\midrule
$2\times2$ & 4 & 0.412258 & 35.18 & 0.7511 &  &  \\
$2\times3$ & 6 & 0.420842 & 50.39 & 0.7161 & 0.1176 & 0.1326 \\
$2\times4$ & 8 & 0.425464 & 65.69 & 0.6910 & 0.1242 & 0.1347 \\
$2\times5$ & 10 & 0.428341 & 81.00 & 0.6721 & 0.1240 & 0.1321 \\
$2\times6$ & 12 & 0.430297 & 96.25 & 0.6572 & 0.1232 & 0.1302 \\
$2\times7$ & 14 & 0.431712 & 111.42 & 0.6449 & 0.1225 & 0.1290 \\
$2\times8$ & 16 & 0.432783 & 126.51 & 0.6345 & 0.1221 & 0.1283 \\
$2\times9$ & 18 & 0.433622 & 141.54 & 0.6255 & 0.1218 & 0.1278 \\
$2\times10$ & 20 & 0.434298 & 156.52 & 0.6175 & 0.1216 & 0.1273 \\
$2\times11$ & 22 & 0.434854 & 171.44 & 0.6104 & 0.1215 & 0.1272 \\
\midrule
$3\times2$ & 6 & 0.420842 & 50.39 & 0.7161 &  &  \\
$3\times3$ & 9 & 0.426203 & 69.04 & 0.6880 & 0.0987 & 0.1271 \\
$3\times4$ & 12 & 0.429159 & 86.75 & 0.6676 & 0.1046 & 0.1318 \\
$3\times5$ & 15 & 0.431064 & 103.92 & 0.6520 & 0.1063 & 0.1313 \\
$3\times6$ & 18 & 0.432403 & 120.71 & 0.6394 & 0.1070 & 0.1303 \\
\midrule
$4\times2$ & 8 & 0.425464 & 65.69 & 0.6910 &  &  \\
$4\times3$ & 12 & 0.429159 & 86.75 & 0.6676 & 0.0848 & 0.1237 \\
$4\times4$ & 16 & 0.431277 & 106.27 & 0.6505 & 0.0903 & 0.1280 \\
$4\times5$ & 20 & 0.432678 & 124.86 & 0.6371 & 0.0931 & 0.1290 \\
\bottomrule
\end{tabular}
\end{table}

\paragraph{The zigzag series.} The same code reproduces series B
(Table~\ref{tab:zigzag}): for $L=1$ and 2 it gives $e^{2(\beta J)_c}=2.28078$
and $2.32967$, against $2.28078$ and $2.32969$ in
Ref.~\cite{KikuchiBrush1967}, and the approximation $L=1$ coincides with the
square $2\times2$ in all quantities, as these authors proved. Per site the
zigzag is more economical than the strip: $1/\Delta\simeq10.4$ per site
against $7.5$ for the strips, so that 13 sites ($2143$ unknowns) give the
critical point of the strip $2\times9$ (18 sites, $49\,726$ unknowns), and
17 sites give a better one than the strip $2\times11$; with 21 sites
($525\,823$ unknowns) the deviation from the exact critical point is $1.0\%$.
The exponent of the magnetisation behaves as for the strips: it is $0.1223$
in the number of sites and decreases to $0.126$ in the variable $\Delta$, so
that the exact $1/8$ is bracketed within $\pm1.5\%$.

\begin{table}[ht]
\centering
\caption{Series B of Kikuchi and Brush: zigzag of $2L+1$ sites along one
diagonal, in its two phases. Columns as in Table~\ref{tab:mxn}; the local
exponents are taken between $L-1$ and $L$ in the number of sites and in
$\Delta$.}
\label{tab:zigzag}
\begin{tabular}{cccccccc}
\toprule
$L$ & sites & unknowns & $(\beta J)_c$ & $1/\Delta$ & $\xi_1$ & exp.\ in sites & exp.\ in $\Delta$ \\
\midrule
1 & 3 & 4 & 0.412258 & 35.18 & 0.7511 &  &  \\
2 & 5 & 13 & 0.422863 & 56.11 & 0.7034 & 0.1283 & 0.1404 \\
3 & 7 & 43 & 0.427828 & 77.77 & 0.6748 & 0.1236 & 0.1274 \\
4 & 9 & 151 & 0.430581 & 98.95 & 0.6542 & 0.1230 & 0.1284 \\
5 & 11 & 559 & 0.432356 & 120.04 & 0.6383 & 0.1226 & 0.1273 \\
6 & 13 & 2143 & 0.433595 & 141.02 & 0.6254 & 0.1224 & 0.1269 \\
7 & 15 & 8383 & 0.434511 & 161.92 & 0.6146 & 0.1223 & 0.1266 \\
8 & 17 & 33151 & 0.435215 & 182.77 & 0.6052 & 0.1223 & 0.1264 \\
9 & 19 & 131839 & 0.435774 & 203.57 & 0.5971 & 0.1223 & 0.1262 \\
10 & 21 & 525823 & 0.436229 & 224.32 & 0.5898 & 0.1223 & 0.1261 \\
\bottomrule
\end{tabular}
\end{table}

\paragraph{Away from the critical point} the convergence is exponential and
is governed by the exact correlation length. Above the critical temperature
the data are described by
\begin{equation}
\delta\xi(n)\simeq A\,n^{-p}\,e^{-2\mu n},\qquad
\mu=\ln\coth\beta J-2\beta J ,
\label{eq:offcrit}
\end{equation}
where $\mu$ is the exact inverse correlation length. With the factor
$e^{-2\mu n}$ removed, the local exponent $p$ at $\beta J=0.30$ is $1.82$
between $n=5$ and 6 and $1.93$ between $n=10$ and 11, and the product
$n^2e^{2\mu n}\delta\xi_2$ levels off (last column of Table~\ref{tab:fss});
at $\beta J=0.20$ and $0.36$ one finds $p=1.83$ at $n=9$ and $1.86$ at
$n=10$. The exponent thus tends to 2, and Eq.~\eqref{eq:offcrit} with $p=2$
is the form of the energy--energy correlation function. The free energy
stays above the exact one for all $n$, in accordance with
Eq.~\eqref{eq:schlijper}: at $\beta J=0.30$ the excess falls from
$9.4\times10^{-5}$ at $n=2$ to $1.4\times10^{-11}$ at $n=11$.

Below the critical temperature the ordered solution was followed to $n=9$ at
$\beta J=0.46$ and $0.50$, to $n=8$ at $0.55$ and to $n=7$ at $0.60$ (larger
strips reach the limit of the arithmetic there). The ratio of successive
deviations grows steadily with $n$; at $\beta J=0.50$ it is $0.277$,
$0.301$, $0.330$, $0.358$, $0.382$, $0.403$, $0.420$ for $n=3,\dots,9$ and
exceeds $e^{-4|\mu|}=0.402$ from $n=8$ on. The exponential factor is
therefore $e^{-2|\mu|n}$, as above the critical temperature ($2|\mu|$ is the
inverse correlation length of the ordered phase), and not its square. The
power of the prefactor is larger than above: with $e^{-2|\mu|n}$ removed, the
local exponent is $3.50$ at $n=9$ for $\beta J=0.50$, $3.88$ at $n=8$ for
$0.55$ and $3.92$ at $n=7$ for $0.60$, and it still increases with $n$; the
data are compatible with $p=4$ but do not fix it. The magnetisation follows
the same law with ratios larger by $0.02$--$0.03$.

\paragraph{All correlation factors converge at the same rate.} At a given
temperature the ratios of successive differences of the six quantities
listed above coincide within about 10\% (for instance $0.31$--$0.35$ at
$\beta J=0.50$ and $0.14$--$0.17$ at $\beta J=0.60$), the even ones (pairs)
converging slightly faster than the odd ones (magnetisation and triples). A
single slowly decaying correction therefore controls the whole set, and the
error estimate of the stopping criterion can be made on any one of them.
Near the critical point the geometric estimate should be replaced by the
extrapolation in $1/n$ according to Eq.~\eqref{eq:fss}.

A by-product of this analysis is that the bent and the straight three-site
correlations approach the same limit: at $n=6$ they differ by $8\cdot10^{-6}$
at $\beta J=0.46$, by $1\cdot10^{-6}$ at $\beta J=0.50$ and by less than
$10^{-6}$ at $\beta J=0.60$, whereas at the first two temperatures each of
them still differs from its extrapolated limit by $1.4\cdot10^{-3}$ and
$2.6\cdot10^{-5}$, respectively. The equality is an exact property of the model in zero field. For any
function $g$ of the spins other than $\sigma_0$ one has
$\langle\sigma_0\,g\rangle=\langle g\,\tanh(\beta J\sum_j\sigma_j)\rangle$,
where the sum runs over the four neighbours of site 0 \cite{Callen1963}. For
variables $\pm1$ the hyperbolic tangent is a combination of the four
neighbours and of their four triple products, with coefficients $a$ and $b$
such that $a+b=\tfrac14\tanh4\beta J$. With $g=\sigma_j\sigma_k$, where $j$
and $k$ are any two of the neighbours, each of the two sums gives two single
spins and two triple products, hence
\begin{equation}
\langle\sigma_j\sigma_0\sigma_k\rangle=\tfrac12\tanh(4\beta J)\,(m+t_3),
\label{eq:callen3}
\end{equation}
where $t_3$ is the correlation of three of the four neighbours of a site. The
right-hand side is the same whether $j$ and $k$ lie on one line with site 0
or at a right angle. The strips $2\times n$ do not contain a site together
with its four neighbours and satisfy the identity only in the limit, so that
the difference between the two correlations measures the error of the
approximation without reference to the exact solution. In a field the
hyperbolic tangent acquires even terms, and the two correlations are no
longer equal.

\begin{table}[ht]
\centering
\caption{Finite-size scaling along the chain $2\times n$ (strips in one
orientation). Second and third columns: critical point of the approximation
and its shift from the exact value multiplied by $n$. Columns 4--7 refer to
the ordered solution at the exact critical point: magnetisation $\xi_1$, its
local exponent $-\Delta\ln\xi_1/\Delta\ln n$ between $n-1$ and $n$ (exact
$1/8$), and the excess of the nearest-neighbour and diagonal pair correlations
over the exact values $1/\sqrt2$ and $2/\pi$, multiplied by $n$. Last column:
deviation of the nearest-neighbour correlation at $\beta J=0.30$
($\mu=0.6334$) multiplied by $n^2e^{2\mu n}$.}
\label{tab:fss}
\begin{tabular}{cccccccc}
\toprule
$n$ & $(\beta J)_c(n)$ & $n\,\Delta(n)$ & $\xi_1$ & local exp. & $n\,\delta\xi_2$ & $n\,\delta\xi_{\rm diag}$ & $n^2e^{2\mu n}\,\delta\xi_2$ \\
 & & & \multicolumn{4}{c}{at the exact $(\beta J)_c$} & at $\beta J=0.30$ \\
\midrule
2 & 0.412258 & 0.0569 & 0.7511 &  & 0.0550 & 0.0757 & 0.0699 \\
3 & 0.420842 & 0.0595 & 0.7161 & 0.1176 & 0.0564 & 0.0790 & 0.0904 \\
4 & 0.425464 & 0.0609 & 0.6910 & 0.1242 & 0.0567 & 0.0798 & 0.1014 \\
5 & 0.428341 & 0.0617 & 0.6721 & 0.1240 & 0.0569 & 0.0802 & 0.1075 \\
6 & 0.430297 & 0.0623 & 0.6572 & 0.1232 & 0.0571 & 0.0806 & 0.1111 \\
7 & 0.431712 & 0.0628 & 0.6449 & 0.1225 & 0.0573 & 0.0809 & 0.1135 \\
8 & 0.432783 & 0.0632 & 0.6345 & 0.1221 & 0.0575 & 0.0812 & 0.1151 \\
9 & 0.433622 & 0.0636 & 0.6255 & 0.1218 & 0.0576 & 0.0815 & 0.1164 \\
10 & 0.434298 & 0.0639 & 0.6175 & 0.1216 & 0.0578 & 0.0817 & 0.1174 \\
11 & 0.434854 & 0.0642 & 0.6104 & 0.1215 & 0.0580 & 0.0819 & 0.1182 \\
\bottomrule
\end{tabular}
\end{table}

\subsection{Effective fields: the interior of a cluster is bare}
\label{sec:etascaling}

The same question can be asked about the geometric factors: how do the
effective fields $\eta_\alpha(s)$ of the basic cluster behave as the cluster
grows? Here the answer is structural rather than numerical.

For the exact distribution of the infinite lattice the marginal on a finite
region $R$ has the form
\begin{equation}
\theta_R(\sigma_R)\propto e^{-\beta H_R(\sigma_R)}\,Z_{\rm out}(\sigma_{\partial R}),
\label{eq:markov}
\end{equation}
where $H_R$ contains the interactions inside $R$ and the partition function of
the outside, $Z_{\rm out}$, depends only on the spins of the boundary sites
$\partial R$ of the region (those having a neighbour outside). Comparing with
Eq.~\eqref{eq:effH}, the effective fields of every subcluster that contains at
least one interior site are equal to the bare parameters:
\begin{equation}
\eta_R(k)=\beta h,\qquad \eta_R(kl)=\beta J\ \ (\text{nearest neighbours}),\qquad
\eta_R(s)=0\ \ \text{otherwise},
\label{eq:bare}
\end{equation}
and all effects of the environment are carried by the fields of subclusters
made of boundary sites only. Enlarging the cluster moves the boundary
outwards and leaves bare fields behind it.

The CVM does not impose Eq.~\eqref{eq:bare}: the equilibrium conditions
\eqref{eq:eq} constrain only the sums $\Delta\eta_\nu$ over overlapping
clusters. Nevertheless the solution reproduces it (Table~\ref{tab:eta}). In
the $3\times4$ cluster the two central sites are interior; their fields, the
fields of the bonds attached to them, and the multi-site fields containing
them agree with Eq.~\eqref{eq:bare} within $3\cdot10^{-4}$, while the fields
on the boundary rows are of order $0.1$. The deviation of the interior fields
from their bare values is a direct, internal measure of the error of the
approximation, available without knowledge of the exact solution.

\begin{table}[ht]
\centering
\caption{Effective fields of the $3\times4$ cluster. ``Interior'' refers to
the middle row, columns 2--3 (sites with all four neighbours inside the
cluster); ``boundary'' to the same positions in the top row. Bare values
according to Eq.~\eqref{eq:bare} are given in the second column.}
\label{tab:eta}
\begin{tabular}{lccc@{\quad}ccc}
\toprule
 & \multicolumn{3}{c}{$\beta J=0.35$, $h/J=0.05$} & \multicolumn{3}{c}{$\beta J=0.46$, $h/J=0.02$} \\
Subcluster & bare & interior & boundary & bare & interior & boundary \\
\midrule
site & 0.0175 & 0.0175 & 0.0603 & 0.0092 & 0.0089 & 0.2299 \\
horizontal bond & 0.35 & 0.3500 & 0.3909 & 0.46 & 0.4599 & 0.5204 \\
vertical bond to the top row & 0.35 & 0.3500 & & 0.46 & 0.4601 & \\
pair $\cl{\oo&\xx&\oo}$ & 0 & $-1\cdot10^{-5}$ & 0.0186 & 0 & $5\cdot10^{-5}$ & 0.0307 \\
triple $\cl{\oo&\oo&\oo}$ & 0 & $<10^{-5}$ & $-0.0015$ & 0 & $2\cdot10^{-5}$ & $-0.0124$ \\
\bottomrule
\end{tabular}
\end{table}

In the chain $2\times n$ every site is a boundary site, but the two rows are
connected through the outside only around the ends of the cluster. The
fields that couple the two rows therefore behave as interior ones away from
the ends: at distance $d$ columns from the end of the $2\times6$ cluster the
vertical bond field differs from $\beta J$ by $3.3\cdot10^{-2}$,
$3.5\cdot10^{-5}$ and $4.7\cdot10^{-6}$ for $d=0,1,2$ at $\beta J=0.30$, and
the diagonal-pair and four-site fields vanish in the same way. This boundary
layer is a property of the distance to the end and does not depend on $n$; it
widens on approaching the critical point (at the exact critical point the
same three numbers are $1.1\cdot10^{-1}$, $1.7\cdot10^{-3}$,
$6.9\cdot10^{-4}$). The fields inside one row, induced by the half-plane
adjacent to it, do not vanish: besides the renormalised nearest-neighbour
field ($0.327$ instead of $0.300$ at $\beta J=0.30$) there are pair fields
decaying with the separation $r$ along the row ($8.6\cdot10^{-3}$,
$3.0\cdot10^{-3}$, $1.1\cdot10^{-3}$ for $r=2,3,4$) and multi-site fields
(the row triple).

These fields are the correlations of the lattice outside the cluster. In the
exact distribution of a strip the half-plane above a row enters through the
factor $\langle\prod_k(1+\sigma_ks_k\tanh\beta J)\rangle$, where $s_k$ is the
spin of the half-plane next to site $k$ of the row and the average is taken
over the half-plane with a free edge. Above the critical temperature in zero
field its logarithm gives, for two sites of the row at a distance $r$,
\begin{equation}
\eta(r)=\tanh^{2}\!\beta J\;C_e(r)
-\tanh^{4}\!\beta J\sum_{k\neq0,r}C_e(|k|)\,C_e(|r-k|)+\dots,
\label{eq:etaedge}
\end{equation}
where $C_e(r)$ is the correlation of two spins at a distance $r$ on the free
edge of a half-plane and the sum runs over the other sites of the row. With
$C_e$ computed by the transfer matrix for a strip 14 sites wide, at
$\beta J=0.30$ the first term gives $9.51\times10^{-3}$, $3.56\times10^{-3}$
and $1.40\times10^{-3}$ for $r=2,3,4$, the two terms give
$8.54\times10^{-3}$, $2.95\times10^{-3}$ and $1.08\times10^{-3}$, and the
fields in the middle of the strip $2\times10$ are $8.60\times10^{-3}$,
$3.00\times10^{-3}$ and $1.12\times10^{-3}$; for $r=1$ the same expression
added to $\beta J$ gives $0.3267$ against $0.3268$.

The edge correlation is known exactly \cite{McCoyWu1967}. Above the
critical temperature it decays as $r^{-3/2}e^{-\mu r}$ [their Eq.~(8.41)],
with the inverse correlation length $\mu$ of the bulk, where the power is
$-1/2$; at the critical temperature as $1/r$ [Eq.~(8.89)]; below it the
connected part decays as $r^{-3/2}e^{-|\mu|r}$ [Eq.~(8.52)], at half the rate
of the bulk correlation of the ordered phase, whose power is $-2$. The second term of
Eq.~\eqref{eq:etaedge} has the same asymptotic form as the first, so that the
pair fields along a row decay as $r^{-q}e^{-\mu r}$ with $q=3/2$. The data
agree with this. In the strip $2\times10$ at $\beta J=0.30$ the fields of the
pairs that start at the end site are $9.68\times10^{-3}$,
$3.40\times10^{-3}$, $1.28\times10^{-3}$, $5.09\times10^{-4}$,
$2.11\times10^{-4}$, $9.03\times10^{-5}$, $3.96\times10^{-5}$ for
$r=2,\dots,8$, with the ratios $0.352$, $0.376$, $0.397$, $0.414$, $0.428$,
$0.439$ against $e^{-\mu}=0.531$; the local exponent $q$ rises from $1.0$ to
$1.42$, and the values do not change between $n=8$ and $n=10$. The approach
to $3/2$ is slow in the exact edge correlation as well: its local exponent is
$1.03$ at $r=3$, $1.24$ at $r=6$ and $1.34$ at $r=11$. Below the critical
temperature the ratios are $0.532$, $0.574$, $0.604$, $0.622$, $0.626$ in the
strip $2\times9$ at $\beta J=0.50$, $0.496$, $0.521$, $0.538$, $0.538$ in
$2\times8$ at $0.55$ and $0.472$, $0.480$, $0.475$ in $2\times7$ at $0.60$
(for $r=2,3,\dots$). At the two lower temperatures they exceed
$e^{-2|\mu|}=0.442$ and $0.315$ and stay below $e^{-|\mu|}=0.665$ and
$0.561$, as the edge law requires; these strips are too short, and their
fields still depend on $n$, so that the exponent cannot be read from them.
The last ratio of each strip is distorted by the other end of the cluster and
is not included.

\section{Numerical scheme}
\label{sec:numerics}

For a given basic cluster the unknowns are the $\xi_\nu$ of all non-empty
types, and the equations are
\begin{equation}
G_\nu(\{\xi\})\equiv\Delta\eta_\nu+\beta v_\nu=0 .
\label{eq:G}
\end{equation}
One iteration consists of the following steps.
\begin{enumerate}
\item Scatter the current $\xi_\nu$ into the arrays $\xi_\beta(s)$ of the
basic cluster and of the overlap clusters, using the tables of
Sec.~\ref{sec:types}.
\item Compute the probabilities $\bth_\beta=2^{-n_\beta}\D_\beta\bxi_\beta$.
\item Compute the effective fields
$\bfeta_\beta=2^{-n_\beta}\D_\beta^{T}\ln\bth_\beta$.
\item Collect $\Delta\eta_\nu$ by Eq.~\eqref{eq:Deta} and evaluate the
residuals \eqref{eq:G}.
\item Update $\xi_\nu$ by a Newton step. The step is halved until all
probabilities lie in $(0,1)$ and the norm of the residual decreases.
\end{enumerate}
If the step cannot be made acceptable, the program reports that no physical
solution exists; this is how the region without solutions inside the binodal
is detected \cite{VT2023meta}.

Two modes are used. In the first, $\beta$ and $h$ are given and all $\xi_\nu$
are unknown. In the second \cite{VT2022}, the magnetisation $\xi_1$ and the
energy variable $\xi_2$ (or one of them) are fixed, the corresponding
equations \eqref{eq:eqIsing} are removed from the system, and $\beta h$ and
$\beta J$ are obtained afterwards from $\Delta\eta_1$ and $\Delta\eta_2$. The
second mode makes it possible to follow an isotherm through the two-phase
region.

\subsection{Jacobian}
\label{sec:jacobian}

The Jacobian $\partial G_\nu/\partial\xi_\mu=\partial\Delta\eta_\nu/\partial\xi_\mu$
is analytic. For one cluster, from Eqs.~\eqref{eq:theta} and \eqref{eq:eta},
\begin{equation}
\frac{\partial\eta_\beta(s)}{\partial\xi_\beta(s')}
=\frac{1}{4^{n_\beta}}\sum_\sigma\frac{d_\beta(\sigma,s)\,d_\beta(\sigma,s')}{\theta_\beta(\sigma)} .
\label{eq:jac0}
\end{equation}
A straightforward implementation collects the scattering tables into a
matrix $\mathbf{B}_\beta=\D_\beta\mathbf{P}_\beta$ of size
$2^{n_\beta}\times T$, where $T$ is the number of types and $\mathbf{P}_\beta$
assigns to each subcluster its type, and evaluates
$\mathbf{B}_\beta^{T}\,{\rm diag}(1/\bth_\beta)\,\mathbf{B}_\beta$. This costs
$2^{N}T^2$ operations and requires $2^{N}T$ numbers of memory for the basic
cluster of $N$ sites, which closes the road at about 14 sites.

The package does not form the matrix $\mathbf B$. The structure of the
Hadamard basis allows the same Jacobian to be assembled from tables that
depend on the geometry only and are built once, with a cost per iteration
that is a small fraction of the straightforward one; we call this the
\emph{fast Jacobian}. We do not reproduce the derivation here: the
implementation is open (files \texttt{cvm\_bulk/solver.py} and
\texttt{native/} of the repository), and the author will gladly explain it
in private correspondence. What matters for the user is the cost.
Table~\ref{tab:jac} compares the two evaluations in a NumPy implementation.
Up to 12 sites they are equivalent in practice, because the straightforward
one is a single call of an optimised matrix product. At 14 sites the fast
Jacobian is nine times faster, and at 16 sites the straightforward
evaluation is no longer feasible (the matrix $\mathbf B$ alone takes 6.6~GB),
while the fast Jacobian takes less time than the solution of the linear
system.

Once the Jacobian is cheap, the dense linear system becomes the bottleneck:
at 16 sites its factorisation takes more than half of the time of the
compiled program. For larger clusters the package therefore solves each
Newton step by preconditioned conjugate gradients, with the action of the
Jacobian on a vector computed by the same fast transforms and no matrix
stored (Newton--Krylov). This is the default method; it is the one used for
the strips $2\times9$--$2\times11$ and for the three-dimensional clusters of
Sec.~\ref{sec:sc}. Table~\ref{tab:t7} compares the three methods of the
package on one processor core. The matrix-free method is faster than the
assembled one by a factor of 30 at 830 unknowns and of 150 at $12\,542$, and
it is the only one that reaches $2\times10^{5}$ unknowns; the natural
iteration, which converges linearly, is slower by a further order of
magnitude at this temperature, which is close to the critical one.

\begin{table}[ht]
\centering
\caption{Processor time (seconds, one core of an Intel Xeon at 2.3~GHz, one
thread) of one state point: the symmetric solution at $\beta J=0.40$, $h=0$,
started from the uncorrelated state. NK: Newton--Krylov, with the kernel in
NumPy and in C; in parentheses the number of passes of conjugate gradients.
Assembled: Newton's method with the assembled Jacobian and a direct
factorisation (C kernel). Natural: natural iteration (C kernel), in
parentheses the number of iterations. All runs end at the same free energy to
twelve digits. The Fortran kernel was not available on this machine.}
\label{tab:t7}
\begin{tabular}{lrrrrr}
\toprule
Strip & unknowns & NK, NumPy & NK, C & assembled & natural \\
\midrule
$2\times6$ & 830 & 0.11 & 0.01 (186) & 0.28 & 1.7 (5298) \\
$2\times7$ & 3214 & 0.48 & 0.08 (288) & 4.2 & 39 ($38\,709$) \\
$2\times8$ & $12\,542$ & 2.8 & 0.62 (448) & 94 & --- \\
$2\times9$ & $49\,726$ & 28 & 3.8 (612) & --- & --- \\
$2\times10$ & $197\,630$ & 184 & 46 (873) & --- & --- \\
\bottomrule
\end{tabular}
\end{table}

Table~\ref{tab:solve} gives the time of a complete solution with the
assembled Jacobian on one machine.
For the clusters of 12 sites the fast Jacobian halves the time; for
$2\times7$ it reduces it from 287~s to 34~s. A compiled (Fortran)
implementation of the same scheme, linked with the same linear-algebra
library, is about twice as fast at 12 sites and only $15$--$20\%$ faster at
14 and 16 sites, where the time is dominated by the dense linear system
rather than by the Jacobian. Together
with the extended initial approximation, which needs three Newton
iterations, a state point of the $2\times8$ cluster is obtained in about
three and a half minutes on a two-core machine.

\begin{table}[ht]
\centering
\caption{Time (seconds, two cores, NumPy with OpenBLAS; a faster machine than
that of Table~\ref{tab:solve}) of one evaluation of
the Jacobian by the two methods of Sec.~\ref{sec:jacobian}, of one solution
of the linear system, and of one state point ($\beta J=0.38$, $\xi_1=0.30$)
started from the extended solution of the previous cluster of the chain
(three Newton iterations in every case, fast Jacobian).}
\label{tab:jac}
\begin{tabular}{lrcccc}
\toprule
Cluster & types & $\mathbf B^{T}\theta^{-1}\mathbf B$ & fast Jacobian & linear system & state point \\
\midrule
$2\times5$ & 226 & 0.003 & 0.002 & $<0.01$ & $<0.1$ \\
$2\times6$ & 830 & 0.14 & 0.06 & 0.01 & 0.2 \\
$2\times7$ & 3214 & 6.3 & 0.69 & 0.5 & 3.6 \\
$2\times8$ & 12542 & -- & 10.4 & 20 & 96 \\
\bottomrule
\end{tabular}
\end{table}

\begin{table}[ht]
\centering
\caption{Time (seconds) of a complete solution at one state point on one
machine (two cores, Intel Xeon 2.2~GHz, OpenBLAS). First three rows: cold
start from the uncorrelated state, 13--14 Newton iterations. Last row: start
from the extended solution of $2\times7$, three iterations. The compiled
program is a Fortran implementation of the same scheme with the fast
Jacobian; the solutions of the two programs differ by less than
$3\times10^{-8}$.}
\label{tab:solve}
\begin{tabular}{lrccc}
\toprule
Cluster & types & NumPy, $\mathbf B^{T}\theta^{-1}\mathbf B$ & NumPy, fast & compiled, fast \\
\midrule
$2\times6$ & 830 & 8.0 & 3.3 & 1.5 \\
$3\times4$ & 898 & 6.8 & 3.5 & 1.7 \\
$2\times7$ & 3214 & 287 & 34 & 29 \\
$2\times8$ & 12542 & -- & 213 & 177 \\
\bottomrule
\end{tabular}
\end{table}

The thermodynamic functions follow from the solution: the free energy from
Eq.~\eqref{eq:f0}, the entropy from Eq.~\eqref{eq:Deta}, and the
susceptibilities from the solution of the same linear system with a modified
right-hand side.

\paragraph{Reference values.} Table~\ref{tab:bc} lists the critical values of
$\beta J$; they can serve as a check for an independent implementation. They were computed with the open package of
Sec.~\ref{sec:package} and agree with the earlier ones
\cite{VT2022} to within the accuracy of the latter.

\begin{table}[htbp]
\centering
\caption{Number of types of non-empty subclusters (unknowns) and critical value
$(\beta J)_c$ of the Ising model on the square lattice for different basic
clusters, with the deviation from the exact value $\tfrac12\ln(1+\sqrt2)$.
$N$ is the number of sites of the basic cluster. The critical point is the
zero of the inverse susceptibility at vanishing magnetisation, refined by
bisection. Rectangles are taken in one orientation. $^{a}$All orientations of
the cluster are basic. $^{b}$The cross $5\times5$ is the set of 13 sites
within two steps of the central one; taken alone it has no critical point,
and neither has the rectangle $3\times5$ without corners in both
orientations.}
\label{tab:bc}
\begin{tabular}{lcrcc}
\toprule
Basic cluster & $N$ & types & $(\beta J)_c$ & deviation, \% \\
\midrule
QCA (pair) & 2 & 2 & 0.346574 & 21.36 \\
$2\times2$ & 4 & 5 & 0.412258 & 6.45 \\
K1 + $2\times2$ & 5, 4 & 11 & 0.419035 & 4.91 \\
$2\times3$ & 6 & 19 & 0.420842 & 4.50 \\
$2\times4$ & 8 & 62 & 0.425464 & 3.45 \\
$3\times4$ without corners$^{a}$ & 8 & 63 & 0.426165 & 3.30 \\
$3\times3$ without one corner$^{a}$ & 8 & 73 & 0.426242 & 3.28 \\
$3\times3$ & 9 & 85 & 0.426203 & 3.29 \\
$2\times5$ & 10 & 226 & 0.428341 & 2.80 \\
cross $5\times5^{b}$ + $3\times4^{a}$ & 13, 12 & 1681 & 0.428425 & 2.78 \\
$3\times4$ & 12 & 898 & 0.429159 & 2.62 \\
cross $4\times4$ + $3\times3$ & 12, 9 & 527 & 0.429497 & 2.54 \\
cross $4\times4$ (no corners) & 12 & 515 & 0.429561 & 2.52 \\
$3\times5$ without corners$^{a}$ + cross $4\times4$ & 11, 12 & 775 & 0.429956 & 2.43 \\
$2\times6$ & 12 & 830 & 0.430297 & 2.36 \\
$4\times4$ without two opposite corners & 14 & 3815 & 0.430471 & 2.32 \\
cross $5\times5^{b}$ + cross $4\times4$ & 13, 12 & 1309 & 0.430678 & 2.27 \\
$4\times4$ without two opposite corners$^{a}$ & 14 & 3303 & 0.431018 & 2.19 \\
$3\times5$ & 15 & 7334 & 0.431064 & 2.18 \\
$4\times4$ & 16 & 7625 & 0.431277 & 2.14 \\
$2\times7$ & 14 & 3214 & 0.431712 & 2.04 \\
$2\times8$ & 16 & 12542 & 0.432783 & 1.79 \\
$2\times9$ & 18 & 49726 & 0.433622 & 1.60 \\
$2\times10$ & 20 & 197630 & 0.434298 & 1.45 \\
$2\times11$ & 22 & 788734 & 0.434854 & 1.32 \\
\midrule
exact \cite{Onsager} & $\infty$ & & 0.440687 & 0 \\
\bottomrule
\end{tabular}
\end{table}

Among rectangles with an equal number of sites the elongated ones are more
accurate than the compact ones ($2\times6$ versus $3\times4$, $2\times8$
versus $4\times4$), as noted in Ref.~\cite{VT2022}. Non-rectangular shapes
change the picture. The $3\times3$ square without one corner (8 sites, 73
unknowns) is more accurate than the strip $2\times4$ with the same number of
sites and even slightly more accurate than the full $3\times3$ square. The
cross $4\times4$ (the $4\times4$ square without its four corners, 12 sites)
has the symmetry of the lattice and reaches $2.5\%$ with 515 unknowns, against
830 unknowns of the strip $2\times6$ ($2.4\%$) and 898 of the rectangle
$3\times4$ ($2.6\%$). The practical question is therefore the best shape of
the cluster for a given number of sites, or of unknowns; it is taken up in
Sec.~\ref{sec:which}. Sets of two different clusters are listed where they
have a critical point. The cross $5\times5$ has none when taken alone and
gives $2.27\%$ together with the cross $4\times4$, with 1309 unknowns, which
places it between the strips $2\times6$ and $2\times7$. Adding the square
$3\times3$ to the cross $4\times4$ makes it slightly worse ($2.54\%$ against
$2.52\%$). Both effects follow from the rule of Sec.~\ref{sec:which}.

\section{The package \texttt{cvm-bulk}}
\label{sec:package}

All numbers of this paper were obtained with one program, the open package
\texttt{cvm-bulk} (version 0.4.4, tag \texttt{v0.4.4}, MIT licence):
\begin{center}
\url{https://github.com/karaul/cvm-bulk}
\end{center}
It is written in Python, with NumPy and SciPy as the only dependencies, and
has a small compiled kernel in Fortran with a twin in C behind the same
interface. The kernel is built by one command and is optional: without it
the same calculations run on NumPy, several times slower. The package works
on a laptop and in a free cloud notebook; the laptop used for this paper has
an Intel Core i7-10510U processor (four cores, 1.8~GHz) and 16~GB of memory.
A user guide in the repository (\texttt{docs/guide}) shows how to define a
model, solve a state point and build an isotherm and a binodal as loops over
state points, with examples for small clusters that run in seconds.

\paragraph{What the user supplies.} A model is defined by two objects: a
lattice with its point group, and a list of basic clusters, each of them a
list of sites. Nothing is derived by hand. From these two objects the package
finds the orientations of the clusters, their overlaps and M\"obius
coefficients (Sec.~\ref{sec:geometry}), the types of the correlation
functions and the tables of the solver; it checks the sum rules and prints
the entropy formula. The lines below are a complete program. The numbers in
the comments are its output.
{\small
\begin{verbatim}
from cvm_bulk import (CVM, Lattice, rect, cross, star, box, hexagon,
                      critical_point, overlap)

sq = Lattice(2, "D4")                     # square lattice and its point group
m = CVM([cross(4)], sq, engine="auto")    # basic cluster: 4x4 without corners
print(m.n_unknowns)                       # 515
print(m.entropy_formula())                # +1 S[12] -2 S[8] -2 S[7] +4 S[6] -1 S[5]
print(critical_point(m, 0.30)[0])         # 0.429561   (exact 0.440687)
r = m.solve(0.46, m0=0.8)                 # ordered state at beta J = 0.46, h = 0
print(r.m, r.beta_f)                      # 0.817411  -0.958862   (exact m 0.814638)

tr = Lattice(2, "D6", kind="triangular")  # triangular lattice
m = CVM([hexagon()], tr, engine="auto")   # a site with its six neighbours
print(critical_point(m, 0.15)[0])         # 0.263501   (exact 0.274653)

sc = Lattice(3, "Oh")                     # simple cubic lattice
m = CVM([star(3), box(2, 2, 2)], sc, symmetrize=True, engine="auto")
print(critical_point(m, 0.15, step=0.005)[0])     # 0.218638   (star + cube)

print(overlap([rect(2, 3)], [rect(3, 2)]))        # the sites of the square 2x2
\end{verbatim}
}
\noindent With the compiled kernel the whole program runs in about one
second. The last line gives the overlap set of the strip $2\times3$ and its
rotated copy, on which Sec.~\ref{sec:which} is built. A new approximation is
a new list of sites; no formula of this paper has to be rederived for it.

\paragraph{What the package contains} is listed in Table~\ref{tab:package}.

\begin{table}[ht]
\centering
\caption{Contents of the package \texttt{cvm-bulk}.}
\label{tab:package}
{\small
\begin{tabular}{p{3.3cm}p{11.7cm}}
\toprule
Lattices and groups & square ($D_4$, $D_2$), triangular ($D_6$ and its subgroups), simple cubic ($O_h$, $D_{4h}$); a group is given by its name or as a list of operations \\
Shapes of clusters & rectangles and boxes, the star, crosses, any shape with sites removed or drawn by characters; on the triangular lattice triangles, trapezoids, hexagons, discs \\
Sets of clusters & any number of basic clusters, each in one orientation or in all orientations \\
Methods of solution & Newton--Krylov without a stored matrix (default); Newton with the assembled fast Jacobian (Sec.~\ref{sec:jacobian}); natural iteration \\
Conditions & given $\beta J$ and field; given magnetisation, with the field found afterwards \\
Initial states & closed-form solution of the elementary ring \cite{PaperII}; chain of smaller approximations (Sec.~\ref{sec:consistency}); the ring solution spread over the cluster; walk along the isotherm from the pure phase; any previous solution \\
Tools & critical point; isotherm, also inside the binodal (Sec.~\ref{sec:deg}); overlap set of two sets (Sec.~\ref{sec:which}); entropy formula; pictures of clusters for \LaTeX; exact solutions for comparison \\
Output & magnetisation, field, free energy, correlation functions of all types, probabilities of any subcluster, residual of the equations \\
Kernels & NumPy (reference), Fortran, C \\
\bottomrule
\end{tabular}}
\end{table}

\paragraph{Cost.} One pass of conjugate gradients is 7--9 times faster in
the compiled kernel than in NumPy. Times for clusters of 10--16 sites are
given in Tables~\ref{tab:jac} and \ref{tab:solve}. The strip $2\times10$
($197\,630$ unknowns) started from the chain of smaller strips is solved in
36~s at the exact critical point and in 81~s in the ordered phase at
$\beta J=0.46$ (compiled kernel, tables excluded). The largest calculation of
this paper, the strip $2\times11$ with $788\,734$ unknowns, was done on one
processor core. On the simple cubic lattice the whole paramagnetic branch
and the critical point of the sets of 20 and 23 sites take 11 and 83 minutes
on one core (Sec.~\ref{sec:sc}).

\paragraph{Reproducibility.} Every table of this paper has a script in the
directory \texttt{examples} of the repository (subdirectories \texttt{paper},
\texttt{overlap} and \texttt{triangular}), kept together with its printed
output, so that each number can be traced to the call that produced it. The
pictures of clusters are printed by the package as well. There are 55
regression tests: symmetry groups, M\"obius coefficients, critical points
against exact and published values, agreement of the kernels, of the three
methods of solution, and of the closed-form solution with the iterative one.
The package was also checked against the Fortran program used in
Refs.~\cite{VT2022,VT2023meta,VT2023het,VT2023st,VT2023kin}, with agreement to
$10^{-8}$ or better for all clusters up to 14 sites (the difference is set by
the stopping tolerance of that program).

\paragraph{Limitations.} The package treats the homogeneous phase of the
Ising model (lattice gas) with nearest-neighbour interaction on the three
lattices named above. The comments inside the code are in Russian; the
description of the repository is in English.

\paragraph{Questions.} Nothing is hidden in the code. Where the text of this
paper is brief, as for the fast Jacobian, the author is glad to explain the
details: \texttt{karaul@gmail.com}.

\section{Results: triangular lattice}
\label{sec:tri}
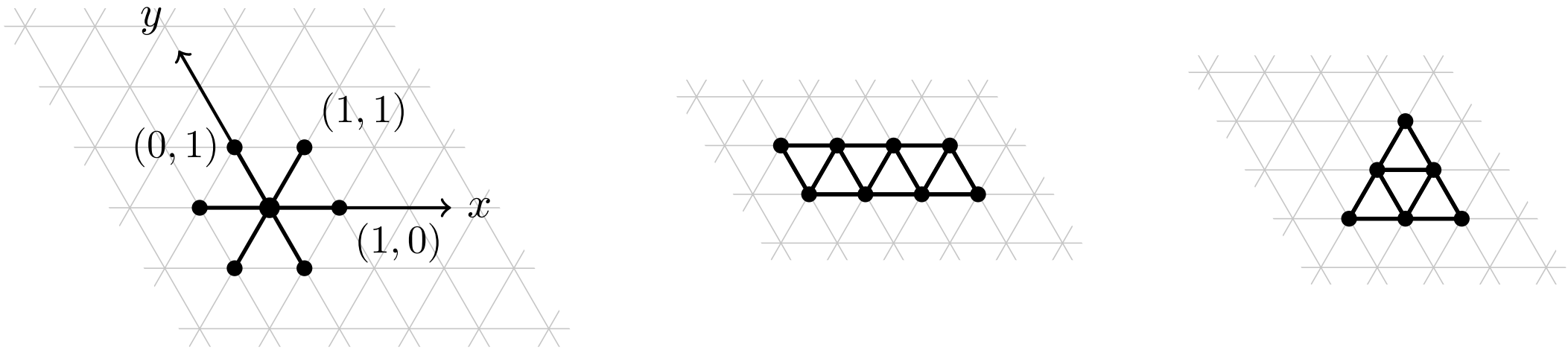
\begin{figure}[ht]
\centering
\begin{tikzpicture}[x={(0.62cm,0cm)}, y={(-0.31cm,0.53694cm)}, baseline={(current bounding box.center)}]
  \begin{scope}
  \clip (-2.3,-2.3)--(3.3,-2.3)--(3.3,3.3)--(-2.3,3.3)--cycle;
  \foreach \k in {-9,...,9} {\draw[gray!45,line width=0.3pt] (-10,\k)--(10,\k) (\k,-10)--(\k,10) (\k-10,-10)--(\k+10,10);}
  \end{scope}
  \foreach \x/\y in {1/0,0/1,1/1,-1/0,0/-1,-1/-1} {\draw[line width=1pt] (0,0)--(\x,\y); \fill (\x,\y) circle[radius=2pt];}
  \fill (0,0) circle[radius=2.6pt];
  \draw[->,line width=0.8pt] (0,0)--(2.6,0) node[right] {$x$};
  \draw[->,line width=0.8pt] (0,0)--(0,2.6) node[above left] {$y$};
  \node[below right] at (1,0) {\small $(1,0)$};
  \node[left] at (0,1) {\small $(0,1)$};
  \node[above right] at (1,1) {\small $(1,1)$};
\end{tikzpicture}\qquad
\trilattice{-1}{4}{-1}{2}{0/0,1/0,2/0,3/0,0/1,1/1,2/1,3/1}\qquad
\trilattice{-1}{3}{-1}{3}{0/0,1/0,2/0,1/1,2/1,2/2}
\caption{Triangular lattice. Left: coordinates; the axes $x$ and $y$ make an angle of $120^\circ$, and the six
neighbours of a site are $\pm(1,0)$, $\pm(0,1)$, $\pm(1,1)$. Centre and right: the strip $2\times4$ and the triangle
with a side of three sites on the lattice.}
\label{fig:triaxes}
\end{figure}

The triangular lattice is treated as the square lattice with one diagonal
added. A site is a pair of integers $(x,y)$, that is, the Eisenstein integer
$z=x+y\,\omega$ with $\omega=e^{2\pi i/3}$; the bonds between nearest
neighbours run along the three directions $(1,0)$, $(0,1)$ and $(1,1)$
(Fig.~\ref{fig:triaxes}). The squared distance between two sites is the norm
of their difference, $N(x,y)=x^2-xy+y^2$, and a bond is a pair of sites with
$N=1$. The point group $D_6$ (twelve operations) is generated by the
arithmetic of the ring, $z\to uz$ and $z\to u\bar z$, where $u$ is one of
its six units. In the package an operation is an integer $2\times2$ matrix:
multiplication by $u=a+b\tau$ corresponds to
$\bigl(\begin{smallmatrix}a&-b\\ b&a+tb\end{smallmatrix}\bigr)$ and the
conjugation to $\bigl(\begin{smallmatrix}1&t\\0&-1\end{smallmatrix}\bigr)$,
where $\tau^2=t\tau-1$. For $t=-1$ this is the triangular lattice; for $t=0$
(Gaussian integers) the same generator gives the group $D_4$ of the square
lattice. Nothing else in the solver depends on the lattice. The sum rules per
site are one site, three bonds and two elementary triangles. The exact
critical point is $(\beta J)_c=\tfrac14\ln3=0.274653$
\cite{Wannier1945,Houtappel1950}, and the exact spontaneous magnetisation is
$m^8=1-16x^6/[(1+3x^2)(1-x^2)^3]$ with $x=e^{-2\beta J}$
\cite{Potts1952}.

\paragraph{Which clusters, and in how many orientations.} A compact cluster,
close to a disc, is taken in all its orientations (group $D_6$). An elongated
cluster and a large triangle are taken in one orientation, with the lattice
group that maps the cluster onto itself and without symmetrisation. The
reason is the one found on the square lattice (Sec.~\ref{sec:which}):
different orientations of an elongated cluster meet in small clusters, which
then enter the entropy with large coefficients, whereas in one orientation
the overlaps are translations of the cluster itself and all coefficients are
$\pm1$ or $-2$. A cluster in one orientation contains bonds of all three
directions, so that the sum rules hold; the approximation is then
anisotropic. The clusters are shown in Fig.~\ref{fig:triclusters} and their
entropy formulas are collected in Appendix~\ref{app:entropy}.

\begin{figure}[ht]
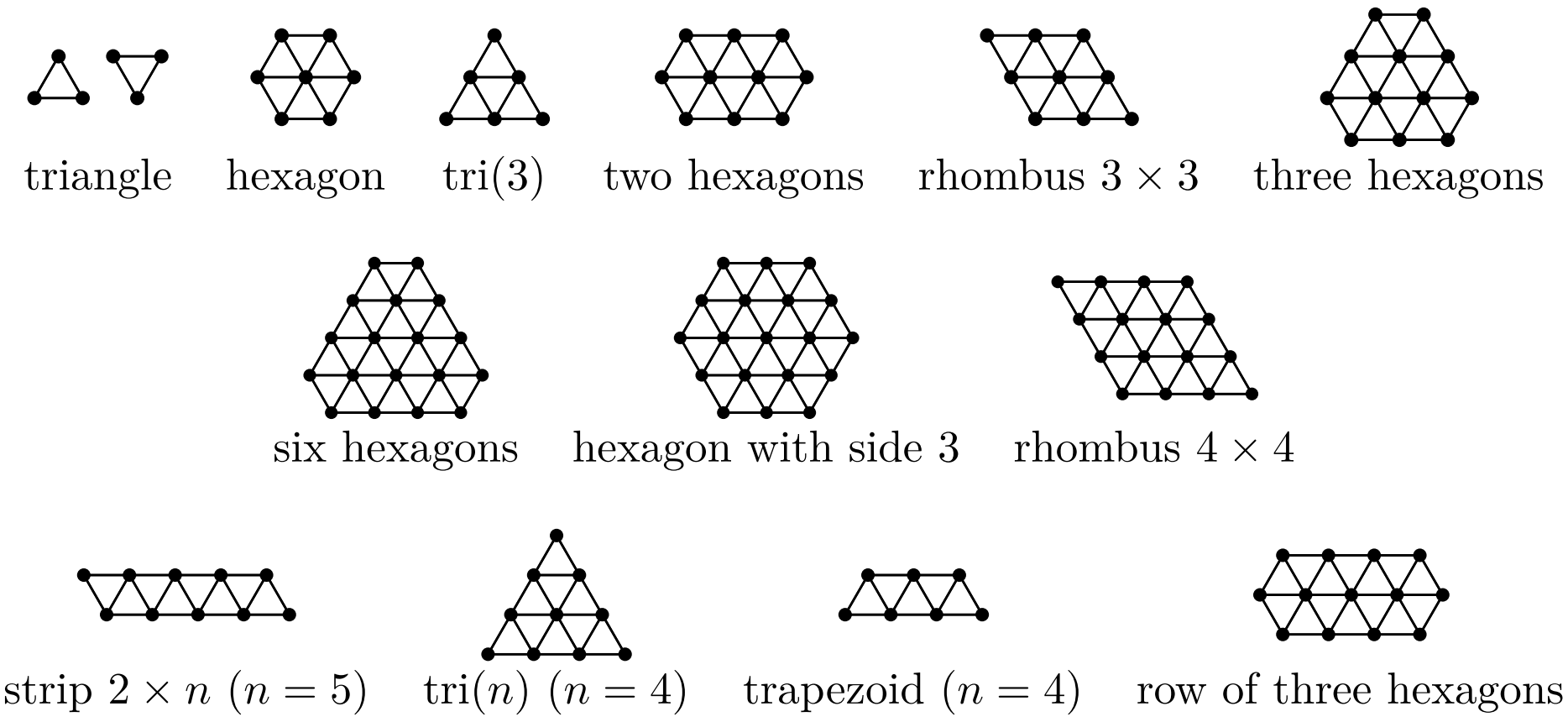

\centering
\begin{tabular}{cccccc}
\tricluster[0.38]{0/0,1/0,1/1}\ \tricluster[0.38]{0/0,0/1,1/1} & \tricluster[0.38]{0/0,0/1,1/0,1/1,1/2,2/1,2/2} & \tricluster[0.38]{0/0,1/0,1/1,2/0,2/1,2/2} & \tricluster[0.38]{0/0,0/1,1/0,1/1,1/2,2/0,2/1,2/2,3/1,3/2} & \tricluster[0.38]{0/0,0/1,0/2,1/0,1/1,1/2,2/0,2/1,2/2} & \tricluster[0.38]{0/0,0/1,1/0,1/1,1/2,2/0,2/1,2/2,2/3,3/1,3/2,3/3} \\[6pt]
{\small triangle} & {\small hexagon} & {\small tri(3)} & {\small two hexagons} & {\small rhombus $3\times3$} & {\small three hexagons}
\end{tabular}

\vspace{10pt}
\begin{tabular}{ccc}
\tricluster[0.34]{0/0,0/1,1/0,1/1,1/2,2/0,2/1,2/2,2/3,3/0,3/1,3/2,3/3,3/4,4/1,4/2,4/3,4/4} & \tricluster[0.34]{0/0,0/1,0/2,1/0,1/1,1/2,1/3,2/0,2/1,2/2,2/3,2/4,3/1,3/2,3/3,3/4,4/2,4/3,4/4} & \tricluster[0.34]{0/0,0/1,0/2,0/3,1/0,1/1,1/2,1/3,2/0,2/1,2/2,2/3,3/0,3/1,3/2,3/3} \\[6pt]
{\small six hexagons} & {\small hexagon with side 3} & {\small rhombus $4\times4$}
\end{tabular}

\vspace{10pt}
\begin{tabular}{cccc}
\tricluster[0.36]{0/0,0/1,1/0,1/1,2/0,2/1,3/0,3/1,4/0,4/1} & \tricluster[0.36]{0/0,1/0,1/1,2/0,2/1,2/2,3/0,3/1,3/2,3/3} & \tricluster[0.36]{0/0,1/0,1/1,2/0,2/1,3/0,3/1} & \tricluster[0.36]{0/0,0/1,1/0,1/1,1/2,2/0,2/1,2/2,3/0,3/1,3/2,4/1,4/2} \\[6pt]
{\small strip $2\times n$ ($n=5$)} & {\small tri($n$) ($n=4$)} & {\small trapezoid ($n=4$)} & {\small row of three hexagons}
\end{tabular}
\caption{Clusters on the triangular lattice. First two rows: compact clusters, taken in all orientations.
Last row: elongated clusters and the large triangle, taken in one orientation.}
\label{fig:triclusters}
\end{figure}

\paragraph{Elementary approximations and checks.} The pair approximation and
the elementary triangle in both orientations have the critical points
$(\beta J)_c=\tfrac12\ln\tfrac32$ and $\tfrac12\ln\tfrac53$; a cold start
reproduces both to the accuracy of the search, $10^{-9}$. For the triangle
the solution is known in closed form \cite{VT2023alg,PaperII}: at 34 points
($\beta J$ from $0.15$ to $0.33$, magnetisations of both signs) the iterative
solution at the same magnetisation differs from it by at most
$3\times10^{-12}$ in the field and in the nearest-neighbour correlation. The
rhombus $2\times2$ gives exactly the state of the triangle approximation
(magnetisation, field and free energy agree to $10^{-11}$). In the entropy
of the rhombus set, $3S_{\rm rh}-4S_{\rm tr}+S_1$, the correlation along the
long diagonal enters the entropy of the rhombus only, whose maximum at given
distributions of the two triangles is the extension of
Sec.~\ref{sec:consistency}, $S_{\rm rh}=2S_{\rm tr}-S_2$; the formula then
turns into that of the triangle, $2S_{\rm tr}-3S_2+S_1$. A step from the
triangle to the rhombus therefore adds nothing.

\paragraph{Compact sets in all orientations.} Table~\ref{tab:trifamily}
lists the sets that have a regular critical point. Unions of hexagons repeat
the formulas of the small clusters with the hexagon in the role of a site:
$S_{19}-3S_{14}+2S_{12}$ for the hexagon with a side of three sites (compare
$S_7-3S_4+2S_3$ for the hexagon) and $2S_{12}-3S_{10}+S_7$ for three hexagons
(compare $2S_3-3S_2+S_1$ for the triangle); the subscript is the number of
sites. The rhombi $2\times2$, $3\times3$, $4\times4$ give $-7.01\%$,
$-2.55\%$, $-1.32\%$; the rhombus $4\times4$ is the best of the sets
obtained, with one third of the unknowns of the 19-site hexagon.

\begin{table}[ht]
\centering
\caption{Triangular lattice, compact sets in all orientations: critical point
and its deviation from the exact $(\beta J)_c=0.274653$.}
\label{tab:trifamily}
\renewcommand{\arraystretch}{1.9}
\begin{tabular}{lccccc}
\toprule
Set & & sites & unknowns & $(\beta J)_c$ & deviation \\
\midrule
pair & \tricluster[0.24]{0/0,1/0} & 2 & 2 & 0.202733 & $-26.19\%$ \\
triangle (rhombus $2\times2$) & \tricluster[0.24]{0/0,1/0,1/1} & 3 & 3 & 0.255413 & $-7.01\%$ \\
hexagon & \tricluster[0.24]{0/0,0/1,1/0,1/1,1/2,2/1,2/2} & 7 & 22 & 0.263501 & $-4.06\%$ \\
tri(3) + hexagon & \tricluster[0.24]{0/0,1/0,1/1,2/0,2/1,2/2}\ \tricluster[0.24]{0/0,0/1,1/0,1/1,1/2,2/1,2/2} & 6, 7 & 26 & 0.264907 & $-3.55\%$ \\
two hexagons & \tricluster[0.24]{0/0,0/1,1/0,1/1,1/2,2/0,2/1,2/2,3/1,3/2} & 10 & 205 & 0.267056 & $-2.77\%$ \\
rhombus $3\times3$ & \tricluster[0.24]{0/0,0/1,0/2,1/0,1/1,1/2,2/0,2/1,2/2} & 9 & 120 & 0.267664 & $-2.55\%$ \\
three hexagons & \tricluster[0.24]{0/0,0/1,1/0,1/1,1/2,2/0,2/1,2/2,2/3,3/1,3/2,3/3} & 12 & 521 & 0.267862 & $-2.47\%$ \\
hexagon with side 3 & \tricluster[0.19]{0/0,0/1,0/2,1/0,1/1,1/2,1/3,2/0,2/1,2/2,2/3,2/4,3/1,3/2,3/3,3/4,4/2,4/3,4/4} & 19 & 41\,831 & 0.269439 & $-1.90\%$ \\
six hexagons & \tricluster[0.19]{0/0,0/1,1/0,1/1,1/2,2/0,2/1,2/2,2/3,3/0,3/1,3/2,3/3,3/4,4/1,4/2,4/3,4/4} & 18 & 37\,665 & 0.269799 & $-1.77\%$ \\
rhombus $4\times4$ & \tricluster[0.19]{0/0,0/1,0/2,0/3,1/0,1/1,1/2,1/3,2/0,2/1,2/2,2/3,3/0,3/1,3/2,3/3} & 16 & 14\,121 & 0.271026 & $-1.32\%$ \\
\bottomrule
\end{tabular}
\end{table}

The spontaneous magnetisation is given in Table~\ref{tab:trim}. Near the
critical point the sets differ in the second digit; at $\beta J=0.35$ all of
them agree with the exact value to four digits, and the rhombus $4\times4$
gives $0.9525001$ against the exact $0.9525005$. For the rhombus $4\times4$
the chain triangle $\to$ rhombus $3\times3$ $\to$ rhombus $4\times4$
converges at $\beta J=0.28$ only; the other two values were obtained from it
by continuation in $\beta J$ at $h=0$ (steps of $0.01$, two minutes for the
whole path; half the step gives the same magnetisation to $2\times10^{-11}$).

\begin{table}[ht]
\centering
\caption{Triangular lattice: spontaneous magnetisation of the compact sets.}
\label{tab:trim}
\begin{tabular}{lccc}
\toprule
Set & $\beta J=0.28$ & $\beta J=0.30$ & $\beta J=0.35$ \\
\midrule
hexagon & 0.760204 & 0.871082 & 0.952520 \\
tri(3) + hexagon & 0.755103 & 0.870560 & 0.952510 \\
two hexagons & 0.747043 & 0.869966 & 0.952502 \\
rhombus $3\times3$ & 0.743135 & 0.869621 & 0.952497 \\
three hexagons & 0.744482 & 0.869851 & 0.952501 \\
rhombus $4\times4$ & 0.732198 & 0.869484 & 0.952500 \\
\midrule
exact & 0.731052 & 0.869596 & 0.952500 \\
\bottomrule
\end{tabular}
\end{table}

\paragraph{Strips in one orientation.} A strip is taken in one orientation
with the group $C_2$ that preserves it; its entropy is the usual formula of
a strip, $s=S_{2\times n}-S_{2\times(n-1)}-S_{1\times n}+S_{1\times(n-1)}$.
All strips of Table~\ref{tab:tristrips} have a critical point, and the
branch of the isotherm that starts from the pure phase reaches $h=0$ at every
temperature of the grid ($\beta J$ from $0.20$ to $0.34$). As on the square
lattice, the critical point approaches the exact one as $1/n$: the product
$[(\beta J)_c^{\rm exact}-(\beta J)_c(n)]\,n$ is $0.0379$--$0.0380$ for
$n\ge4$, and the two-point extrapolation $8(\beta J)_c(8)-7(\beta J)_c(7)$
gives $0.27460$ against the exact $0.274653$. The magnetisation at
$\beta J=0.30$ is $0.871773$, $0.870407$, $0.869932$, $0.869746$, $0.869667$,
$0.869631$ for $n=3,\dots,8$ (exact $0.869596$). For the strips of three rows
the product still grows ($0.0269$, $0.0282$, $0.0291$), and at a close number
of sites they are slightly worse than the strips of two rows ($0.267610$ for
$3\times4$ against $0.268340$ for $2\times6$). The rhombus $3\times3$ shows
the two sides of the rule of orientations: in all orientations it gives
$0.267664$, in one orientation $0.265671$. Symmetrisation improves a compact
cluster and ruins an elongated one.

At the exact critical point every strip of two rows is already in its ordered
phase, and the pair correlations of its ordered solution can be compared with
the exact values of Kano \cite{Kano1966}: $2/3$ for nearest neighbours,
$\tfrac83(\sqrt3/\pi-\tfrac13)=0.581321$ for two sites at the distance
$\sqrt3$ and $16/9-12/\pi^2=0.561924$ for two sites at the distance $2$ along
a row. The deviations follow Eq.~\eqref{eq:fss}, as on the square lattice:
the products $n\,\delta\xi$ are $0.0592$, $0.0926$ and $0.1025$ for $n=7$ and
$0.0592$, $0.0926$ and $0.1026$ for $n=8$, and the two-point extrapolation
$8\xi(8)-7\xi(7)$ gives $0.666646$, $0.581327$ and $0.561999$. The
nearest-neighbour pair is taken along the strip; across the strip its
correlation is larger by $7\times10^{-5}$ at $n=8$.

\begin{table}[ht]
\centering
\caption{Triangular lattice, strips in one orientation. Exact
$(\beta J)_c=0.274653$.}
\label{tab:tristrips}
\begin{tabular}{lccccc}
\toprule
Strip & sites & unknowns & $(\beta J)_c$ & deviation & $[(\beta J)_c^{\rm exact}-(\beta J)_c]\,n$ \\
\midrule
$2\times2$ & 4 & 8 & 0.255413 & $-7.01\%$ & 0.0385 \\
$2\times3$ & 6 & 29 & 0.261911 & $-4.64\%$ & 0.0382 \\
$2\times4$ & 8 & 106 & 0.265165 & $-3.45\%$ & 0.0380 \\
$2\times5$ & 10 & 404 & 0.267078 & $-2.76\%$ & 0.0379 \\
$2\times6$ & 12 & 1574 & 0.268340 & $-2.30\%$ & 0.0379 \\
$2\times7$ & 14 & 6218 & 0.269236 & $-1.97\%$ & 0.0379 \\
$2\times8$ & 16 & 24\,718 & 0.269906 & $-1.73\%$ & 0.0380 \\
\midrule
$3\times3$ & 9 & 224 & 0.265671 & $-3.27\%$ & 0.0269 \\
$3\times4$ & 12 & 1754 & 0.267610 & $-2.56\%$ & 0.0282 \\
$3\times5$ & 15 & 14\,134 & 0.268824 & $-2.12\%$ & 0.0291 \\
\bottomrule
\end{tabular}
\end{table}

\paragraph{Large triangles and rows of hexagons in one orientation.} For
the triangle tri($n$) with a side of $n$ sites the entropy is the second
difference in the size, $s=S_{{\rm tri}(n)}-2S_{{\rm tri}(n-1)}+
S_{{\rm tri}(n-2)}$ (Appendix~\ref{app:entropy}).

The elementary triangle in one orientation, tri(2), is the weakest entry of
Table~\ref{tab:trisingle}: its critical point lies $22.9\%$ below the exact
one, hardly better than the pair approximation ($26.2\%$). The reason is
geometric. The triangles of one orientation cover every bond of the lattice
once but only half of its elementary triangles (the sum rule for triangles
gives 1 instead of 2), and two of them never share a bond. The set is
therefore the Husimi cactus of triangles, three at a site: a tree built of
triangles, in which the triangle itself is the only closed path. Its
critical point is known in closed form, $t^3-4t^2-4t+1=(t+1)(t^2-5t+1)=0$
with $t=\tanh(\beta J)_c$, that is $t=(5-\sqrt{21})/2$ and
$(\beta J)_c=0.21182447$; the calculation gives the same eight digits.

The second line of the table is the elementary triangle in both
orientations: the two triangles $\triangle$ and $\triangledown$, which
together contain every bond twice. This is the usual triangle approximation,
$s=2S_{\rm tr}-3S_2+S_1$. The sum rule for triangles is restored, and the
deviation of the critical point drops from $22.9\%$ to $7.0\%$ with the same
three unknowns. The numbers of this line are not the result of iterations.
They are taken from the algebraic solution \cite{VT2023alg,PaperII}: the
probability of a triangle is a product of pair factors around the ring of
three sites, the state is explicit in $a=e^{-2\beta J}$ and in one parameter
that runs along the isotherm, the critical point is $a_c=3/5$, that is
$(\beta J)_c=\tfrac12\ln\tfrac53$, and the spontaneous magnetisation is the
root of one equation in one variable. The iterative solution of the same set
reproduces them to $3\times10^{-12}$, as stated above.

The triangle tri(3) in one orientation gives the same numbers again (free
energy, field, magnetisation and correlation agree to $6\times10^{-12}$ at
five points). The reason is the one given above for the rhombus. The cluster
tri(3) consists of three elementary triangles of one orientation at its
corners and of one triangle of the other orientation in the middle, which
shares a bond with each of them. The correlations of tri(3) that do not lie
inside one of these four triangles enter the formula
$S_{{\rm tri}(3)}-2S_{{\rm tri}(2)}+S_1$ through $S_{{\rm tri}(3)}$ only,
and its maximum at given distributions of the four triangles is
$3S_{\triangle}+S_{\triangledown}-3S_2$. The formula turns into
$S_{\triangle}+S_{\triangledown}-3S_2+S_1$, the triangle approximation in
both orientations; at the computed solutions the equality
$S_{{\rm tri}(3)}=3S_{\triangle}+S_{\triangledown}-3S_2$ holds to $10^{-15}$.
The series tri($n$) thus starts, in effect, from the triangle in both
orientations, and tri(2) is the exception. A trapezoid
of two rows of $n$ and $n-1$ sites in one orientation coincides with the
strip $2\times(n-1)$ in all digits printed. Rows of hexagons give a new
series, with the entropy $S_{3n+4}-S_{3n+1}-2S_{2n+2}+2S_{2n+1}$ for a row of
$n$ hexagons (Table~\ref{tab:trisingle}). At an equal number of sites both
families are behind the strip of two rows, which has the best ratio of
accuracy to size: tri(5) gives $0.267527$ with 15 sites and the row of four
hexagons $0.269101$ with 16, against $0.269906$ for the strip $2\times8$ and
$0.271026$ for the symmetric rhombus $4\times4$.

\begin{table}[ht]
\centering
\caption{Triangular lattice, one orientation: large triangles and rows of
hexagons. The second line is the elementary triangle in both orientations,
taken from the algebraic solution \cite{VT2023alg,PaperII} and given for
comparison with tri(2). Exact $(\beta J)_c=0.274653$, exact
$m(0.30)=0.869596$.}
\label{tab:trisingle}
\begin{tabular}{lccccc}
\toprule
Cluster & sites & unknowns & $(\beta J)_c$ & deviation & $m$ at $\beta J=0.30$ \\
\midrule
tri(2) & 3 & 3 & 0.211824 & $-22.88\%$ & 0.903813 \\
$\triangle$ and $\triangledown$ (algebraic) & 3 & 3 & 0.255413 & $-7.01\%$ & 0.876199 \\
tri(3) & 6 & 17 & 0.255413 & $-7.01\%$ & 0.876199 \\
tri(4) & 10 & 187 & 0.264107 & $-3.84\%$ & 0.870844 \\
tri(5) & 15 & 5395 & 0.267527 & $-2.59\%$ & 0.869884 \\
\midrule
one hexagon & 7 & 22 & 0.263501 & $-4.06\%$ & 0.871082 \\
row of two hexagons & 10 & 263 & 0.266389 & $-3.01\%$ & 0.870124 \\
row of three hexagons & 13 & 1911 & 0.268030 & $-2.41\%$ & 0.869807 \\
row of four hexagons & 16 & 14\,719 & 0.269101 & $-2.02\%$ & 0.869688 \\
\bottomrule
\end{tabular}
\end{table}

\paragraph{Elongated clusters in all orientations fail.} The same clusters
taken in all orientations have no critical point. For the parallelograms
$2\times n$ in all six orientations with $n\ge3$ the branch of the isotherm
that starts from the pure phase reaches $h=0$, with $m=0$, only up to a
threshold, $\beta J=0.21884$, $0.21032$, $0.2084$, $0.2079$ for
$n=3,\dots,6$; beyond it the branch ends at a finite field ($h/J=0.20$--$0.47$)
at every temperature tried, up to $\beta J=0.34$. The threshold saturates
near $0.2075$ and does not approach the exact critical point. For $n=3$ the
susceptibility of the disordered solution still diverges, at
$\beta J=0.229230$, inside the region where the branch from the pure phase
no longer arrives. The triangle tri(3) in both orientations behaves in the
same way (threshold between $0.21688$ and $0.21695$, divergence of the
susceptibility at $0.226336$). For the parallelogram $3\times4$, the row of
three hexagons and the hexagon with its six second neighbours, all in all
orientations, the disordered solution itself is lost before its
susceptibility diverges: the last solutions found are at $\beta J=0.25163$,
$0.25209$ and $0.23586$, where the derivative of the nearest-neighbour
correlation with respect to $\beta J$ grows without bound (a turning point);
the probabilities stay positive there (the smallest is of order $10^{-6}$)
and the matrix of second derivatives is positive definite up to the last
point. This is the behaviour analysed in Sec.~\ref{sec:deg}: the
region of degeneracy covers the critical point. A second cluster can cure a
failing one: tri(3) in both orientations fails alone and works together with
the hexagon (Table~\ref{tab:trifamily}).

\section{Results: simple cubic lattice}
\label{sec:sc}
\begin{figure}[ht]
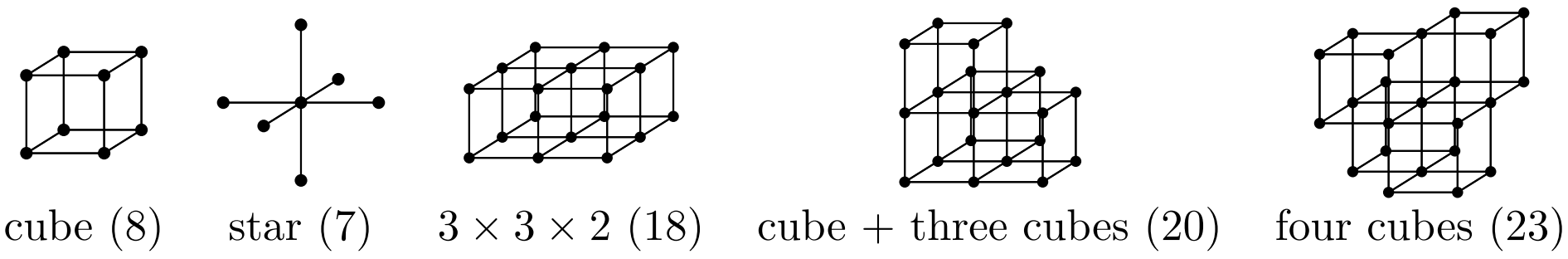

\centering
\begin{tabular}{ccccc}
\cubcluster[0.62]{0/0/0,0/0/1,0/1/0,0/1/1,1/0/0,1/0/1,1/1/0,1/1/1} & \cubcluster[0.62]{0/1/1,1/0/1,1/1/0,1/1/1,1/1/2,1/2/1,2/1/1} & \cubcluster[0.55]{0/0/0,0/0/1,0/1/0,0/1/1,0/2/0,0/2/1,1/0/0,1/0/1,1/1/0,1/1/1,1/2/0,1/2/1,2/0/0,2/0/1,2/1/0,2/1/1,2/2/0,2/2/1} & \cubcluster[0.55]{0/0/0,0/0/1,0/0/2,0/1/0,0/1/1,0/1/2,0/2/0,0/2/1,1/0/0,1/0/1,1/0/2,1/1/0,1/1/1,1/1/2,1/2/0,1/2/1,2/0/0,2/0/1,2/1/0,2/1/1} & \cubcluster[0.55]{0/0/1,0/0/2,0/1/0,0/1/1,0/1/2,0/2/0,0/2/1,1/0/0,1/0/1,1/0/2,1/1/0,1/1/1,1/1/2,1/2/0,1/2/1,1/2/2,2/0/0,2/0/1,2/1/0,2/1/1,2/1/2,2/2/1,2/2/2} \\[6pt]
{\small cube (8)} & {\small star (7)} & {\small $3\times3\times2$ (18)} & {\small cube + three cubes (20)} & {\small four cubes (23)}
\end{tabular}
\caption{Basic clusters on the simple cubic lattice (number of sites in parentheses). The 20-site cluster is a cube
with three cubes attached to the faces that meet in one of its corners; the 23-site cluster consists of four cubes
that share one site and, pairwise, an edge.}
\label{fig:scclusters}
\end{figure}

The step from two to three dimensions required one file of geometry and no
change in the solver. A site is a triple of integers, the point group $O_h$
consists of the 48 signed permutations of the coordinates, and the energy is
$-J$ per bond in each of the three directions; the forward and backward
passes, the Hadamard transform, the conjugate gradients and the mode of fixed
magnetisation work with masks and tables of types and do not know the
dimension (Sec.~\ref{sec:geometry}). The sum rules per site are one site,
three bonds and three plaquettes. Below $K=\beta J$ and $T=1/K$. The basic
clusters are shown in Fig.~\ref{fig:scclusters}.

\subsection{Classical approximations}
Table~\ref{tab:kc3d} collects the critical points, found as zeros of the
inverse susceptibility. The four published values for the small clusters
(Table~I of Ref.~\cite{Pelizzola2000}: pair, square, cube, star--cube) are
reproduced in all digits given there; for the pair this is also the exact
formula of the Bethe approximation, $K_c=\tfrac12\ln\tfrac{z}{z-2}=
\tfrac12\ln\tfrac32$. The entropy formulas printed by the package for the
first three, $3S_2-5S_1$, $3S_4-9S_2+7S_1$ and $S_8-3S_4+3S_2-S_1$, are the
known formulas of Kikuchi.

\begin{table}[ht]
\centering
\caption{Critical coupling $K_c=J/k_BT_c$ of the Ising model on the simple
cubic lattice: zeros of the inverse susceptibility, located by bisection (to
$2\times10^{-6}$ for the two last sets). Fifth column: Table~I of
Ref.~\cite{Pelizzola2000}. Deviation from the Monte Carlo value. ``One
orient.'': one orientation, with the $z$ axis distinguished and the types
formed with the group $D_{4h}$.}
\label{tab:kc3d}
{\small\setlength{\tabcolsep}{4.5pt}
\begin{tabular}{lrrccc}
\toprule
Basic clusters & sites & unknowns & $K_c$ & Ref.~\cite{Pelizzola2000} & dev., \% \\
\midrule
pair & 2 & 2 & 0.202733 & 0.20273 & 8.54 \\
square & 4 & 5 & 0.216932 & 0.21693 & 2.13 \\
cube & 8 & 21 & 0.218294 & 0.21829 & 1.52 \\
star + cube & 7, 8 & 33 & 0.218638 & 0.2187 & 1.36 \\
$2\times2\times3$, one orient. & 12 & 356 & 0.219190 & & 1.11 \\
$3\times3\times2$, one orient. & 18 & 17\,153 & 0.220003 & 0.2199 & 0.75 \\
two planes + $2\times2\times3$, one orient. & 15, 12 & 2951 & 0.220029 & & 0.73 \\
cube + three cubes at a vertex & 20 & 147\,391 & 0.220579 & & 0.49 \\
four cubes around a common site & 23 & 345\,379 & 0.220613 & & 0.47 \\
\midrule
Monte Carlo \cite{FXHD2018} & & & 0.221654626(5) & & 0 \\
\bottomrule
\end{tabular}}
\end{table}

\paragraph{Star and cube.} The three-dimensional analogue of the set
K1 + $2\times2$ consists of the star of seven sites (a site and its six
neighbours) and the cube. The star meets the cube in a tripod, a vertex of
the cube with its three neighbours along the edges (four sites, eight
orientations); two cubes meet in a face, an edge or a vertex; two stars meet
in a pair of nearest neighbours, in a diagonal pair of a face or in a site;
a tripod meets a face in a corner triple (twelve orientations). The M\"obius
equations of Sec.~\ref{sec:geometry}, taken from the larger clusters to the
smaller ones, give $a=-1$ for the tripod and the face, $+1$ for the triple,
$-1$ for the pair and $0$ for the diagonal pair and the site, so that
\begin{equation}
s=S_{\rm K1}+S_{\rm cube}-8S_{\rm tripod}-3S_{\rm face}+12S_{3}-3S_{2} .
\label{eq:starcube}
\end{equation}
These coefficients were first obtained by hand; the program gives the same.
The sum rules read $7+8-32-12+36-6=1$ for sites, $6+12-24-12+24-3=3$ for
bonds and $6-3=3$ for plaquettes. The correspondence with two dimensions is
term by term: the overlap of the star with the second cluster is the corner
triple there and the tripod here, and the face of the cube has no
two-dimensional counterpart. The set has 33 unknowns and improves on the cube
($1.36\%$ against $1.52\%$) at 33 unknowns instead of 21.

\paragraph{The star alone} fails, as in two dimensions. Its entropy is
$S_7-3S_2-6S_{2'}+12S_1$, the sum rule for plaquettes gives zero instead of
three (no cluster contains an elementary cycle of the lattice), and the sum
of the coefficients is $+4$ (Appendix~\ref{app:entropy}). The disordered
solution exists at small $K$ and is lost between $K=0.140$ and $0.145$, where
the inverse susceptibility is still large, $h/m=2.14$; the two-dimensional
star loses it at $\beta J=0.2357$.

\paragraph{Free energy.} For reference, Table~\ref{tab:f3d} gives the free
energy of the disordered phase. No exact solution exists in three dimensions,
so that the check by the sign of the error of the free energy used on the
square lattice is not available here.

\begin{table}[ht]
\centering
\caption{Simple cubic lattice: $\beta f$ at $h=0$ in the disordered phase.}
\label{tab:f3d}
\begin{tabular}{ccccc}
\toprule
$K$ & pair & square & cube & star + cube \\
\midrule
0.05 & $-0.6968956191$ & $-0.6969145923$ & $-0.6969146561$ & $-0.6969146562$ \\
0.10 & $-0.7081222470$ & $-0.7084374671$ & $-0.7084418392$ & $-0.7084418783$ \\
0.15 & $-0.7267713723$ & $-0.7284859739$ & $-0.7285423372$ & $-0.7285437884$ \\
0.20 & $-0.7527513961$ & $-0.7589317955$ & $-0.7593180896$ & $-0.7593458056$ \\
\bottomrule
\end{tabular}
\end{table}

\subsection{The 18-site approximation}
The basic cluster $3\times3\times2$ is taken in one orientation, and the
types are formed with the group $D_{4h}$ (16 operations), whose order is that
of the symmetry group of the cluster quoted in Ref.~\cite{Pelizzola2000}. The
program gives
\begin{equation}
s=S_{18}-2S_{12}-S_{9}+S_{8}+2S_{6}-S_{4},
\end{equation}
that is, the block $3\times3\times2$, the block $3\times2\times2$ in its two
orientations, the layer $3\times3$, the cube, the rectangle $3\times2$ in two
orientations and the square, which is the entropy part of Eq.~(2) of that
paper. There are
17\,153 independent correlation factors.

This is a case of the general formula \eqref{eq:block3d} of
Appendix~\ref{app:entropy} for a block $l\times m\times n$ in one
orientation, given at the end of Ref.~\cite{VT2022}: the entropy is the
mixed third difference in the three sizes of the block, as it is the mixed
second difference for a rectangle on the square lattice. The blocks of the
simple cubic lattice are therefore the natural generalisation of the
rectangles of the square lattice, and the sequential enlargement of
Sec.~\ref{sec:sequential} can be applied to them in the same way; the
cube and the 18-site block are its first two steps.

The spontaneous magnetisation is given in Table~\ref{tab:m3d}. Far from the
critical point it agrees with Table~II of Ref.~\cite{Pelizzola2000} to seven
digits. Towards $T_c$ the difference grows to $10^{-4}$, and our values are
always slightly lower. The residual of our equations at these points is
$10^{-12}$--$10^{-14}$; a possible reason, which we cannot verify, is the
natural iteration used in that work, which converges slowly near the critical
point. For the critical point we find $K_c=0.220003$ (two runs with different
grids in $K$ gave the same value), against the published $0.2199$. The
difference in the fourth digit is larger than rounding explains, and its
origin is not established; its sign agrees with that of the difference in
the magnetisation.

Table~\ref{tab:cmp18} compares the two ways of computing this approximation.
The difference in time is explained almost entirely by the hardware: the
number of operations per point, $10^{10}$--$10^{11}$, is comparable in the
two calculations, and we do not claim that the present method needs fewer.
What differs is the following. The outer steps are Newton steps, so that the
number of passes at $T=4.4$--$4.5$ is even smaller than at low temperatures
(340--430 against 2800), with a residual of $10^{-12}$--$10^{-14}$. The
residual of the equilibrium conditions is known at every point. The critical
point is obtained directly, as the zero of the inverse susceptibility. The
correlation factor of a subcluster is one for all its placements in all
clusters, so that there are fewer unknowns and no consistency conditions.
And, most important, the cluster is given by a list of sites: the same
program reproduces the five published approximations of
Table~\ref{tab:kc3d} and all the two-dimensional sets.

\begin{table}[ht]
\centering
\caption{Two ways of computing the 18-site approximation.}
\label{tab:cmp18}
{\small
\begin{tabular}{p{3.6cm}p{5.2cm}p{5.6cm}}
\toprule
 & Ref.~\cite{Pelizzola2000} & this work \\
\midrule
unknowns & 17\,676 probabilities of configurations & 17\,153 correlation factors \\
consistency of subclusters & 1134 explicit linear conditions & automatic, through the common numbering of types \\
method & natural iteration & Newton--Krylov \\
time per point & about 10 minutes (1999) & 20--170 s without a compiled kernel \\
control of accuracy & not stated & residual $10^{-9}$--$10^{-14}$ at every point \\
critical point & four digits, method not stated & zero of the inverse susceptibility, six digits in 100 s \\
a new cluster & new derivation of the free energy and of the conditions & a new list of sites \\
\bottomrule
\end{tabular}}
\end{table}

The 18-site cluster is elongated, and its approximation has a distinguished
axis. A smaller set of the same kind does as well: two crossed planes
$3\times3$ with a common line along $z$ together with the block
$2\times2\times3$ along $z$ (15 and 12 sites, 2951 unknowns,
$s=S_{15}+S_{12}-S_{10}-4S_{9}-S_{8}+2S_{6}+4S_{6'}-2S_{4}$) gives
$K_c=0.220029$, a deviation of $0.73\%$ against $0.75\%$, with eight times
fewer configurations and 5.8 times fewer unknowns. Its magnetisation differs
from the 18-site one by $10^{-7}$ at $T=3.7$ and by $10^{-3}$ at $T=4.5$,
and the anisotropy is in the sixth digit: the nearest-neighbour correlations
in the plane and along the axis are $0.212530$ and $0.212539$ at $K=0.18$.

\subsection{Two isotropic sets of 23 and 20 sites}
Both new sets are built of cubes and are taken in all orientations.

\emph{Four cubes around a common site} (23 sites). Four cubes occupy
alternate octants around a site, so that any two of them share an edge and
all four share the central site; this is the cube $3\times3\times3$ without
four of its corners, with tetrahedral symmetry (24 operations of 48), in two
orientations. The cluster contains the cross of three planes $3\times3$
(19 sites) and two cubes with a common edge (14 sites), which therefore enter
as overlaps. There are $345\,379$ unknowns; the entropy has 33 terms,
$2S_{23}-S_{19}-6S_{14}-6S_{14'}+12S_{12}-\dots-3S_4$.

\emph{A cube with three cubes on adjacent faces} (20 sites). A central cube
carries one cube on each of the three faces that meet in a vertex; in
coordinates this is the cube $3\times3\times3$ without the seven sites that
have at least two coordinates equal to 2. It is the analogue of the square
$3\times3$ without a corner, understood as a square with squares on two
adjacent sides. The symmetry of the cluster is of order 6, and all eight
orientations are taken. The cluster contains the cube, the block
$2\times2\times3$ in all three orientations and the star of seven sites.
There are $147\,391$ unknowns and 18 terms in the entropy.

For both sets the sum rules $(1,3,3)$ hold and the disordered branch passes
through the critical point without interruption (Table~\ref{tab:hm3d}):
$K_c=0.220613$ and $0.220579$, within $0.5\%$ of the Monte Carlo value
$K_c=0.221654626(5)$ \cite{FXHD2018}, against $0.75\%$ for the 18-site
approximation. The free energy of the disordered phase of the four cubes,
$-0.7285450401$ at $K=0.15$ and $-0.7455025097$ at $K=0.18$, lies below the
18-site one by $7.6\times10^{-8}$ and $1.1\times10^{-6}$. The whole
disordered branch and the critical point take 11 minutes (20 sites) and 83
minutes (23 sites) on one core.

\begin{table}[ht]
\centering
\caption{Inverse susceptibility $h/m$ on the disordered branch of the two
isotropic sets (magnetisation fixed at $m=10^{-4}$).}
\label{tab:hm3d}
\begin{tabular}{cccccccc}
\toprule
$K$ & 0.15 & 0.18 & 0.20 & 0.21 & 0.215 & 0.220 & 0.225 \\
\midrule
four cubes (23) & 1.5583 & 0.6552 & 0.2593 & 0.1132 & 0.0538 & 0.00508 & $-0.02834$ \\
cube + three cubes (20) & 1.5583 & 0.6552 & 0.2593 & 0.1132 & 0.0537 & 0.00483 & $-0.02901$ \\
\bottomrule
\end{tabular}
\end{table}

\paragraph{Ordered phase.} From an uncorrelated start the ordered solution of
these sets is not found, and switching on a field from the disordered
solution does not converge either. The branch is entered from the critical
point instead: slightly below $T_c$ the magnetisation is fixed and increased
in steps, each started from the previous solution with the odd correlation
factors rescaled, until the field needed to hold it changes sign; the
solution at $h=0$ is started from that state and is then continued in
temperature. No transfer from a smaller cluster is used. For the four cubes
at $K=0.225$ the field $h/m$ goes from $-0.0283$ at $m\to0$ through
$-0.0221$ at $m=0.30$ to zero at $m=0.4202$; the free energy of the ordered
solution, $-0.7815127676$, lies below the disordered one, $-0.7811237221$.

The magnetisation is given in Table~\ref{tab:m3d}. The values of the 20- and
23-site sets lie below the 18-site ones, as they must for approximations with
a lower critical temperature ($T_c=4.5335$ and $4.5328$ against $4.5454$),
and the difference decreases from $3\times10^{-3}$ at $T=4.4$ to
$7\times10^{-5}$ at $T=4.1$ (for the 20-site set, to $2.5\times10^{-5}$ at
$T=4.0$). The two new sets are close to each other, the
23-site values being the lower ones: they differ by $1.6\times10^{-4}$ at
$T=4.4$, $3.2\times10^{-5}$ at $4.3$, $8.6\times10^{-6}$ at $4.2$ and
$2.6\times10^{-6}$ at $4.1$, and only at $T=4.5$, the temperature closest to
their critical points, in the third digit ($0.2829$ and $0.2812$, against
$0.3066$ for 18 sites). For the 23-site set the point $T=4.0$ was not
computed: the trend is clear from the four temperatures above it, where the
difference from the 20-site set falls by a factor of three to five per step
and has reached $2.6\times10^{-6}$.

The last column of Table~\ref{tab:m3d} is the formula that Talapov and
Bl\"ote fitted to their Monte Carlo data for lattices of up to $256^3$ spins
\cite{TalapovBlote1996}; it holds for $0.0005<1-T/T_c<0.26$, with $T_c$ of the model and not of an
approximation, and its values
are those listed in Ref.~\cite{Pelizzola2000}. The 18-site approximation
exceeds it by $2.7\times10^{-5}$ at $T=4.0$, $8.4\times10^{-5}$ at $4.1$,
$2.7\times10^{-4}$ at $4.2$, $9.7\times10^{-4}$ at $4.3$ and
$4.7\times10^{-3}$ at $4.4$. For the 20-site set the excess is
$1.8\times10^{-6}$, $1.4\times10^{-5}$, $5.6\times10^{-5}$,
$2.5\times10^{-4}$ and $1.6\times10^{-3}$, smaller by a factor that grows
from 2.8 at $T=4.4$ to 15 at $T=4.0$; for the 23-site set it is
$1.1\times10^{-5}$, $4.8\times10^{-5}$, $2.2\times10^{-4}$ and
$1.5\times10^{-3}$ at $T=4.1$, $4.2$, $4.3$ and $4.4$. At $T=4.5$, which lies below the exact critical temperature
but close to those of the approximations, all three are far from the formula
($0.307$, $0.283$ and $0.281$ against $0.238$). Two reservations apply. The
figure at $T=4.0$ is at the limit of what the comparison resolves: at
$T=3.4$, near the end of the range of the fit, where the error of the CVM is
expected to be much smaller than at $T=4.0$, the formula lies
$1.2\times10^{-5}$ below the 18-site value; that the CVM is the more
accurate of the two at the lower temperatures is remarked already in
Ref.~\cite{Pelizzola2000}, where the best agreement, $10^{-7}$, is found at
$T=3.7$. And the 20- and 23-site sets are
compared here with the 18-site one only; the 32-site approximation of
Ref.~\cite{Pelizzola2014} is not included.

\begin{table}[ht]
\centering
\caption{Spontaneous magnetisation on the simple cubic lattice, $T=1/K$.
Second and third columns: the 18-site approximation $3\times3\times2$, this
work and Table~II of Ref.~\cite{Pelizzola2000}. Fourth and fifth columns: the
cube with three cubes at a vertex (20 sites) and four cubes around a common
site (23 sites). Last column: the formula of Talapov and Bl\"ote
\cite{TalapovBlote1996}, values as listed in Table~II of
Ref.~\cite{Pelizzola2000}. For the 23-site set the point $T=4.0$ was not
computed (see text).}
\label{tab:m3d}
{\small\setlength{\tabcolsep}{5pt}
\begin{tabular}{cccccc}
\toprule
$T$ & 18 sites & 18 sites \cite{Pelizzola2000} & 20 sites & 23 sites & Ref.~\cite{TalapovBlote1996} \\
\midrule
4.5 & 0.3066068 & 0.3067063 & 0.2828532 & 0.2812486 & 0.2378014 \\
4.4 & 0.4905665 & 0.4905811 & 0.4875429 & 0.4873871 & 0.4859045 \\
4.3 & 0.5891016 & 0.5891051 & 0.5883840 & 0.5883519 & 0.5881361 \\
4.2 & 0.6572405 & 0.6572414 & 0.6570285 & 0.6570199 & 0.6569722 \\
4.1 & 0.7092091 & 0.7092094 & 0.7091389 & 0.7091363 & 0.7091249 \\
4.0 & 0.7509518 & 0.7509519 & 0.7509269 & --- & 0.7509251 \\
3.7 & 0.8399256 & 0.8399256 & --- & --- & 0.8399255 \\
3.4 & 0.8972562 & 0.8972562 & --- & --- & 0.8972440 \\
\bottomrule
\end{tabular}}
\end{table}

\subsection{Sets that fail}
The rule found in two dimensions holds here as well: thin and elongated
clusters in all orientations have no critical point, and a compact cluster
of the same size does not cure them.

Crossed planes $3\times3$, which contain the star but no cube, lose the
disordered solution early: two planes (15 sites) at $K=0.180$ and three
planes (19 sites) at $0.203$; adding the cube moves the loss to $0.191$ and
$0.206$, not to the critical point. The block $2\times2\times3$ in its three
orientations (344 unknowns, $s=3S_{12}-5S_8-6S_6+12S_4+3S_3-9S_2+2S_1$) loses
the solution between $K=0.2170$ and $0.2175$, with the inverse
susceptibility levelling off before the loss (a turning point); two planes
together with this block, in three orientations, reach $0.2185$. In one
orientation the same block has an ordinary critical point,
$K_c=0.219190$ (Table~\ref{tab:kc3d}). This is the three-dimensional
counterpart of the strip $2\times4$ in both orientations, and the picture
along the isotherm is the same as in two dimensions (Sec.~\ref{sec:deg}).
At a fixed magnetisation the solution is lost at a value of $K$ that grows
with $m$: $0.2171$ for $m\to0$, $0.2191$ for $m=0.3$, $0.2263$ for $m=0.5$,
$0.2484$ for $m=0.7$. The top of the region of degeneracy is thus at $m=0$,
$K_g=0.2171$, where the inverse susceptibility is still finite
($h/m=0.064$). The branch of the isotherm that starts from the pure phase
ends at a finite field for $K=0.22$ and $0.23$ and reaches $h=0$ only for
$K\ge0.2338$, with $m\ge0.596$. There is no solution at zero field for
$0.2171<K<0.2338$, that is for $T$ between $4.28$ and $4.61$. Outside this
interval the set is accurate again: $m=0.75047$ at $T=4.0$, against
$0.75095$ and $0.75093$ of the 18- and 20-site approximations
(Table~\ref{tab:m3d}).

Four cubes can also be glued in another way: a central cube with cubes on two
opposite faces and on one side face, which is a bar $2\times2\times4$ with a
block of four sites on the middle of a side (20 sites, 12 orientations,
$227\,406$ unknowns). This flat cluster, the T-shaped cluster of ten sites in
two layers, has no critical point: the disordered branch is followed to
$K=0.217$, where $h/m=0.0358$, and is lost before $0.218$, at the same place
as for the block $2\times2\times3$ in three orientations. Up to $K=0.19$ its
$h/m$ and free energy agree with those of the compact 20-site cluster in
five to six digits. Taking both 20-site clusters together (20 basic clusters
with orientations, $363\,650$ unknowns, 31 terms) does not help: the branch
is lost between $0.2170$ and $0.2172$. The two-dimensional analogues
predicted both outcomes, the square $3\times3$ without a corner works and the
T-shaped cluster of ten sites does not. ``Lost'' means here that Newton's
method fails on continuation in $K$; the turning point was traced for the
block $2\times2\times3$ only, and only this block was followed along the
isotherm from the pure phase; the two 20-site sets were not.

The largest CVM cluster used so far on this lattice is, to our knowledge, the
$4\times4\times2$ block of 32 sites of Ref.~\cite{Pelizzola2014}, treated by
generalised belief propagation. That work computes the spontaneous
magnetisation for $K\ge0.223$ and extrapolates over the sequence
$2\times2\times2$, $3\times3\times2$, $4\times4\times2$, the
three-dimensional counterpart of the strips (slabs two layers thick, which
by Refs.~\cite{Schlijper1984,Schlijper1985} need to grow in two dimensions
only; the series $L\times L\times2$ was proposed in
Ref.~\cite{Pelizzola2000} as the generalisation of series C); it reports about
$2.5\times10^{8}$ variables after the use of symmetry, about half an hour per
iteration on one processor and about a week for the point closest to the
critical one. That paper gives no critical point of the 32-site approximation,
so that a direct comparison of $K_c$ is not possible. The present sets are smaller (20 and 23 sites) and are not claimed
to be more accurate than the 32-site one. Their merit is different: they are
isotropic, the whole paramagnetic branch and the critical point are obtained
in 11 and 83 minutes on one core, and no derivation specific to the cluster is
needed.

At the critical point the tensor renormalisation group is far more accurate.
The coarse-graining scheme of Xie \emph{et al.} \cite{Xie2012} (HOTRG) with
$D=16$ states per bond gives $T_c=4.511544$ from the internal energy and
$4.511546$ from the magnetisation, that is $K_c=0.221654$, which differs from
the Monte Carlo value by $5\times10^{-6}$ in relative units, against
$0.47\%$ for the best set of Table~\ref{tab:kc3d}. Its cost grows as
$D^{11}$ in time and $D^{6}$ in memory, and the critical temperature does not
vary monotonically with $D$; it settles for $D\ge13$. In two dimensions the
same method with $D=24$ gives the free energy at the critical point with a
relative error below $10^{-7}$, against $2.8\times10^{-5}$ for the strip
$2\times11$ (Sec.~\ref{sec:scaling}). The cluster variation method does not
compete in this respect. What it gives is of a different kind: a free energy
that is an explicit function of the probabilities of a cluster, so that all
correlation functions of the cluster, the isotherm in a field at a prescribed
density and the branches inside the binodal are obtained from the same
solution, in minutes on one core, for a set of clusters that is given by a
list of sites.

\section{Which cluster sets work}
\label{sec:which}
A general solver makes it easy to try a new set of basic clusters, and many
plausible sets turn out to be worse than their parts or to have no solution
at all near the critical point. This section gives a rule that explains
most of these observations.

\subsection{The overlap identity}
\begin{figure}[ht]
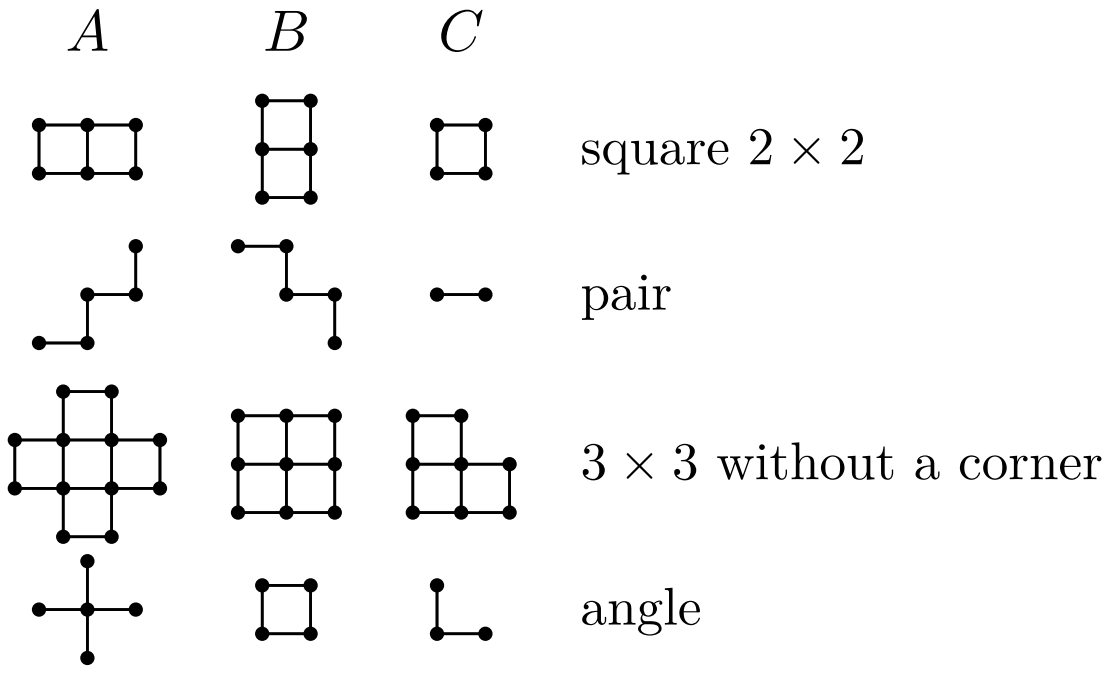

\centering
\begin{tabular}{cccl}
$A$ & $B$ & $C$ & \\[4pt]
\sqcluster[0.32]{0/0,0/1,1/0,1/1,2/0,2/1} & \sqcluster[0.32]{0/0,0/1,0/2,1/0,1/1,1/2} & \sqcluster[0.32]{0/0,0/1,1/0,1/1} & {\small square $2\times2$} \\[10pt]
\sqcluster[0.32]{0/0,1/0,1/1,2/1,2/2} & \sqcluster[0.32]{0/2,1/1,1/2,2/0,2/1} & \sqcluster[0.32]{0/0,1/0} & {\small pair} \\[10pt]
\sqcluster[0.32]{0/1,0/2,1/0,1/1,1/2,1/3,2/0,2/1,2/2,2/3,3/1,3/2} & \sqcluster[0.32]{0/0,0/1,0/2,1/0,1/1,1/2,2/0,2/1,2/2} & \sqcluster[0.32]{0/0,0/1,0/2,1/0,1/1,1/2,2/0,2/1} & {\small $3\times3$ without a corner} \\[10pt]
\sqcluster[0.32]{0/1,1/0,1/1,1/2,2/1} & \sqcluster[0.32]{0/0,0/1,1/0,1/1} & \sqcluster[0.32]{0/0,0/1,1/0} & {\small angle}
\end{tabular}
\caption{The overlap set $C$ of Eq.~\eqref{eq:overlap} for four pairs of sets: the largest intersections of a
cluster of $A$, in all its translations, with a cluster of $B$. First row: the strip $2\times3$ and its rotated
copy meet in the square. Second row: the zigzags along the two diagonals meet in single bonds. Third and fourth
rows: the pairs for which a second cluster helps.}
\label{fig:overlap}
\end{figure}

In the cumulant form of the CVM \cite{Morita1957,An1988} the entropy of an
approximation is the sum of the entropy cumulants of all clusters that fit
into at least one basic cluster. Denote this family of subclusters by
$I(A)$ for a set of basic clusters $A$. For two sets $A$ and $B$,
$I(A\cup B)=I(A)\cup I(B)$, and $I(A)\cap I(B)$ consists of the clusters
that fit into an intersection of a cluster of $A$ with a (translated)
cluster of $B$. Hence
\begin{equation}
s[A\cup B]=s[A]+s[B]-s[C],
\label{eq:overlap}
\end{equation}
where $C$ is the set whose basic clusters are the maximal intersections of
the clusters of $A$, in all translations, with the clusters of $B$. The
identity holds for arbitrary cluster probabilities, not only at
equilibrium. Examples of the set $C$ are shown in
Fig.~\ref{fig:overlap}. Two instances of it are in the paper of Kikuchi and Brush
\cite{KikuchiBrush1967}, who quote T.~Watari: with $A$ a cluster in one
orientation and $B$ the same cluster rotated, the entropy of the $2\times3$
rectangle in both orientations is twice that of the rectangle in one
orientation minus the entropy of the square approximation, and likewise for
the angle of three sites and the pair. These authors noted that the
``correction factor'' degrades the approximation and called it strange but
true. To our knowledge the general statement \eqref{eq:overlap} and its
consequences for the error have not been formulated; the reviews and the
work on the choice of regions that we have consulted
\cite{Morita1957,An1988,Schlijper1983,Schlijper1984,Schlijper1985,Schlijper1988,Pelizzola2005,YFW2005,Welling2004} do not contain
them.

\subsection{First-order rule for the error}
The energy is the same in the three functionals, so that
$F_{A\cup B}(\xi)=F_A(\xi)+F_B(\xi)-F_C(\xi)$ for any set of correlation
functions $\xi$. At the equilibrium $\xi^*$ of the set $A\cup B$
\begin{equation}
f_{A\cup B}=f_A+f_B-f_C+\bigl(\delta_A+\delta_B-\delta_C\bigr),\qquad
\delta_X=F_X(\xi^*)-f_X ,
\label{eq:errrule}
\end{equation}
where $f_X$ is the equilibrium free energy of the set $X$ and $\delta_X$ is
of second order in the difference of the two equilibria. To first order the
errors add in the same way,
$\mathrm{err}[A\cup B]\simeq\mathrm{err}[A]+\mathrm{err}[B]-\mathrm{err}[C]$:
\emph{the error of the overlap set is subtracted}. A set made of two good
approximations is therefore bad when their overlap is a coarse one.

Table~\ref{tab:overlap} checks the rule on the square lattice at
$\beta J=0.30$, where the exact free energy is known. The set $C$ was built
by the program as the closure of the intersections. The identity
\eqref{eq:overlap} holds to $10^{-15}$ in every case, and the remainder is
equal to $\delta_A+\delta_B-\delta_C$.

\begin{table}[ht]
\centering
\caption{Error of $\beta f$ at $\beta J=0.30$ in units of $10^{-6}$
(positive: above the exact value) for composite sets $A\cup B$, their parts
and the overlap set $C$; ``forecast'' is $\mathrm{err}[A]+\mathrm{err}[B]-\mathrm{err}[C]$.
All orientations of a cluster are included unless stated otherwise.
$3\times3^{-}$: the square without one corner; $4\times4^{=}$: the square
without two opposite corners; $3\times5^{\times}$: the rectangle without its
four corners.}
\label{tab:overlap}
{\small\setlength{\tabcolsep}{4pt}
\begin{tabular}{llrrrrr}
\toprule
$A\cup B$ & $C$ & err$[A]$ & err$[B]$ & err$[C]$ & forecast & err$[A\cup B]$ \\
\midrule
cross $4\times4$ + $3\times3$ & $3\times3^{-}$ & $+0.121$ & $+1.481$ & $+1.475$ & $+0.126$ & $+0.126$ \\
$4\times4^{=}$, two orientations & composite & $+0.063$ & $+0.063$ & $+0.090$ & $+0.036$ & $+0.036$ \\
$3\times5^{\times}$ + cross $4\times4$ & 9 sites & $-3.826$ & $+0.121$ & $-3.773$ & $+0.068$ & $+0.090$ \\
$3\times4$ + $4\times3$ & $3\times3$ & $+0.215$ & $+0.215$ & $+1.481$ & $-1.051$ & $-1.152$ \\
$3\times3^{-}$ + $2\times4$ (one orient.) & $2\times3$ (one orient.) & $+1.475$ & $+1.655$ & $+11.648$ & $-8.52$ & $-9.19$ \\
$2\times3$ + $3\times2$ & $2\times2$ & $+11.65$ & $+11.65$ & $+93.83$ & $-70.5$ & $-77.3$ \\
$2\times4$ + $4\times2$ & $2\times2$ & $+1.66$ & $+1.66$ & $+93.83$ & $-90.5$ & $-99.2$ \\
$2\times5$ + $5\times2$ & $2\times2$ & $+0.26$ & $+0.26$ & $+93.83$ & $-93.3$ & $-102.4$ \\
\bottomrule
\end{tabular}}
\end{table}

\subsection{Consequences}
\emph{Elongated clusters must be taken in one orientation.} The rotated
copy of the strip $2\times n$ meets the strip in the square $2\times2$, so
that the set of both orientations is twice the strip minus the coarsest
approximation of the hierarchy: the error $+1.7\times10^{-6}$ of $2\times4$
becomes $-99\times10^{-6}$, and the set has no critical point at all. For
the zigzag the effect is stronger: the two diagonal orientations meet in
single bonds, the pair approximation is subtracted, and for every $L$ from 1
to 4 the solution is lost near $\beta J=0.24$ (for $L=1$ this is the angle
approximation A$_3$ of Ref.~\cite{KikuchiBrush1967}, discussed below). The same mechanism is
found for elongated clusters in all orientations on the triangular lattice
(Sec.~\ref{sec:tri}) and on the simple cubic lattice. There the block
$2\times2\times3$ and each of its rotated copies meet in the cube, so that
the set of three orientations is three blocks minus two cubes,
$s=3s[2\times2\times3]-2s[2\times2\times2]$; the formulas printed by the
package coincide term by term. The exact free energy is not known, but the
rule can be checked on the approximations themselves: at $K=0.20$ one finds
$\beta f=-0.7593658$ for the block in one orientation, $-0.7593181$ for the
cube and $-0.7594810$ for the three orientations, that is a shift of
$-1.15\times10^{-4}$ on adding the two orientations, against the first-order
estimate $2(f_{\rm block}-f_{\rm cube})=-0.95\times10^{-4}$. The cube has
$K_c=0.218294$, the block in one orientation $0.219190$, and the set of three
orientations loses its disordered solution before a critical point is
reached (Sec.~\ref{sec:sc}). This is the
quantitative content of the remark of Kikuchi and Brush that the anisotropic
construction is more efficient than the isotropic one.

\emph{Table~I of Kikuchi and Brush.} We recomputed the twelve
approximations of Table~I of Ref.~\cite{KikuchiBrush1967} from the
degeneracy factors printed there, with a separate short program that does
not use the package. With $H=\exp[2(\beta J)_c]$, the equalities of that
table ($H_{\rm A_2}=H_{\rm B_1}=H_{\rm A_1}=2$ and
$H_{\rm B_3}=H_{\rm B_2}=H_{\rm C_1}=H_{\rm A_4}=(5+\sqrt{17})/4$) and
the value computed there for B$_4$ ($2.32967$ against $2.32969$) are
reproduced. Three entries, for which that paper gives no numbers, are not.

(i) For the angle approximation A$_3$ the table has
$H_{\rm A_1}<H_{\rm A_3}<H_{\rm A_4}$. In the disordered state its
equations reduce to
\begin{equation}
y^2+y=2x^2,\qquad
\beta J=\ln\frac{1+y+2x}{1+y-2x}-\frac32\ln\frac{1+x}{1-x},
\label{eq:A3}
\end{equation}
where $x$ and $y$ are the correlations of nearest and of second neighbours.
The function $\beta J(x)$ has a maximum at $x=\sqrt{10}/8$, $y=1/4$,
\begin{equation}
(\beta J)_{\max}=\ln\frac{5+\sqrt{10}}{5-\sqrt{10}}
-\frac32\ln\frac{8+\sqrt{10}}{8-\sqrt{10}}=0.236852 ,
\end{equation}
that is $H=1.6059$, below the value $H_{\rm A_1}=2$ of the pair
approximation. The susceptibility stays finite on the whole curve, and a
search from random starts at larger $\beta J$ finds no stationary point
with $x>0$, with or without magnetisation: A$_3$ has no Curie point. The
reason can be read off the degeneracy factor: the sum of its exponents
assigns the entropy $+\ln2$ per site to the equal mixture of the two fully
ordered states, against $0$ for A$_4$, A$_5$, A$_6$ and the series B and C,
and $-\ln2$ for the pair approximation. This mixture, a point on the
boundary of the domain, then has the free energy $-2\beta J-\ln2$ per site,
below that of the disordered solution at every $\beta J>0$. This is an
instance of a general statement \cite{Schlijper1988}: as $T\to0$ the CVM
selects, among the cluster distributions of the lowest energy, the one with
the largest CVM entropy. For a ferromagnet on a connected cluster these
distributions are the mixtures of the two ordered configurations with
weights $p$ and $1-p$. Every cluster entropy is then the entropy of mixing,
and the CVM entropy is $-[p\ln p+(1-p)\ln(1-p)]$ times the sum of the
coefficients of the formula. A positive sum selects the equal mixture, with
no magnetisation and a residual entropy; a zero or negative sum does not
favour the mixture.

(ii) The table has $H_{\rm A_5}<H_{\rm C_2}$. We find
$H_{\rm A_5}=2.33519$ and $H_{\rm C_2}=2.32032$
[$(\beta J)_c=0.424047$ and $0.420852$]: the susceptibility of the
isotropic set diverges closer to the exact point. The statement of the text
of Ref.~\cite{KikuchiBrush1967} that C$_2$ is the better approximation is
nevertheless correct, and in a stronger sense than the Curie point: the
error of the free energy at $\beta J=0.30$ is $+11.6\times10^{-6}$ for C$_2$
and $-77.3\times10^{-6}$ for A$_5$, and A$_5$ has no ordered solution in
a wide interval of temperatures below its Curie point
(Sec.~\ref{sec:deg}).

(iii) The equalities proposed there with a question mark,
$H_{\rm B_4}=H_{\rm A_6}$ and $H_{\rm C_2}=H_{\rm A_6}$, do not hold:
$H_{\rm A_6}=2.34528$.

Our strips differ from series C in one respect. Correlation functions
related by any symmetry of the lattice are taken equal, which adds to
C$_n$ the condition that the nearest-neighbour correlations along and across
the strip coincide. For $2\times3$ this moves $(\beta J)_c$ from $0.420852$
to $0.420842$; the difference is $1.1\times10^{-5}$ for $2\times4$ and
decreases to $3\times10^{-6}$ for $2\times9$, and the magnetisation at the
exact critical point changes by $(1$--$3)\times10^{-5}$. The statements
\eqref{eq:schlijper} remain valid with this condition: it restricts the
variation, so that the free energy can only increase; the exact state
satisfies it, so that the limit is the same; and it is preserved by the
Markov extension on which the proof of monotonicity rests.

\emph{A second cluster helps when the overlap is as good as the parts, or
as bad as one of them.} Adding the square $3\times3$ to the cross $4\times4$
changes the error by $+0.006\times10^{-6}$, which is exactly the difference
between the square and the square without a corner (the overlap). Adding the
square $2\times2$ to the star K1 cures the latter: at $\beta J=0.20$ the
errors of K1 and of the overlap set (the angles of three sites) are
$-2480\times10^{-6}$ and $-2473\times10^{-6}$, they cancel, and the error of
K1 with the square is $+0.25\times10^{-6}$.

\emph{Neither the susceptibility nor the sign of the error is a criterion.}
For $2\times3$ and $3\times4$ in both orientations (errors
$-77\times10^{-6}$ and $-1.15\times10^{-6}$) the susceptibility of the
disordered solution diverges at a regular point, $\beta J=0.424047$ and
$0.438173$, the former closer to the exact value than for the strip
$2\times3$. Nevertheless these sets fail: the ordered solution that branches
off ends shortly after, and there is an interval of temperatures without an
ordered phase. What separates them from the working sets is the position of
the region of degeneracy, to which Sec.~\ref{sec:deg} is devoted. The sign of
the error alone is not a criterion either, since hierarchies that are proved
to converge are known with both signs: those of
Refs.~\cite{Schlijper1983,Schlijper1984} approach the exact free energy from
below, and series C approaches it from above \cite{Schlijper1985}.

The sign does carry one piece of rigorous information. By the variational
principle, the free energy of an approximation is an upper bound whenever the
cluster distributions that minimise it can be extended to a
translation-invariant state of the lattice whose entropy is not smaller than
the CVM entropy; this is how the bound for series C is proved
\cite{Schlijper1985}. A free energy below the exact one therefore shows that
no such extension exists: either the distributions are not the restriction
of any state of the lattice, or the formula overestimates the entropy. The
opposite case was noted by Morita \cite{Morita1957}: when the cumulants
neglected by the approximation vanish for the equilibrium state itself, the
variation gives a free energy that is not above the exact one (the functional
is then exact on that state, and the minimum over all compatible cluster
distributions cannot lie above it). In
Table~\ref{tab:overlap} this is the case for the strips in both orientations
and for $3\times4$ with $4\times3$, the sets that fail, and also for the
rectangle $3\times5$ without its corners ($-3.8\times10^{-6}$) and for the
composite set of the fifth line ($-9.2\times10^{-6}$), while the
strips in one orientation, the squares and the cross $4\times4$ have a
positive error.

\emph{Known criteria do not separate these sets.} All sets of
Table~\ref{tab:overlap} satisfy the sum rules for sites and bonds and the
counting heuristics of Ref.~\cite{YFW2005}, and all contain the shortest
cycles of the lattice. A convexity criterion cannot
separate them either: a convex free energy has a single minimum at every
temperature, so that every set with a critical point violates it.

\emph{The extension problem.} The rigorous form of the question is due to
Schlijper \cite{Schlijper1985,Schlijper1988}. The CVM varies over cluster
distributions that agree on the overlaps, and not every such set of
distributions is the restriction of a state of the whole lattice; when the
minimum is attained outside the extendable ones, the result need not be
physical. That more clusters do not always help was known early: Morita
wrote that the approximation generally becomes better when more clusters are
kept, and noted that an exception is contained already in the first paper of
Kikuchi \cite{Kikuchi1951,Morita1957}. Schlijper remarked that some CVM
approximations had been reported to give nonsensical results instead of an
improvement on an approximation with a smaller basic cluster or a smaller
number of basic clusters, named a violation of extendability (his
compatibility assumption) as the possible cause \cite{Schlijper1985}, and
later related the
extension problem to tiling problems, which are undecidable, with the
conclusion that no general finite procedure can single out the extendable
distributions \cite{Schlijper1988}. A general criterion
that would sort all sets in advance is therefore not to be expected.
Particular cases can be decided. For the square approximation of an Ising
model on the square lattice in its disordered phase, the product of the
square, pair and site distributions with the CVM exponents is a normalised
distribution on a finite lattice with open boundaries only when the
correlation of second neighbours equals the square of that of nearest
neighbours; this holds on the disorder variety of the model with competing
interactions, where the approximation is exact and all strips $2\times L$ of
series C give the same result \cite{Pelizzola2000b}. The
overlap identity \eqref{eq:overlap} is not such a criterion. It answers a
narrower question, and answers it quantitatively: what is lost when a second
cluster, or a second orientation, is added to a given one.

\emph{The best shape at a given number of sites} is, among the sets we have
tried, the zigzag of Kikuchi and Brush in one diagonal orientation
(Table~\ref{tab:zigzag}): nine sites give the critical point of the strip
$2\times6$ (12 sites) and a better one than the cross $4\times4$ (12 sites)
or the square $3\times3$; among clusters with the symmetry of the lattice
the cross $4\times4$ and the square $3\times3$ without a corner are the most
economical.

\section{The region of degeneracy}
\label{sec:deg}

At a given magnetisation (density) inside the binodal the equations of the
method lose their solution below a certain temperature. This was found in
Ref.~\cite{VT2023meta}, where the corresponding part of the plane of density
and temperature was called the region of degeneracy. For the $2\times2$
cluster its boundary is known in closed form \cite{VT2023alg,VT2023meta}: it is the line
on which the probability of an unlike pair vanishes, $\theta_{AB}=0$, and its
top lies at the centre, $\theta_A=\tfrac12$, at
$\beta_gJ=\tfrac12\ln3=0.549306$, that is $\beta_g/\beta_c=1.3324$. For the
strips $2\times n$, $n\le8$, the top was located numerically in
Ref.~\cite{VT2023meta} and found to approach the critical point as the strip
grows. In this section the region is recomputed with the present solver, the
mechanism of the loss is identified, and it is shown that the position of the
region relative to the critical point separates the sets of basic clusters
that work from those that fail.

The study of this region is a problem of its own, and the present section
does not exhaust it. The results given below are first results, meant to
state the problem. They show at the same time that the package provides what
such a study requires: the solution can be followed in temperature at a fixed
density, along the isotherm in the density or in the field, and through
turning points by pseudo-arclength continuation, and the Jacobian can be
assembled and its eigenvalues computed wherever the nature of a point has to
be decided.

To our knowledge the loss of the solution was not described before
Ref.~\cite{VT2023meta}. The nearest observations in the literature are of
three kinds. First, Kikuchi observed on the triangular lattice that the van
der Waals loop of the pressure--density isotherm shrinks as the approximation
is improved and tends to the flat coexistence line \cite{Kikuchi1967tri}. As
far as we can tell, this tendency was not connected with the loss of the
solution inside the loop (for the $2\times2$ cluster, on the line
$\theta_{AB}=0$), and the temperature of degeneracy, a third characteristic
temperature at a given density besides those of the binodal and the
spinodal, does not appear in that work or in later ones. Second, the natural iteration method, with which most
CVM calculations have been made, lowers the free energy at every step
\cite{Kikuchi1974}, and this has been proved for the common approximations,
the series B and C among them \cite{Pretti2005}; the proof concerns the
iteration and does not address the existence of a solution with positive
probabilities at a given density. Third, for the pair approximation a
minimum cannot lie on the boundary of the domain of probabilities: all local
minima of the Bethe free energy have strictly positive probabilities
\cite{Khoo2025}, in agreement with the continuous loop of the quasi-chemical
isotherm, which has no region of degeneracy \cite{VT2023meta}. The region of
degeneracy is thus a property of the approximations with closed clusters. Its
counterpart in message passing is discussed in Sec.~\ref{sec:gbp}.

The method of solution may explain why the loss was not noticed: the natural
iteration gives no sign of it. Inside the region the natural iteration of the
present package goes on lowering the free energy, while the smallest
probability drifts to zero and the residual of the equations stays finite.
For the $2\times2$ cluster at $\theta_A=\tfrac12$ and $\beta J=0.56$ it
settles at $\theta_{AB}\approx10^{-8}$ with the free energy $-2\beta J$ of
the state without unlike pairs and a residual of $0.06$. For $2\times6$ at
$\theta_A=\tfrac12$ and $1.20\,\beta_c$ the free energy still decreases by
$3\times10^{-9}$ per step after $3\times10^{4}$ steps, with a residual of
$0.014$ and a smallest probability of $10^{-13}$. A stopping test on the
change per step with a tolerance of $10^{-8}$ accepts both states. The loss
is evident in the closed-form solution of the $2\times2$ cluster
\cite{VT2023alg,VT2023meta} and, for larger clusters, in Newton's method with
the Jacobian, which finds no solution at these points and whose smallest
eigenvalue goes to zero on the way to the loss (see below).

\subsection{Definition and method}
Two paths are used. (i) At a fixed magnetisation $m$, $\theta_A=(1+m)/2$, the
solution is continued in $\beta J$ upwards; a failed step is halved down to
$2\times10^{-5}$. $\beta_{\rm loss}(m)$ is the last value at which a solution
with positive probabilities and a residual below $10^{-7}$ is obtained, and
$\beta_g=\min_m\beta_{\rm loss}(m)$ is the top of the region. (ii) At a fixed
temperature the branch of the isotherm is followed from the pure phase,
either in density with a tangent predictor or in the field from a strong
field down to $h=0$; the threshold is the temperature at which the branch
stops passing through. To exclude artefacts of the minimisation, the path (i)
was repeated by Newton's method with the assembled Jacobian and a direct
factorisation, which converges to saddle points as well, and the eigenvalues
of the Jacobian at fixed magnetisation were computed at every solution.

\subsection{Regular sets: the region approaches the critical point from below}
Table~\ref{tab:deg} collects the tops of the region for the strips and for
three compact sets. The values of Ref.~\cite{VT2023meta} are reproduced: for
$2\times2$ exactly, for $n\ge3$ within the accuracy with which they can be
read from Fig.~4b of that paper.

\begin{table}[ht]
\centering
\caption{Top of the region of degeneracy: density $\theta_A$ and
$\beta_g/\beta_c$, where $\beta_c$ is the critical value of the same
approximation. For $2\times3$, $2\times4$, K1 + $2\times2$ and $3\times3$
the values are the thresholds of the isotherms (path (ii), bisection to
$2\times10^{-4}$ in $\beta/\beta_c$); the others are from path (i) on a grid
of $0.025$ in $\theta_A$ ($0.05$ for $2\times8$ and the cross) and agree
within $2\times10^{-4}$ with the thresholds of the isotherms where these were
computed ($2\times5$, $2\times6$, the cross). Last column:
Ref.~\cite{VT2023meta} (exact for $2\times2$, read from the figure for
$n\ge3$). For $2\times3$ and K1 + $2\times2$ the top is seen only along the
isotherm: path (i) finds no loss up to $1.6\,\beta_c$ for $2\times3$, and its
lowest loss for K1 + $2\times2$ is $1.2614$ at $\theta_A=0.70$. For
$2\times8$ the smallest probability at the loss is $5\times10^{-15}$, at the
limit of double precision.}
\label{tab:deg}
\begin{tabular}{lccccc}
\toprule
Set & sites & $(\beta J)_c$ & $\theta_A$ at the top & $\beta_g/\beta_c$ & Ref.~\cite{VT2023meta} \\
\midrule
$2\times2$ & 4 & 0.412258 & 0.50 & 1.3324 & 1.3324 \\
$2\times3$ & 6 & 0.420842 & 0.40 & 1.3121 & 1.31 \\
$2\times4$ & 8 & 0.425464 & 0.91 & 1.2402 & 1.237 \\
$2\times5$ & 10 & 0.428341 & 0.75 & 1.1890 & 1.19 \\
$2\times6$ & 12 & 0.430297 & 0.50 & 1.1610 & 1.16 \\
$2\times7$ & 14 & 0.431712 & 0.70 & 1.1444 & 1.145 \\
$2\times8$ & 16 & 0.432783 & 0.50 & 1.1295 & 1.12 \\
\midrule
K1 + $2\times2$ & 5 & 0.419035 & 0.73 & 1.2606 & \\
$3\times3$ & 9 & 0.426203 & 0.73 & 1.2173 & \\
cross $4\times4$ & 12 & 0.429561 & 0.50 & 1.1240 & \\
\bottomrule
\end{tabular}
\end{table}

\paragraph{Two ways to lose the solution: fold and edge.} Along a path a
solution can cease to exist in two ways. At a \emph{fold} (turning point) two
solutions with positive probabilities merge: the Jacobian becomes singular,
its smallest eigenvalue going to zero as the square root of the distance,
while all probabilities stay finite. At an \emph{edge} the probabilities of
one or several classes of configurations of the basic cluster reach zero at
a finite distance along the path: the Jacobian stays regular, but the
solution leaves the domain of probabilities. The $2\times2$ cluster is the
simplest edge: $\theta_{AB}\to0$ with a well-conditioned Jacobian (smallest
eigenvalue $0.098$), as in the closed-form solution. For $n\ge4$ and for the
compact sets the Jacobian stays positive definite along the path, its
smallest eigenvalue goes to zero before the failure ($10^{-3}$--$10^{-5}$ at
the last step of $2\times10^{-5}$), no negative eigenvalue appears, the
probability of an unlike pair is not small ($1-\xi_{\rm nn}=0.08$--$0.14$),
and the smallest probability is $10^{-8}$--$10^{-12}$. Taken alone, this
points to a fold. The analysis of Sec.~\ref{sec:meta24} shows that here the
two mechanisms come close together: the branch of the isotherm turns in a
fold and, a short distance further, ends at an edge. For $2\times4$ at
$1.25\,\beta_c$ the fold lies at $\theta_A=0.9368$ and the edge at $0.9410$,
which is exactly where the solution of the present solver is lost. The small
eigenvalue belongs to the nearby fold; the end of the solution is the edge.
Near the top of the region the order can be different: for $2\times6$ the
solution is lost at the centre, where a fold of the loop of the isotherm
lies, while the edge is further away ($\theta_A=0.787$).

\begin{figure}[p]
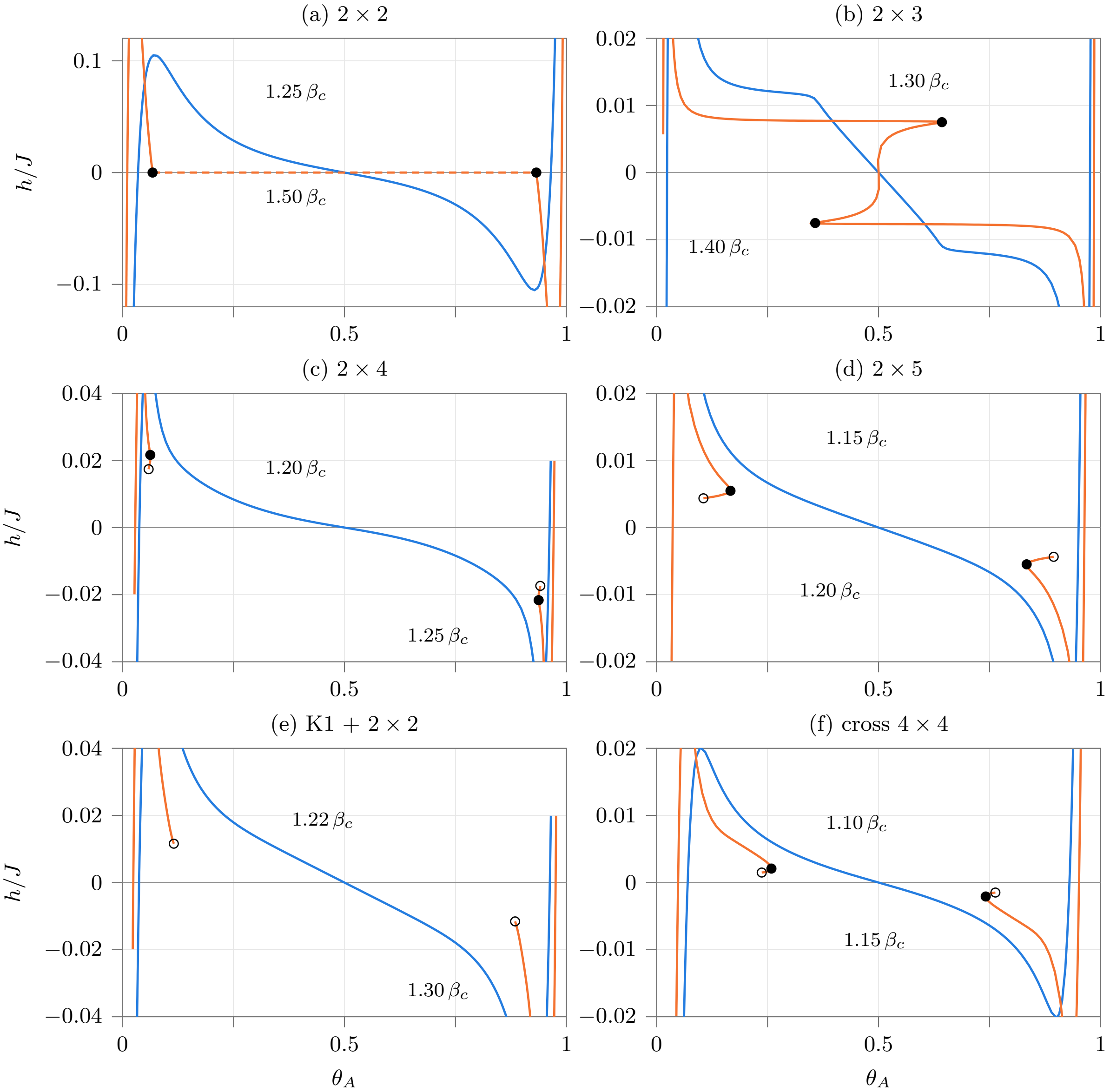

\centering

\caption{Isotherms inside the binodal, field against density, above (blue) and below (orange) the temperature at
which the branch from a coexisting phase stops passing through. The loops near the two phases, where the field reaches
the spinodal values, are cut off by the frame; the vertical scale is $\pm0.12$ in (a), $\pm0.04$ in (c) and (e) and
$\pm0.02$ in (b), (d) and (f). (a) The $2\times2$ cluster, closed form: at $1.50\,\beta_c$ the branches end at the
black points, where $\theta_{AB}=0$; the dashed segment is the state with $\theta_{AB}=0$ and $h=0$. (b) The strip
$2\times3$: at $1.40\,\beta_c$ the branches end in turning points (black points) at $\theta_A=0.357$ and $0.643$ and
are joined by a middle piece. (c) The strip $2\times4$: at $1.25\,\beta_c$ each branch turns at the black point
($\theta_A=0.9373$ and $0.0627$), close to the binodal, and ends at the open circle, an edge of the domain
of probabilities at the finite field $h/J=\mp0.0174$; beyond it lies the flat face of Fig.~\ref{fig:meta24}. (d) The strip $2\times5$: at
$1.20\,\beta_c$ each branch turns at the black point ($\theta_A=0.8335$ and $0.1665$) and returns; the open circles
mark the place where it is lost at the limit of the arithmetic, close to the edge at $\theta_A=0.8964$ and $0.1036$. (e) K1 + $2\times2$: at $1.30\,\beta_c$ the branch has
no turning point and ends at the open circle ($\theta_A=0.884$ and $0.116$), where the smallest probability falls
below $10^{-9}$. (f) The cross $4\times4$: at $1.15\,\beta_c$ each branch turns at the black point ($\theta_A=0.741$
and $0.259$) and is lost at the open circle ($\theta_A=0.763$ and $0.237$). In (c)--(f) the orange branch from the gas
side is the mirror image of the computed one.}
\label{fig:isoloss}
\end{figure}

\begin{figure}[p]
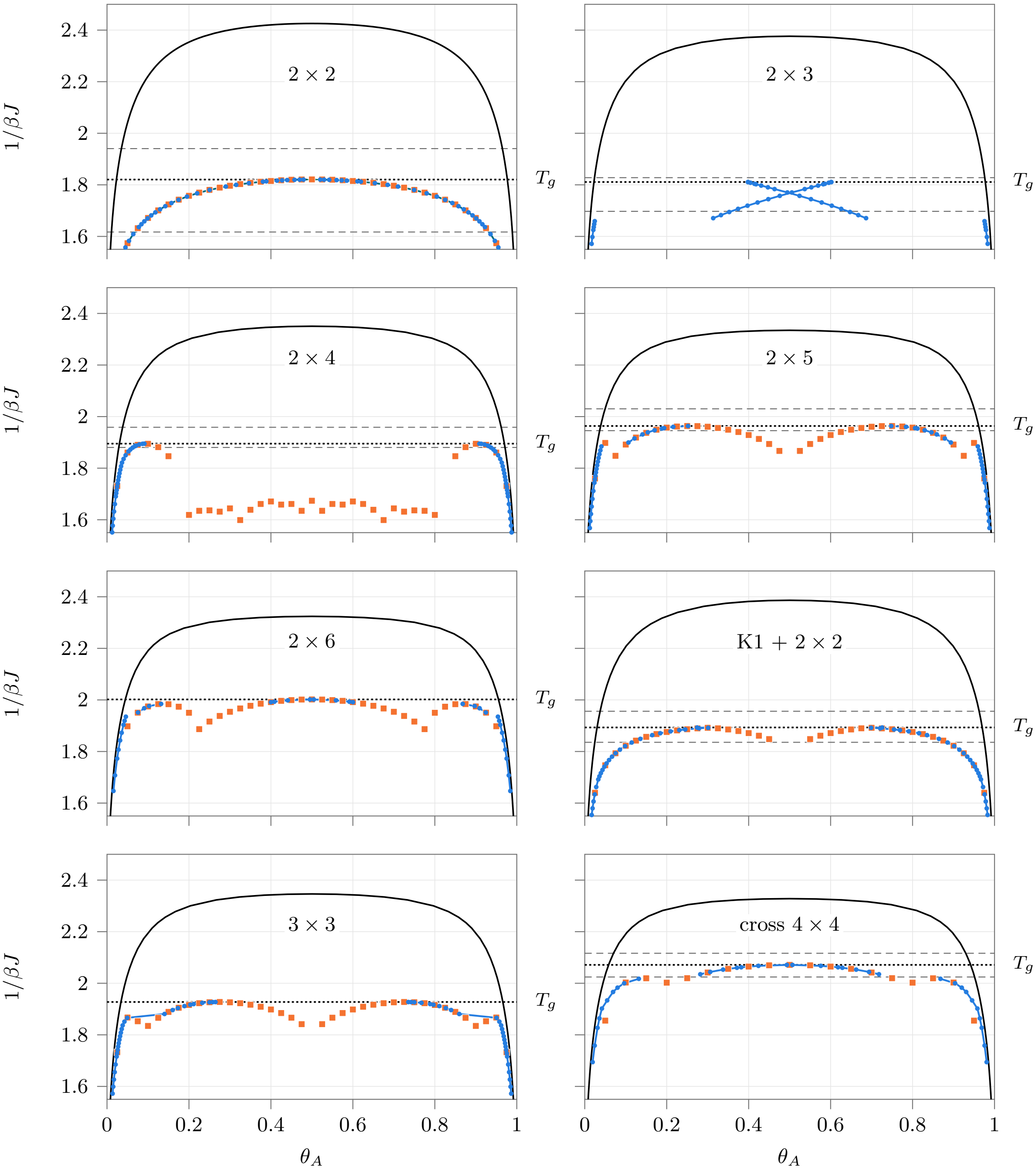

\centering

\caption{Binodal and region of degeneracy in the plane of density and temperature for the strips $2\times n$,
$n=2,\dots,6$, and for the compact sets K1 + $2\times2$, $3\times3$ and the cross $4\times4$. Black line: binodal of
the same approximation. Blue: end of the branch of the isotherm that starts from a coexisting phase (path (ii));
orange squares: $\beta_{\rm loss}$ at a fixed density (path (i)); paths and grids in Sec.~\ref{sec:deg}. None of the
lines of points is a line of zero field (Sec.~\ref{sec:meta24}). Dotted line: $T_g$; dashed lines: the temperatures of
the isotherms of Fig.~\ref{fig:isoloss}. For $2\times2$ the green line ($\theta_{AB}=0$) and the binodal are the
closed-form solution of Ref.~\cite{PaperII}. For $2\times4$ the orange squares at $\theta_A=0.175$--$0.825$ are the
limit of double precision, presumably also the dips in the middle for the other sets (Sec.~\ref{sec:meta24}).}
\label{fig:degregion}
\end{figure}

\paragraph{Shape.} The top is at the centre for $2\times2$, $2\times6$,
$2\times8$ and the cross, and off the centre, in two symmetric domes, for
$2\times3$, $2\times5$, $2\times7$, K1 + $2\times2$ and $3\times3$; for
$2\times4$ it lies near the edge. Under the domes the symmetric solution at
$\theta_A=\tfrac12$ survives far beyond the top but ceases to be a minimum: a
negative eigenvalue appears at $1.41$, $1.30$, $1.33$ and $1.32\,\beta_c$
for $2\times3$, $2\times5$, K1 + $2\times2$ and $3\times3$. For $2\times3$ the
region begins with a cusp at $\theta_A=0.40$, $\beta=1.3121\,\beta_c$: a
path in temperature at a density of a coarse grid passes by the cusp and
stays on a smooth sheet of the solution, whereas the branch of the isotherm
that starts from small densities stops passing through exactly there. For
$n\ge4$ both paths give the same number. Figure~\ref{fig:isoloss} shows
isotherms above and below the threshold for six of the sets (they are discussed in Sec.~\ref{sec:beyond}), and
Fig.~\ref{fig:degregion} the binodal and the boundary of the region obtained along the two paths for the strips
$2\times2,\dots,2\times6$ and the three compact sets; the horizontal lines in Fig.~\ref{fig:degregion} mark $T_g$
and the temperatures of the isotherms of Fig.~\ref{fig:isoloss}.

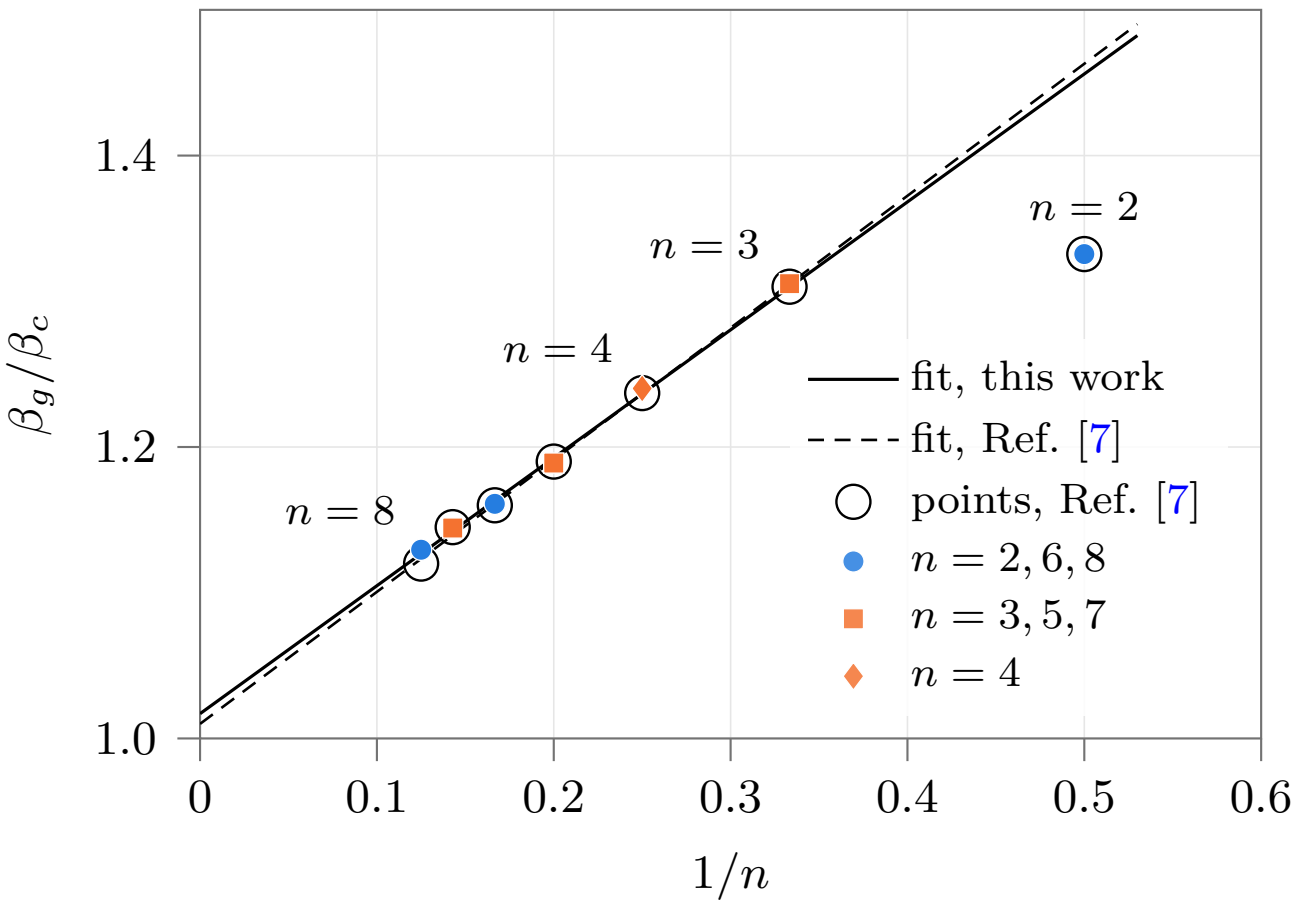
\begin{figure}[ht]
\centering
\begin{tikzpicture}
\begin{axis}[cvmplot, width=8.6cm, height=6.4cm, xmin=0, xmax=0.6, ymin=1.0, ymax=1.5,
  xlabel={$1/n$}, ylabel={$\beta_g/\beta_c$},
  xticklabel style={/pgf/number format/.cd, fixed, precision=1},
  yticklabel style={/pgf/number format/.cd, fixed, fixed zerofill, precision=1},
  legend pos=south east, legend cell align=left, legend style={font=\scriptsize}]
\addplot[black, line width=0.6pt, domain=0:0.53, samples=2] {1.017 + 0.878*x};
\addlegendentry{fit, this work}
\addplot[black, densely dashed, line width=0.5pt, domain=0:0.53, samples=2] {1.01 + 0.906*x};
\addlegendentry{fit, Ref.~\cite{VT2023meta}}
\addplot[only marks, mark=o, mark size=3.2pt, mark options={draw=black, line width=0.45pt}] coordinates
  {(0.50000,1.3324) (0.33333,1.31) (0.25000,1.237) (0.20000,1.19) (0.16667,1.16) (0.14286,1.145) (0.12500,1.12)};
\addlegendentry{points, Ref.~\cite{VT2023meta}}
\addplot[cvmA, only marks] coordinates {(0.50000,1.3324) (0.16667,1.1610) (0.12500,1.1295)};
\addlegendentry{$n=2,6,8$}
\addplot[cvmB, only marks] coordinates {(0.33333,1.3121) (0.20000,1.1890) (0.14286,1.1444)};
\addlegendentry{$n=3,5,7$}
\addplot[cvmC, only marks] coordinates {(0.25000,1.2402)};
\addlegendentry{$n=4$}
\node[anchor=south, font=\scriptsize] at (axis cs:0.500,1.342) {$n=2$};
\node[anchor=south east, font=\scriptsize] at (axis cs:0.328,1.316) {$n=3$};
\node[anchor=south east, font=\scriptsize] at (axis cs:0.245,1.244) {$n=4$};
\node[anchor=south east, font=\scriptsize] at (axis cs:0.122,1.133) {$n=8$};
\end{axis}
\end{tikzpicture}
\caption{Top of the region of degeneracy of the strips $2\times n$ relative to the critical point of the same
approximation, against $1/n$ (Table~\ref{tab:deg}). The top lies at the centre, $\theta_A=\tfrac12$, for
$n=2,6,8$, on one of two symmetric domes for $n=3,5,7$ and near the edge for $n=4$. Solid line: least-squares fit
through $n=4,\dots,8$, $0.878/n+1.017$; dashed line: the fit $0.906/n+1.01$ of Ref.~\cite{VT2023meta} (Fig.~4b of
that paper). Open circles: the points of Ref.~\cite{VT2023meta} (last column of Table~\ref{tab:deg}; exact for $n=2$,
read from the figure for $n\ge3$).}
\label{fig:degscaling}
\end{figure}

\paragraph{Dependence on the size.} A straight line through $n=4,\dots,8$
gives $\beta_g/\beta_c=0.878/n+1.017$ (Ref.~\cite{VT2023meta}:
$0.906/n+1.01$); see Fig.~\ref{fig:degscaling}. The tops are, however, of different nature for different
$n$. Taken separately, the tops at the centre (even $n=2,6,8$: $1.3324$,
$1.1610$, $1.1295$) and the tops of the domes (odd $n=3,5,7$: $1.3121$,
$1.1890$, $1.1444$) do not lie on straight lines in $1/n$ either: the slope
between successive points changes from $0.51$ to $0.76$ for the even and from
$0.92$ to $0.78$ for the odd ones. The extrapolations from the two largest
clusters of each family give $1.035$ (from $n=6,8$) and $1.033$ (from
$n=5,7$). The two families thus agree with each other, but with slopes that
still change and a last point at the limit of the arithmetic these data do
not decide whether $\beta_g$ and $\beta_c$ have a common limit.

The straight line is only a description of the points. A line constrained to
pass through unity, $1+0.971/n$, deviates from the points $n=4,\dots,8$ by up
to $0.008$, and systematically; with one more term, $1+1.06/n-0.44/n^2$, or
with a power law, $1+0.80\,n^{-0.88}$, the deviations are $0.005$, as small as
those of the free line ($0.004$), and the free line through $n=5,\dots,8$ has
the intercept $1.031$. The limit $\beta_g/\beta_c=1$ is thus compatible with
the data but not established by them. It is the limit to be expected.
According to the theory of Yang and Lee \cite{YangLee1952,LeeYang1952} the
isotherm of the infinite system is flat between the coexisting phases, and no
homogeneous equilibrium state exists inside the binodal. A region of
degeneracy that fills the binodal as the cluster grows would be the form in
which the CVM approaches this result, as was concluded in
Ref.~\cite{VT2023meta}.

\paragraph{Limit of double precision.} For clusters of sixteen sites the
smallest probability at the loss is at the rounding level of double
precision. For $2\times8$ ($5\times10^{-15}$) the value of
Table~\ref{tab:deg} is reproduced with another starting point and a smaller
step of the path. For the square $4\times4$ this is no longer so. At $m=0$
the path ends at $1.193\,\beta_c$, exactly where the smallest probability
reaches $2\times10^{-16}$. At $m=0.2$ and $0.4$ the same program on two
computers loses the solution at $1.166$ and $1.158\,\beta_c$, and at $1.162$
and $1.167\,\beta_c$, respectively, with the smallest probability
$(1$--$3)\times10^{-15}$. Such values are only lower bounds of
$\beta_{\rm loss}$, and the top of the region of $4\times4$ is not determined
by them. The square $4\times4$ is therefore absent from Table~\ref{tab:deg}
and Fig.~\ref{fig:degscaling}, and the strip $2\times9$ was not computed.
Locating the region for clusters of this size requires extended precision and
belongs to the separate study mentioned at the beginning of this section.

\subsection{Beyond the turning point: the edge}
\label{sec:beyond}
The solution does not simply disappear. For $2\times3$ at
$\beta=1.33\,\beta_c$ the branches that start from the two coexisting phases
end at $\theta_A=0.456$ and $0.544$, and between these points there is a
central piece with a positive definite Jacobian; at $1.40\,\beta_c$ the two
branches overlap in the interval $0.357<\theta_A<0.643$, both are minima, and
a saddle lies between them. The isotherm at a given density is thus
multivalued, and a calculation in density does not pass from one branch to
the other by itself. ``No physical solution inside the region'' is therefore
too strong a statement for $n=3$; the accurate one is that the branch which
starts from a coexisting phase ends in a turning point.

For $n\ge4$ the curve of solutions was followed through the turning point by
pseudo-arclength continuation in the space of the correlation functions and
the field (all equations except the one that fixes the field). The picture
differs from that of $2\times3$. After the turning point the branch goes back
towards the phase from which it came, and the smallest probability falls
steeply. For $2\times4$ at $1.25\,\beta_c$ the branch turns at
$\theta_A=0.9373$ and is lost at $0.9410$, where the smallest probability is
$10^{-13}$. For $2\times5$ at $1.20\,\beta_c$ it turns at $0.8335$
($h/J=-0.0055$) and is followed to $0.894$ ($h/J=-0.0044$, smallest
probability $10^{-13}$). For $2\times6$ at $1.17\,\beta_c$ it turns at $0.621$
($h/J=-6.3\times10^{-4}$) and is followed to $0.799$ ($h/J=-4\times10^{-5}$,
smallest probability $5\times10^{-15}$). The returning branch approaches the
boundary of the domain of probabilities, as the solution of the $2\times2$
cluster does, and reaches it at a finite distance: its end is an edge, at
$\theta_A=0.9410$ for $2\times4$ and $0.8964$ for $2\times5$, and the field
there is finite, $h/J=-0.0174$ and $-0.0044$ (Sec.~\ref{sec:meta24}). The
field does not tend to zero along the returning branch. Accordingly, none of
the lines that the ends of the branches draw inside the binodal
(Fig.~\ref{fig:degregion}) is a line of zero field: all of them are boundaries
of the loss of the solution. Above the threshold the curve passes from one
phase to the other without a turning point in the density.

Figure~\ref{fig:isoloss} shows these kinds of behaviour on examples. For
$2\times2$ the loop of the isotherm exists above the top of the region; below
it the two branches end at the edge on which the probability of an unlike
pair vanishes, and between these points only the state with $\theta_{AB}=0$
is left; for this cluster the edge lies at zero field because of the
symmetry of the plaquette, which the larger strips do not have. For $2\times3$ the branches that start from the two
phases end in turning points and overlap, and a middle piece joins them. For
$2\times4$, $2\times5$ and the cross $4\times4$ each branch turns back and
runs to the boundary of the domain, which it reaches at a finite field; for the cross at $1.15\,\beta_c$ it turns
at $\theta_A=0.741$ ($h/J=-0.0021$) and is followed to $0.763$ ($h/J=-0.0015$,
smallest probability $2\times10^{-11}$). For K1 + $2\times2$, which contains
the $2\times2$ square, the branch at $1.30\,\beta_c$ has no turning point:
it runs to $\theta_A=0.884$, where the field is still finite,
$h/J=-0.0116$, and the smallest probability falls below $10^{-9}$.

The distribution of the number $k$ of particles in the basic cluster shows
what the solution inside the binodal is. Outside the binodal it has one
maximum. Inside, it has two, at $k=0$ and at $k=N$, already above the top of
the region: for $2\times3$ at $1.40\,\beta_c$ and $\theta_A=0.45$ one finds
$P(0)=0.524$, $P(1)=0.029$, $P(2),\dots,P(5)\sim10^{-3}$--$10^{-4}$,
$P(6)=0.445$. The weights of the two maxima follow the lever rule, and the
field is nearly independent of the density ($h/J=0.0076$--$0.0079$ for
$\theta_A$ from $0.2$ to $0.6$). At a given density inside the binodal the
solution of the method is thus a mixture of ``the whole cluster is gas'' and
``the whole cluster is liquid'', a precursor of the Maxwell construction
\cite{VT2023meta}; below the top of the region this mixture ceases to be
unique.

\paragraph{A second turning point close to the binodal.} At lower
temperatures the branch that starts from a coexisting phase ends much
earlier (the blue points along the binodal in Fig.~\ref{fig:degregion}).
Along the branch the field first rises from zero to its maximum, the spinodal
value of the approximation, and then falls steeply to the nearly constant
field of the mixture. Below a second temperature this steep descent becomes a
fold. For $2\times3$ it appears between $1.42$ and $1.43\,\beta_c$: at
$1.442\,\beta_c$ the branch ends at $\theta_A=0.0231$, while the binodal is at
$0.0123$; the field there is $h/J=0.12$, against $0.007$ on the sheet of the
mixture, and the smallest eigenvalue of the Jacobian at fixed magnetisation
tends to zero as the square root of the distance to the end, as at a turning
point. For the other sets the end of the branch moves to the neighbourhood of
the binodal, and the field at the end grows several times, between $1.28$ and
$1.29\,\beta_c$ for $2\times4$, $1.23$ and $1.24$ for $2\times5$, $1.19$ and
$1.20$ for $2\times6$, $1.40$ and $1.41$ for K1 + $2\times2$, $1.25$ and
$1.28$ for $3\times3$, and $1.20$ and $1.22$ for the cross $4\times4$; the
nature of the end was examined for $2\times3$ and, in Sec.~\ref{sec:meta24},
for $2\times4$. For $2\times2$ there is no
such fold: the branch reaches the line $\theta_{AB}=0$ at every temperature.

Path (i) does not meet this fold at the densities at which it enters the
binodal at a higher temperature: it stays on the sheet of the mixture and
loses the solution on the orange points of Fig.~\ref{fig:degregion}. For
$2\times5$ at $\theta_A=0.075$, for example, the solution at a fixed density
exists up to $1.263\,\beta_c$, whereas the branch of the isotherm at
$1.249\,\beta_c$ ends already at $\theta_A=0.038$. Inside the binodal, which
solution is found at a given density and temperature, and whether one is
found, therefore depends on the path by which the point is reached. The map
of Fig.~\ref{fig:degregion} is a first one; a systematic account of the
sheets of the solution and of their folds is left for separate work.

\subsection{The metastable region of the strip $2\times4$}
\label{sec:meta24}

\begin{figure}[p]
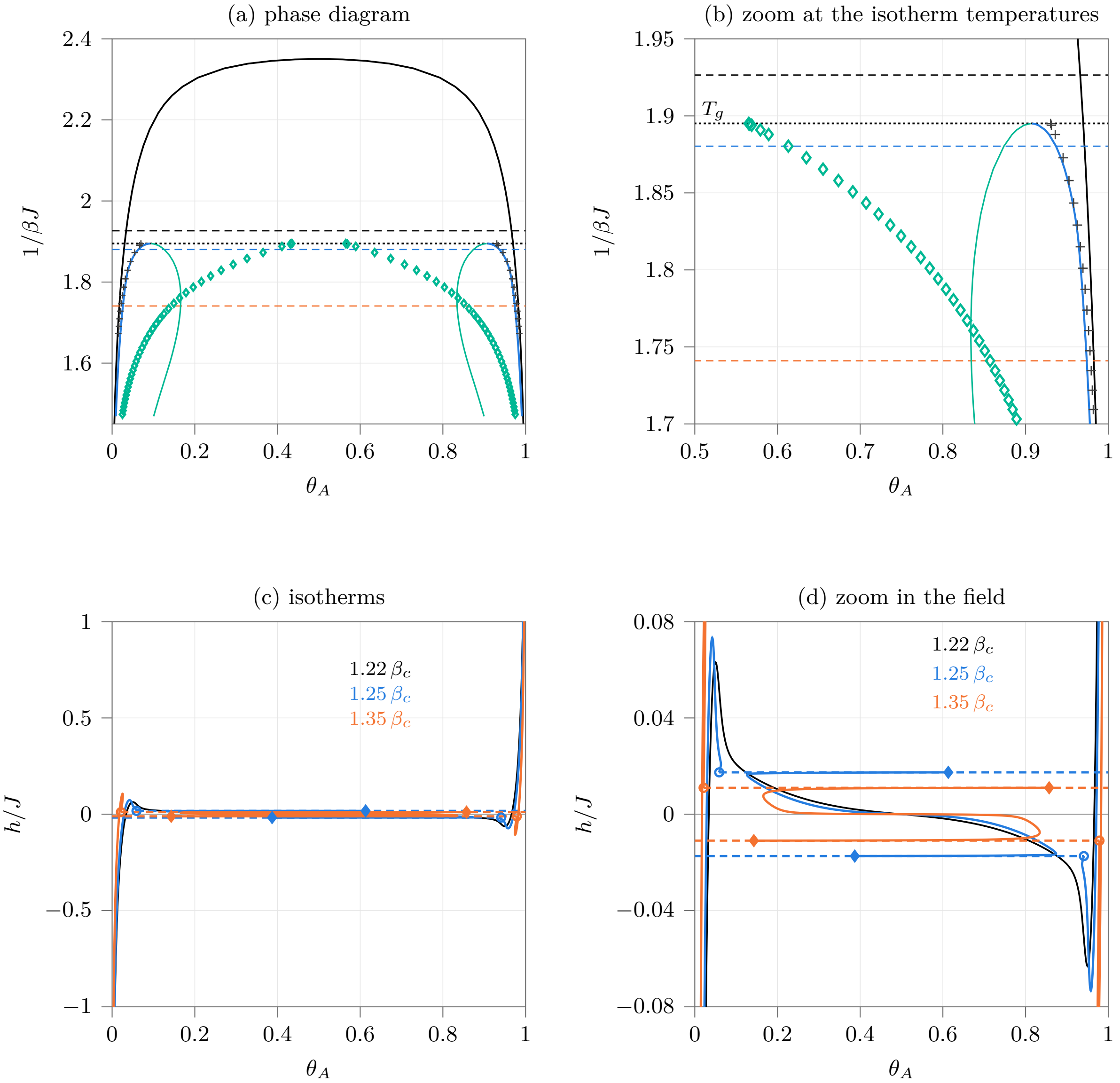

\centering

\caption{Strip $2\times4$ inside the binodal. (a) Phase diagram: binodal (black line), folds of the branch that
starts from the dense phase (blue line), edges $E_1$ at which this branch ends (crosses, every second computed
temperature in (b) and every third in (a), shown down to $1.405\,\beta_c$), edges $E_2$ at which the branch from the
symmetric state $m=0$ ends (green diamonds, every second temperature in (a)), the fold of
this branch (green line), and their
mirror images in $\theta_A\to1-\theta_A$. Dotted line: $T_g$ (marked in (b)); dashed lines: the temperatures of the isotherms in (c)
and (d), in their colours. (b) Zoom of (a) at the temperatures of the isotherms, right half ($\theta_A\ge1/2$; the
left half is its mirror image). All the lines inside the binodal are boundaries where a branch turns or
ends, at a finite field; none of them is a line of zero field. (c) Isotherms at $1.22$, $1.25$ and $1.35\,\beta_c$
on the whole scale of the field: near the phases they merge. (d) The same isotherms zoomed in the field: the loops
near the two phases (spinodal, fold, edge $E_1$), the branches from $m=0$ (solid), the flat faces at $\pm h^*$
(dashed), edges $E_1$ (open circles) and $E_2$ (diamonds); the spinodal peak of the $1.35\,\beta_c$ isotherm ($|h|/J=0.106$) is cut off by the frame. At $1.22\,\beta_c$ the isotherm is complete.}
\label{fig:meta24}
\end{figure}

\paragraph{What to expect.} Before the region is computed in detail it is
worth asking what a cluster approximation can do inside the binodal at all.
Its state is homogeneous on the scale of the basic cluster: the same cluster
distribution at every site. The exact equilibrium state inside the binodal
is not homogeneous; it is a coexistence of two phases separated by
interfaces. The approximation can imitate it only in the measure in which an
interface fits into its basic cluster. Three stages are then to be expected
as the temperature is lowered at a density inside the binodal.
(1)~\emph{Smooth mixture.} The cluster distribution is a mixture of ``the
cluster in the dense phase'' and ``the cluster in the dilute phase''; the
configurations that contain an interface inside the cluster keep a positive
weight. This is the distribution with two maxima of Sec.~\ref{sec:beyond}.
(2)~\emph{Expulsion of interfaces.} At a low enough temperature the
configurations with an interface inside the cluster lose their weight
completely, at a finite temperature and a finite field: the solution reaches
an edge of the domain of cluster probabilities. (3)~\emph{Mixture of cluster
states.} Beyond the edge the approximation can combine two cluster states,
each free of the expelled configurations, in any proportion at fixed
intensive variables. This is a lever rule: a flat segment of the isotherm,
a face of the domain of probabilities, at a field $h^*$ and a grand
potential common to its two ends. On cooling $h^*$ should go to zero and the
ends of the segment to the binodal, the approximation then building the
Maxwell construction by itself.

This picture is the physics of the approximation, and it was derived by
reasoning before any calculation inside the region was made. It is the
picture that made it possible to set up the calculation so that it follows
the branches through the folds, up to the edges and along the faces; the
calculation then confirmed it in every point. The strip $2\times4$ is the
smallest cluster in which all three stages are seen. For $2\times2$ the edge
and the face exist (the line $\theta_{AB}=0$ and the flat segment of
Fig.~\ref{fig:isoloss}a), but the face lies at $h=0$ by symmetry; for
$2\times3$ only folds are found up to $1.6\,\beta_c$.

\paragraph{Results.} Figure~\ref{fig:meta24} shows the lines inside the
binodal and three isotherms. Above $T_g$ ($\beta_g=1.24025\,\beta_c$,
Table~\ref{tab:deg}) the isotherm is complete: one branch passes from one
phase to the other ($1.22\,\beta_c$ in Fig.~\ref{fig:meta24}c,d). Below $T_g$
the branch that starts from the dense phase crosses the binodal ($h=0$),
passes the spinodal (the extremum of the field), turns in a fold and ends at
an edge $E_1$. At $1.25\,\beta_c$ the fold lies at $\theta_A=0.9368$ and the
edge at $0.9410$, at the field $h/J=-0.01739$. At the edge six classes of
configurations of the cluster vanish: the configurations of the $2\times3$
subclusters with one row consisting entirely of minority spins, and the rows
$1\times4$ with a single majority spin at the end. These are the
configurations that contain an interface inside the cluster. Beyond the edge
lies a flat face: the field stays at $h^*/J=-0.01739$ from $E_1$ down to
$\theta_A\to0$, where the state is a mixture with the block that consists
entirely of minority spins. The branch that starts from the symmetric state
$m=0$ meets the same face at $E_2$, $\theta_A=0.3869$, with the same field
and the same grand potential (to $10^{-11}$). The two edges thus coexist on
one face: the lever rule appears as a property of the solutions of the
approximation and is not imposed. At the threshold the face is born with a
finite length (at $1.2403\,\beta_c$, from $E_2=0.435$ to $E_1=0.930$). On
cooling the field of the face decreases in modulus, $h^*/J=-0.0182$, $-0.0174$,
$-0.0138$, $-0.0110$ and $-0.0088$ at $1.2403$, $1.25$, $1.30$, $1.35$ and
$1.40\,\beta_c$, and $E_1$ approaches the binodal: $0.9410$ against $0.9713$
at $1.25\,\beta_c$, $0.9787$ against $0.9829$ at $1.35\,\beta_c$, $0.9940$
against $0.9941$ at $1.60\,\beta_c$. The face goes over into the coexistence
line, as expected. Below a second temperature, between $1.285$ and
$1.29\,\beta_c$, the fold of the branch from the dense phase moves to the
binodal and the field at it doubles (from $-0.027$ to $-0.055$), which is the
second fold of Sec.~\ref{sec:beyond}. All the lines inside the binodal in
Fig.~\ref{fig:meta24}a,b---folds, edges $E_1$ and $E_2$---are boundaries where
a branch turns or ends, at a finite field; none of them is a line of zero
field.

The branch from $m=0$ does not run straight to $E_2$: it first goes towards
the phase, turns in a fold and only then ends at $E_2$ (the green line in
Fig.~\ref{fig:meta24}a,b; at $1.25\,\beta_c$ the fold lies at
$\theta_A=0.874$ and $E_2$ at $0.387$, and their mirror images at $0.126$
and $0.613$). Between $T_g$ and $1.60\,\beta_c$ this fold lies at
$\theta_A=0.09$--$0.17$ and $0.83$--$0.91$. This explains the points of
path (i) for $2\times4$ in Fig.~\ref{fig:degregion}, which are of two kinds.
Near the edges of the region ($\theta_A\approx0.10$--$0.15$ and
$0.85$--$0.90$, close to $T_g$) the path at fixed density leaves the branch
from $m=0$ at this fold, or enters the face at $h\approx h^*$; these are
genuine boundaries. In the middle ($\theta_A=0.175$--$0.825$,
$1.40$--$1.53\,\beta_c$) the loss is the limit of the arithmetic of the
$\xi$ parametrisation: the smallest probability of a configuration of the
$2\times4$ cluster falls to $10^{-12}$--$10^{-13}$ and is rounded to zero, at
a field $|h|/J<2\times10^{-4}$. The same state, with the same correlations
and field, is continued in the logarithms of the probabilities without loss
up to $1.62\,\beta_c$. These points are therefore not lines of
Fig.~\ref{fig:meta24}a. We assume that the dips of path (i) in the middle
of the region for the other sets of Fig.~\ref{fig:degregion} ($2\times5$,
$2\times6$, $3\times3$, the cross) have the same origin; this has not been
checked (Sec.~\ref{sec:outlook}).

The states on the face are not equilibrium states. Their grand potential is
higher than that of the coexisting phases on the binodal; for $2\times6$ at
$1.165\,\beta_c$, where the face is symmetric, the potential per site is
$-1.02580$ on the face against $-1.02806$ on the binodal. The face describes
metastable and unstable mixtures of cluster states; the equilibrium answer
remains coexistence on the binodal at $h=0$.

\paragraph{Reading for belief propagation.} The fixed points of GBP with
positive beliefs are the interior stationary points of the Kikuchi free
energy \cite{YFW2005}, so the three stages translate directly. In the smooth
mixture the fixed point exists and is positive. At the edge the beliefs of a
few classes of configurations vanish at a finite distance and the logarithms
of the messages diverge; an iteration that keeps all beliefs positive cannot
reach such a state, because it tries to describe as homogeneous a state that
is already phase separated on the scale of the region. On the face the fixed
points form a continuum, the freedom of the fractions of the two cluster
states; the linearised iteration has a zero mode, which is the freedom of the
lever rule, and no damping removes it, because there is physically no unique
answer. The failure of message passing at low temperature and intermediate
density is therefore not a defect of the algorithm but the sign that the
local description has resolved phase separation on the scale of its regions.
The threshold $\beta_g/\beta_c$ decreases with the size of the cluster
(Table~\ref{tab:deg}, Fig.~\ref{fig:degscaling}) but stays above unity for
every cluster computed: the region contracts towards the critical temperature
and remains for every finite region. GBP itself
was not run here; the statements follow from the structure of the solutions.

\subsection{Sets in both orientations: the region cuts the coexistence curve}
For all sets of Table~\ref{tab:deg} the region lies inside the binodal, well
below the critical temperature, and the coexisting phases are not affected:
the branch of the isotherm that starts from the pure phase reaches $h=0$ at
every temperature. For an elongated cluster taken in both orientations
(Sec.~\ref{sec:which}) the same region is displaced to higher temperatures
and cuts the coexistence curve (Table~\ref{tab:degboth}).

\begin{table}[ht]
\centering
\caption{Sets that fail: point of diverging susceptibility of the disordered
solution, $(\beta J)_c$ (``none'': this solution is lost first); loss of the
solution at $m=0$, $\beta_{\rm loss}(0)J$; top of the region of degeneracy,
$\beta_gJ=\min_m\beta_{\rm loss}(m)J$, and the magnetisation $m$ there;
temperatures at which an ordered solution exists at $h=0$: from
$(\beta J)_c$ up to the value of the sixth column, and above the value of the
last column. $(\beta J)_c$ and $\beta_{\rm loss}(0)$ refer to $m=0$, where the
loss comes after the critical point whenever the latter exists; the top of the
region, when it lies at $m\neq0$, is a state in a field and may lie above the
critical temperature. $a\times b+b\times a$ denotes the set of two basic
clusters, the rectangle and its rotated copy. It is not the single rectangle
$a\times b$ with isotropy imposed on it: in the latter, used everywhere else
in this paper, the basic cluster is taken in one orientation and only the
types of subclusters are formed with the full group $D_4$
(Sec.~\ref{sec:geometry}), which changes the critical point in the fifth
digit, whereas the second basic cluster changes the entropy itself
(Sec.~\ref{sec:which}). A$_3$ and A$_5$ are
approximations of Ref.~\cite{KikuchiBrush1967}. Last line: the block
$2\times2\times3$ on the simple cubic lattice, where the entries are values
of $K$ (Sec.~\ref{sec:sc}).}
\label{tab:degboth}
\begin{tabular}{lcccccc}
\toprule
Set & $(\beta J)_c$ & $\beta_{\rm loss}(0)J$ & $\beta_gJ$ & $m$ & up to & from \\
\midrule
$3\times4+4\times3$ & 0.438173 & 0.44147 & 0.44147 & 0 & 0.44293 & 0.4768 \\
$2\times3+3\times2$ (A$_5$) & 0.424047 & 0.44275 & 0.41875 & 0.45 & 0.42442 & 0.5091 \\
$2\times4+4\times2$ & none & 0.41613 & 0.40044 & 0.45 & --- & 0.5503 \\
angle (A$_3$) & none & 0.23685 & 0.23685 & 0 & --- & none found \\
$2\times2\times3$, three orient.\ (s.c.) & none & 0.2171 & 0.2171 & 0 & --- & 0.2338 \\
\bottomrule
\end{tabular}
\end{table}

For $3\times4$ in both orientations the top of the region lies at $m=0$, just
below the critical temperature ($\beta_g/\beta_c=1.0075$). The susceptibility diverges at $\beta J=0.438173$, and
the ordered solution that branches off there ends in a turning point,
$dm/d(\beta J)\to\infty$, at $\beta J=0.44293$ with $m=0.46$; the branch from
the pure phase reaches $h=0$ only for $\beta J\ge0.4768$ ($m\ge0.87$). In
between there is no ordered solution at zero field. For $2\times3$ in both
orientations the top of the region, at $m=0.45$, is above the critical
temperature ($\beta_g/\beta_c=0.9875$). It is a state in a field,
$h/J=0.014$, whereas at $m=0$ the solution is lost only at $\beta J=0.44275$,
that is at $1.044\,\beta_c$, below the critical temperature as for
$3\times4$. The susceptibility of the disordered solution still diverges, at
$\beta J=0.424047$, but the ordered solution exists only up to $0.424423$
($m=0.18$) and again for $\beta J\ge0.5091$ ($m\ge0.92$); it is absent for
$T/T_c$ between $0.83$ and $0.999$. For $2\times4$ in both orientations the
disordered solution is lost at $\beta J=0.4161$, before its susceptibility
diverges, and the ordered solution exists for $\beta J\ge0.5503$ only. For the
angle A$_3$ the region begins at the centre at $\beta J=0.23685$
[Eq.~\eqref{eq:A3}], and the branch from the pure phase does not reach $h=0$
at any temperature we tried ($\beta J\le0.72$); the star K1 taken alone
behaves in the same way, its disordered solution ending at $\beta J=0.2357$
(for both the sum of the entropy coefficients is $+1$,
Appendix~\ref{app:entropy}). Outside the gap the sets
with rectangles are accurate again: for $2\times3$ at $\beta J=0.55$,
$m=0.95361$ against the exact $0.95395$. In all these cases the smallest
eigenvalue of the Jacobian goes to zero at the loss with the
nearest-neighbour correlation far from saturation
($1-\xi_{\rm nn}=0.27$--$0.61$), which indicates a fold.

For $2\times4+4\times2$ at $m=0$ the loss was examined in detail, and it is a
fold. The solution is a minimum up to $\beta J=0.4161$: the smallest
eigenvalue of the Hessian falls from $8\times10^{-3}$ at $\beta J=0.40$ to
$4.3\times10^{-4}$ at $0.4161$, while the smallest probability stays near
$10^{-5}$, far from the boundary of the domain. Continuation along the arc of
solutions passes the fold at $\beta^*J=0.41614$ ($\beta f=-0.90137$). The
soft mode is even in the spins and isotropic: it changes the pair and
four-spin correlations and not the magnetisation, and it is the same whether
the two rectangles are treated as one type or as two. On the branch beyond
the fold the temperature rises again, and the pair correlations become nearly
independent of the distance, about $0.70$ (the nearest-neighbour one grows
from $0.69$ to $0.75$): the cluster distribution is a mixture, inside the
cluster, of the two ordered states at $m=0$. This branch ends at an edge near
$\beta J\approx0.24$. For this set the disordered solution is thus lost by a
fold before its susceptibility diverges, and what lies beyond the fold is a
two-phase mixture on the scale of the cluster---the same physics as in
Sec.~\ref{sec:meta24}, but at zero magnetisation and above the exact critical
temperature, which is why the set fails.

On the triangular lattice the picture is the same (Sec.~\ref{sec:tri}). For
the triangle with a side of three sites in both orientations the branch of
the isotherm that starts from small densities stops passing through between
$\beta J=0.21688$ and $0.21695$, before the susceptibility of the disordered
solution diverges at $0.226336$, and the branch from the pure phase ends at
a finite field, $|h|/J=0.18$--$0.39$, at every temperature up to
$\beta J=0.35$. For the parallelograms $2\times n$ in all orientations the
threshold is $0.2188$, $0.2103$, $0.2084$, $0.2079$ for $n=3,\dots,6$; it
saturates and stays far from the exact critical point $0.2747$.

The position of the region of degeneracy relative to the critical point is
thus the property that separates the working sets from the failing ones:
$\beta_g/\beta_c$ decreases from $1.33$ towards unity along the regular
series and is $1.01$ or less for the sets with an elongated cluster in both
orientations. A point of diverging susceptibility is not yet a critical
point, and its closeness to the exact one is not a sign of quality: for
$2\times3$ the isotropic set has the better point, the worse free energy and
a gap in the ordered phase.

\section{Relation to generalised belief propagation}
\label{sec:gbp}

The stationary points of the CVM functional are the fixed points of
generalised belief propagation (GBP) with the same regions. Precisely,
Yedidia, Freeman and Weiss \cite{YFW2005} proved that the fixed points of GBP
with positive beliefs are the interior stationary points of the region-based
(Kikuchi) free energy, and conversely; the connection is reviewed from the
side of the CVM in Ref.~\cite{Pelizzola2005}. For the elementary ring it was
used in Ref.~\cite{PaperII}. Here it is written for an arbitrary set of
clusters, and the region of degeneracy of Sec.~\ref{sec:deg} is translated
into the language of messages. The translation suggests where the
non-positive quantities reported in the literature on GBP come from.

\subsection{Dictionary}
The correspondence is given in Table~\ref{tab:gbp}.

\begin{table}[ht]
\centering
\caption{Generalised belief propagation and the present method.}
\label{tab:gbp}
{\small
\begin{tabular}{p{6.4cm}p{8.6cm}}
\toprule
GBP & this paper \\
\midrule
regions and their intersections & basic clusters and overlap clusters (Sec.~\ref{sec:geometry}) \\
counting numbers & M\"obius coefficients $a_\alpha$ \\
beliefs & cluster probabilities $\theta_\alpha$ \\
consistency of the beliefs on intersections, imposed with Lagrange multipliers & holds identically: all clusters are built from one set of correlation functions $\xi_\nu$ \\
messages (exponentials of the multipliers); for Ising spins, fields & not used; their sums are the effective fields $\eta_\alpha$ \\
fixed-point equations of the messages & $\Delta\eta_\nu=-\beta v_\nu$, Eq.~\eqref{eq:eq} \\
iteration of the messages & Newton's method with control of positivity (Sec.~\ref{sec:numerics}) \\
gauge freedom of the messages & none: the $\xi_\nu$ are unique \\
\bottomrule
\end{tabular}}
\end{table}

The two methods differ in the choice of variables. GBP works with the
Lagrange multipliers that make the belief of a region agree with the beliefs
of its subregions; the messages are their exponentials. The present method
works with the correlation functions $\xi_\nu$, which are common to all
clusters, so that the agreement holds identically and no multipliers appear.
In GBP the logarithm of a belief is the energy of the region plus the
logarithms of the messages that enter it \cite{YFW2005}. In the Hadamard
basis this reads: the effective field $\eta_\alpha(s)$ of a subcluster $s$ of
the cluster $\alpha$ is the bare interaction of $s$ plus the fields that the
incoming messages place on $s$. Section~\ref{sec:etascaling} shows that for
subclusters containing an interior site of a large cluster these additions
nearly cancel. On the side of GBP the closest formulation is the moment
matching of Ref.~\cite{Dominguez2017}, in which the messages are fields that
make the moments of overlapping beliefs agree.

Three consequences are of practical interest. First, the unknowns $\xi_\nu$
are unique, whereas the messages are defined up to a gauge transformation,
and fixing this gauge extends the range of temperatures in which message
passing converges \cite{Dominguez2011}. Second, Newton's method converges
also to stationary points that are unstable under message passing, such as
the middle branch of an isotherm. Third, its failure has a definite meaning:
along the path followed, the equations have no solution with positive
probabilities. The heuristic of Ref.~\cite{YFW2005} that the counting
numbers of all regions sum to one becomes, per site of an infinite lattice,
the vanishing sum of the M\"obius coefficients (Appendix~\ref{app:entropy}).

\subsection{The plaquette approximation in the language of messages}
The approximation used most often in GBP for lattice models has plaquettes,
links and sites as regions \cite{Rizzo2010,Dominguez2011}; it is the
$2\times2$ approximation of this paper. For Ising spins a plaquette sends to
each of its links an effective coupling $U$ and two fields, and a link sends
a field to each of its sites. Consider the symmetric state, $h=0$ and $m=0$,
in which the fields vanish. A link belongs to two plaquettes, so that its
belief is proportional to $\exp[(K+2U)\sigma\sigma']$, where $K=\beta J$. The
message of a plaquette to one of its links is obtained by summing over the
two other sites, whose three links carry the coupling $K+U$ each:
\begin{equation}
\tanh U'=\tanh^3(K+U).
\label{eq:gbpU}
\end{equation}
The fixed point of this map reproduces the closed-form solution
\cite{VT2023alg,PaperII}: with $a=e^{-2K}$,
\begin{equation}
\xi_{\rm nn}=\tanh(K+2U)=\frac{1-a^2}{6a-1-a^2},\qquad
\theta_{AB}=\frac{1-\xi_{\rm nn}}{4}=\frac{3a-1}{2\,(6a-1-a^2)}
\label{eq:gbpc}
\end{equation}
(the two sides of the first equality agree numerically to ten digits). The
correlation reaches unity, and the probability of an unlike pair vanishes,
at $a=\tfrac13$, that is at $\beta_gJ=\tfrac12\ln3$, the top of the region of
degeneracy (Table~\ref{tab:deg}). There $U\to\infty$.

For $K>\tfrac12\ln3$ the map \eqref{eq:gbpU} has no fixed point. At large
$U$ one has $\tanh U\simeq1-2e^{-2U}$ and
$\tanh^3(K+U)\simeq1-6e^{-2K}e^{-2U}$, so that
\begin{equation}
U'-U\;\to\;K-\tfrac12\ln3>0 .
\label{eq:runaway}
\end{equation}
Every sweep of message passing increases $U$ by this amount ($0.0107$ per
sweep at $K=0.56$ and $0.0507$ at $K=0.60$ in a direct iteration). The
messages never converge, and the beliefs tend to the equal mixture of the two
ordered configurations of the plaquette. For a ring of $n$ sites on a lattice
in which every bond belongs to two rings the same argument gives
$\tanh U'=\tanh^{n-1}(K+U)$ and the loss of the fixed point at
$e^{2\beta J}=n-1$, that is $a_g=\tfrac12$, $\tfrac13$, $\tfrac15$ for the
triangle, the square and the hexagon, the values of
Refs.~\cite{VT2023meta,PaperII}.

\subsection{Negative probabilities}
The stationarity equations themselves do not lose their solution at
$\beta_g$. Equation~\eqref{eq:gbpc} holds for $a<\tfrac13$ as well, with
$\theta_{AB}<0$ and $\xi_{\rm nn}>1$. The same is true away from the centre.
The closed-form solution of Ref.~\cite{PaperII} is expressed through the
squares of the pair factors of the ring; on the boundary of the region of
degeneracy these squares pass through infinity and change sign, and inside
the region the formulas give a real set of numbers that is normalised,
consistent on the overlaps, and satisfies the equations, but is not a set of
probabilities. At $\beta J=0.60$, where the region is $|m|<0.807$, one finds
$\theta_{AB}=-0.067$ and $\xi_{\rm nn}=1.27$ at $m=0$, and
$\theta_{AB}=-0.042$, $\xi_{\rm nn}=1.17$ at $m=0.525$; the smallest
probability of a configuration of the plaquette is $-0.023$ and $-0.018$.
The equations meant here are those without logarithms,
\begin{equation}
\theta_{\rm plaq}\propto e^{-\beta E}
\prod_{\rm bonds}\theta_{\rm bond}^{1/2}\prod_{\rm sites}\theta_{\rm site}^{-1/4} .
\label{eq:nolog}
\end{equation}
They contain the probability of an unlike pair in integer powers only,
because a ring has an even number of unlike bonds, and the continued solution
satisfies them to $10^{-15}$. On the boundary of the region $\theta_{AB}$
passes through zero.

\emph{Within the plaquette approximation the region of degeneracy is thus
the set of densities and temperatures at which the stationary point of the
Kikuchi free energy lies outside the simplex of probabilities.} The minimum
of the free energy over the simplex exists in any case, as the minimum of a
continuous function on a compact set \cite{Schlijper1984}. In the region it
lies on the boundary of the simplex: it is the state with $\theta_{AB}=0$ and
$h=0$ of Refs.~\cite{VT2023meta,PaperII}, the flat segment of the isotherm.
On the boundary the multipliers diverge logarithmically, the case left open
in Ref.~\cite{YFW2005}.

What an algorithm returns in the region depends on its variables. Message
passing started from positive messages keeps them positive \cite{YFW2005}; it
cannot reach the continued solution, and the messages run away as in
Eq.~\eqref{eq:runaway}. A method that solves the fixed-point equations as
equations, in variables that are not confined to the simplex, finds the
continued solution and reports negative probabilities. A method that keeps
the probabilities positive and controls the step, as the present one does,
reports that there is no solution.

For larger basic clusters the branch that starts from a coexisting phase
turns in a fold while all probabilities are still positive, and a short
distance further ends at an edge, where the beliefs of a few classes of
configurations vanish (Secs.~\ref{sec:beyond} and~\ref{sec:meta24}). In the
language of messages a fixed point disappears at the fold by merging with
another one, and at the edge some messages diverge at a finite distance.
Beyond the edge the stationary points lie on a face of the domain of
probabilities: mixtures of two cluster states at a common finite field, a
continuum of fixed points. Negative probabilities are not needed to describe
them.

\subsection{Where the region is reached}
In a homogeneous ferromagnet at a given field the region is not reached. The
iteration is attracted by one of the coexisting phases, and for all sets of
Table~\ref{tab:deg} these lie outside the region. It is reached in three
situations.

(i) \emph{The state is constrained.} Examples are a given magnetisation
inside the binodal (Sec.~\ref{sec:deg}) and the symmetric state followed
below the critical temperature, as in Eq.~\eqref{eq:gbpU}; the latter is the
paramagnetic ansatz, in which the fields on the sites are set to zero
\cite{Dominguez2011}.

(ii) \emph{The set of regions contains an elongated region in all its
orientations.} This is the natural choice for an isotropic region graph, and
it moves the region of degeneracy across the coexistence curve
(Table~\ref{tab:degboth}). With the rectangles $2\times3$ in both
orientations there is no ordered solution at zero field for
$0.4244<\beta J<0.5091$, and with $3\times4$ for $0.4429<\beta J<0.4768$. In
these intervals GBP has no fixed point with positive beliefs in the ordered
phase, however it is iterated. On the simple cubic lattice the block
$2\times2\times3$ in three orientations has no solution at zero field for
$0.2171<K<0.2338$ (Sec.~\ref{sec:sc}). The remedy lies in the choice of the regions and not in the
algorithm: one orientation of the elongated region (Sec.~\ref{sec:which}).

(iii) \emph{The system is not homogeneous.} In a disordered or finite sample
the local magnetisation and correlations of a region are fixed by its
surroundings and not by a pure phase. A part of the sample whose couplings
are not frustrated is locally a ferromagnet. If its surroundings hold its
magnetisation below the spontaneous one, at a temperature below $T_g$, it is
in the conditions of the region of degeneracy.

\subsection{Non-positive quantities reported for GBP}
Three related observations are known to us. In the replica formulation
of the plaquette approximation for the Edwards--Anderson model the functions
that represent the messages are not positive definite, and in the spin-glass
phase they cannot be represented as populations of fields \cite{Rizzo2010}.
On single samples of the same model with couplings $\pm J$ message passing at
the plaquette level stops converging at $\beta J\simeq0.96$, and fixing the
gauge of the messages extends the range of convergence to
$\beta J\simeq1.2$; the authors relate the loss of convergence to the gauge
freedom of the messages and not to the approximation \cite{Dominguez2011}. In the contraction of
tensor networks the updates of GBP do not preserve the positive
semidefiniteness of the messages, the beliefs need not be positive
semidefinite, and there are ranges of parameters in which the iterations do
not converge; the same work notes that for positive factors the minimum of
the free energy may lie on the boundary of the feasible set instead of
satisfying the stationarity equations in its interior \cite{Tindall2026}.

The region of degeneracy gives these observations a common and elementary
setting. Already in the pure ferromagnet, for the same plaquette
approximation and without any disorder, there is a domain of local
conditions, known in closed form \cite{PaperII}, in which the stationarity
equations are solved only by a set of numbers some of which are negative,
while the minimum of the free energy lies on the boundary of the simplex,
where the messages are infinite. We suggest that the non-positive quantities
met in GBP are this continued solution, and that they appear when a part of
the system is driven into the region of degeneracy of the approximation in
use. This is a conjecture. What is shown here is the mechanism for
homogeneous states; no calculation for a disordered sample or for a tensor
network was made. A test on a sample of the Edwards--Anderson
model is left for a separate work.

The conjecture has consequences that can be checked. First, the region of
degeneracy begins well below the critical point of the approximation
($T_g=0.75\,T_c$ for the plaquette), so that above $T_g$ the difficulty is
not expected. For couplings of modulus $J$ this means
$\beta J<\tfrac12\ln3=0.549$; the loss of convergence reported in
Ref.~\cite{Dominguez2011} occurs at about $\beta J=0.96$. Second, for larger
regions $T_g$ approaches $T_c$ (Table~\ref{tab:deg}), so that enlarging the
regions narrows the interval of temperatures that is free of the difficulty;
Ref.~\cite{Tindall2026} remarks that larger regions can make convergence
harder. Third, the
difficulty belongs to the choice of regions and not to the algorithm: with an
elongated region in all orientations it reaches the equilibrium states
themselves, and it is removed by taking one orientation.

\section{Comparison with loop and cluster corrections to belief propagation}
\label{sec:bp-tn}

Belief propagation (BP) has become a standard tool for contracting tensor
networks \cite{TindallFE2026}. Its fixed point is the Bethe approximation,
and two families of systematic corrections are in use: the loop series
around the BP fixed point in its linked-cluster (polymer) form
\cite{MidhaZhang2025}, and the loop cluster expansion \cite{Gray2025}, in
which all loop clusters up to a size $C$ are closed under intersection and
weighted by counting numbers $c(r)=1-\sum_{a\supsetneq r}c(a)$. These counting
numbers are the M\"obius coefficients of the CVM. The difference from the CVM
is that each region is evaluated with the BP messages on its boundary: the
whole hierarchy is built around one point, the Bethe solution, and the
functional is not made stationary at each level.

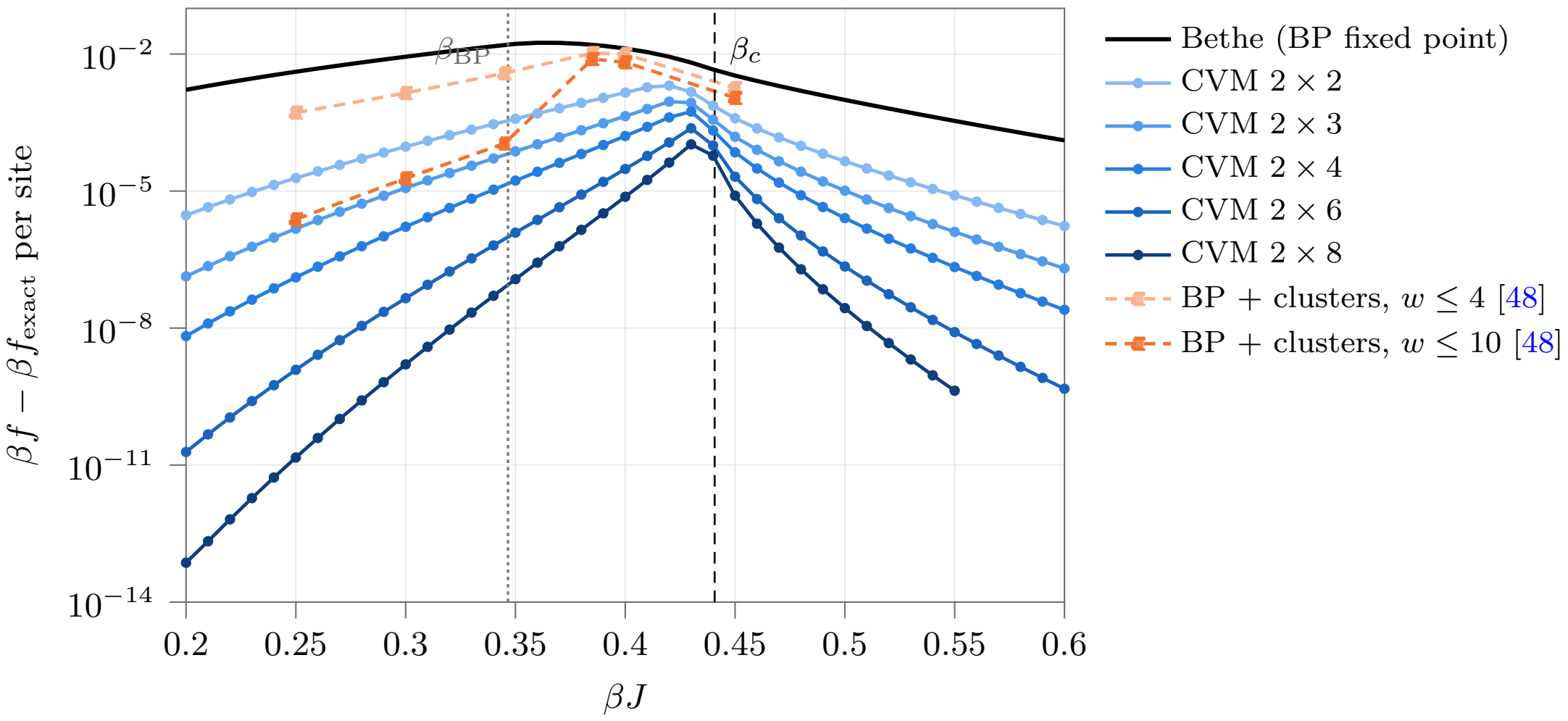
\begin{figure}[ht]
\centering
\begin{tikzpicture}
\begin{axis}[cvmplot, width=9.6cm, height=7.0cm, xmin=0.2, xmax=0.6, ymin=1e-14, ymax=1e-1, ymode=log, xlabel={$\beta J$}, ylabel={$\beta f-\beta f_{\rm exact}$ per site}, legend pos=outer north east, legend cell align=left, legend style={font=\scriptsize}, xticklabel style={/pgf/number format/.cd, fixed, precision=2}]
\addplot[black, line width=1.1pt] coordinates {(0.200,1.647e-03) (0.210,2.009e-03) (0.220,2.429e-03) (0.230,2.912e-03) (0.240,3.467e-03) (0.250,4.100e-03) (0.260,4.818e-03) (0.270,5.631e-03) (0.280,6.548e-03) (0.290,7.577e-03) (0.300,8.730e-03) (0.310,1.002e-02) (0.320,1.145e-02) (0.330,1.305e-02) (0.340,1.483e-02) (0.350,1.670e-02) (0.360,1.764e-02) (0.370,1.755e-02) (0.380,1.666e-02) (0.390,1.516e-02) (0.400,1.323e-02) (0.410,1.104e-02) (0.420,8.741e-03) (0.430,6.512e-03) (0.440,4.590e-03) (0.450,3.377e-03) (0.460,2.574e-03) (0.470,1.997e-03) (0.480,1.567e-03) (0.490,1.241e-03) (0.500,9.900e-04) (0.510,7.942e-04) (0.520,6.403e-04) (0.530,5.184e-04) (0.540,4.213e-04) (0.550,3.435e-04) (0.560,2.809e-04) (0.570,2.303e-04) (0.580,1.893e-04) (0.590,1.559e-04) (0.600,1.287e-04)};
\addlegendentry{Bethe (BP fixed point)}
\addplot[cvmrampa, mark=*, mark size=0.9pt] coordinates {(0.200,2.954e-06) (0.210,4.435e-06) (0.220,6.544e-06) (0.230,9.510e-06) (0.240,1.363e-05) (0.250,1.928e-05) (0.260,2.697e-05) (0.270,3.733e-05) (0.280,5.118e-05) (0.290,6.957e-05) (0.300,9.383e-05) (0.310,1.257e-04) (0.320,1.672e-04) (0.330,2.213e-04) (0.340,2.914e-04) (0.350,3.821e-04) (0.360,4.993e-04) (0.370,6.507e-04) (0.380,8.465e-04) (0.390,1.100e-03) (0.400,1.431e-03) (0.410,1.866e-03) (0.420,2.041e-03) (0.430,1.482e-03) (0.440,7.410e-04) (0.450,3.917e-04) (0.460,2.352e-04) (0.470,1.490e-04) (0.480,9.769e-05) (0.490,6.562e-05) (0.500,4.490e-05) (0.510,3.118e-05) (0.520,2.192e-05) (0.530,1.557e-05) (0.540,1.115e-05) (0.550,8.052e-06) (0.560,5.850e-06) (0.570,4.276e-06) (0.580,3.141e-06) (0.590,2.318e-06) (0.600,1.718e-06)};
\addlegendentry{CVM $2\times2$}
\addplot[cvmrampb, mark=*, mark size=0.9pt] coordinates {(0.200,1.354e-07) (0.210,2.274e-07) (0.220,3.740e-07) (0.230,6.036e-07) (0.240,9.579e-07) (0.250,1.497e-06) (0.260,2.308e-06) (0.270,3.514e-06) (0.280,5.291e-06) (0.290,7.886e-06) (0.300,1.165e-05) (0.310,1.707e-05) (0.320,2.483e-05) (0.330,3.590e-05) (0.340,5.165e-05) (0.350,7.398e-05) (0.360,1.056e-04) (0.370,1.505e-04) (0.380,2.143e-04) (0.390,3.053e-04) (0.400,4.361e-04) (0.410,6.263e-04) (0.420,9.079e-04) (0.430,8.566e-04) (0.440,3.655e-04) (0.450,1.543e-04) (0.460,7.994e-05) (0.470,4.490e-05) (0.480,2.652e-05) (0.490,1.622e-05) (0.500,1.019e-05) (0.510,6.535e-06) (0.520,4.263e-06) (0.530,2.821e-06) (0.540,1.888e-06) (0.550,1.277e-06) (0.560,8.718e-07) (0.570,5.997e-07) (0.580,4.153e-07) (0.590,2.894e-07) (0.600,2.028e-07)};
\addlegendentry{CVM $2\times3$}
\addplot[cvmrampc, mark=*, mark size=0.9pt] coordinates {(0.200,6.663e-09) (0.210,1.259e-08) (0.220,2.323e-08) (0.230,4.190e-08) (0.240,7.413e-08) (0.250,1.288e-07) (0.260,2.203e-07) (0.270,3.714e-07) (0.280,6.181e-07) (0.290,1.017e-06) (0.300,1.655e-06) (0.310,2.670e-06) (0.320,4.273e-06) (0.330,6.792e-06) (0.340,1.073e-05) (0.350,1.689e-05) (0.360,2.649e-05) (0.370,4.147e-05) (0.380,6.492e-05) (0.390,1.018e-04) (0.400,1.603e-04) (0.410,2.545e-04) (0.420,4.093e-04) (0.430,5.492e-04) (0.440,2.125e-04) (0.450,7.041e-05) (0.460,3.112e-05) (0.470,1.534e-05) (0.480,8.089e-06) (0.490,4.468e-06) (0.500,2.556e-06) (0.510,1.503e-06) (0.520,9.033e-07) (0.530,5.532e-07) (0.540,3.441e-07) (0.550,2.169e-07) (0.560,1.383e-07) (0.570,8.913e-08) (0.580,5.794e-08) (0.590,3.798e-08) (0.600,2.507e-08)};
\addlegendentry{CVM $2\times4$}
\addplot[cvmrampd, mark=*, mark size=0.9pt] coordinates {(0.200,1.935e-11) (0.210,4.694e-11) (0.220,1.103e-10) (0.230,2.520e-10) (0.240,5.610e-10) (0.250,1.220e-09) (0.260,2.599e-09) (0.270,5.432e-09) (0.280,1.116e-08) (0.290,2.259e-08) (0.300,4.509e-08) (0.310,8.892e-08) (0.320,1.735e-07) (0.330,3.355e-07) (0.340,6.438e-07) (0.350,1.228e-06) (0.360,2.333e-06) (0.370,4.420e-06) (0.380,8.374e-06) (0.390,1.591e-05) (0.400,3.041e-05) (0.410,5.879e-05) (0.420,1.159e-04) (0.430,2.365e-04) (0.440,9.983e-05) (0.450,2.060e-05) (0.460,6.681e-06) (0.470,2.541e-06) (0.480,1.063e-06) (0.490,4.753e-07) (0.500,2.233e-07) (0.510,1.091e-07) (0.520,5.501e-08) (0.530,2.849e-08) (0.540,1.509e-08) (0.550,8.155e-09) (0.560,4.483e-09) (0.570,2.502e-09) (0.580,1.415e-09) (0.590,8.102e-10) (0.600,4.690e-10)};
\addlegendentry{CVM $2\times6$}
\addplot[cvmrampe, mark=*, mark size=0.9pt] coordinates {(0.200,7.283e-14) (0.210,2.143e-13) (0.220,6.470e-13) (0.230,1.890e-12) (0.240,5.339e-12) (0.250,1.466e-11) (0.260,3.917e-11) (0.270,1.022e-10) (0.280,2.607e-10) (0.290,6.524e-10) (0.300,1.604e-09) (0.310,3.880e-09) (0.320,9.257e-09) (0.330,2.181e-08) (0.340,5.088e-08) (0.350,1.177e-07) (0.360,2.704e-07) (0.370,6.191e-07) (0.380,1.416e-06) (0.390,3.246e-06) (0.400,7.492e-06) (0.410,1.753e-05) (0.420,4.202e-05) (0.430,1.053e-04) (0.440,5.963e-05) (0.450,7.919e-06) (0.460,1.933e-06) (0.470,5.768e-07) (0.480,1.938e-07) (0.490,7.061e-08) (0.500,2.734e-08) (0.510,1.111e-08) (0.520,4.695e-09) (0.530,2.050e-09) (0.540,9.213e-10) (0.550,4.242e-10)};
\addlegendentry{CVM $2\times8$}
\addplot[cvmorange!55, densely dashed, mark=square*, mark size=1.4pt] coordinates {(0.250,5.200e-04) (0.300,1.400e-03) (0.345,3.800e-03) (0.385,1.050e-02) (0.400,1.000e-02) (0.450,1.800e-03)};
\addlegendentry{BP + clusters, $w\le4$ \cite{MidhaZhang2025}}
\addplot[cvmorange, densely dashed, mark=square*, mark size=1.4pt] coordinates {(0.250,2.400e-06) (0.300,1.900e-05) (0.345,1.100e-04) (0.385,7.800e-03) (0.400,6.600e-03) (0.450,1.100e-03)};
\addlegendentry{BP + clusters, $w\le10$ \cite{MidhaZhang2025}}
\addplot[black, densely dashed, line width=0.5pt, forget plot] coordinates {(0.4407,1e-14) (0.4407,1e-1)};
\addplot[black!55, densely dotted, line width=0.6pt, forget plot] coordinates {(0.3466,1e-14) (0.3466,1e-1)};
\node[anchor=north west, font=\scriptsize] at (axis cs:0.4407,5e-2) {$\beta_c$};
\node[anchor=north east, font=\scriptsize, text=black!60] at (axis cs:0.3466,5e-2) {$\beta_{\rm BP}$};
\end{axis}
\end{tikzpicture}
\caption{Error of the free energy per site against the Onsager solution,
square-lattice Ising model, $h=0$: Bethe approximation (BP fixed point),
cluster corrections to BP of weight $w\le4$ and $w\le10$
(Ref.~\cite{MidhaZhang2025}, read off their Fig.~4c), and the CVM with
rectangles $2\times n$. Vertical lines: the Bethe and the exact critical
points. For $2\times8$ the ordered branch was not computed at the largest
$\beta J$.}
\label{fig:bp-tn}
\end{figure}

We compare the two approaches on the case with an exact answer, the Ising
model on the square lattice at $h=0$. Figure~\ref{fig:bp-tn} shows the error
of the free energy per site, $\beta f-\beta f_{\rm exact}$, against the
Onsager solution for $0.20\le\beta J\le0.60$: the Bethe approximation (the BP
fixed point, the lower of the paramagnetic and the ordered branches), the
cluster corrections of weight $w\le4$ and $w\le10$ of
Ref.~\cite{MidhaZhang2025}, read off their Fig.~4c (their $f=-\ln Z/N$ is our
$\beta f$, and their BP curve agrees with our Bethe curve to the accuracy of
reading), and the CVM with the rectangles $2\times n$, $n=2,3,4,6,8$, solved
by the Newton--Krylov method of Sec.~\ref{sec:numerics}.

\begin{table}[ht]
\centering
\caption{Error of $\beta f$ per site against the exact solution, square-lattice
Ising model, $h=0$. BP + clusters: corrections up to weight 10 of
Ref.~\cite{MidhaZhang2025}, read off a figure (accuracy about $\pm0.1$
decade).}
\label{tab:bp-tn}
\begin{tabular}{lcccc}
\toprule
$\beta J$ & BP (Bethe) & BP + clusters, $w\le10$ & CVM $2\times2$ & CVM $2\times8$ \\
\midrule
0.25 & $4.1\times10^{-3}$ & $2.4\times10^{-6}$ & $1.9\times10^{-5}$ & $1.5\times10^{-11}$ \\
0.30 & $8.7\times10^{-3}$ & $1.9\times10^{-5}$ & $9.4\times10^{-5}$ & $1.6\times10^{-9}$ \\
0.40 & $1.3\times10^{-2}$ & $6.6\times10^{-3}$ & $1.4\times10^{-3}$ & $7.5\times10^{-6}$ \\
0.45 & $3.4\times10^{-3}$ & $1.1\times10^{-3}$ & $3.9\times10^{-4}$ & $7.9\times10^{-6}$ \\
\bottomrule
\end{tabular}
\end{table}

Two observations follow (Table~\ref{tab:bp-tn}).

\paragraph{Self-consistency.} Below the Bethe critical point
$\beta_{\rm BP}J=\tfrac12\ln2\approx0.347$ the corrections to BP converge
quickly; at weight 10 they are comparable to the rectangle $2\times3$.
Between $\beta_{\rm BP}$ and $\beta_cJ=0.4407$, where the BP fixed point
itself is qualitatively wrong (spurious order), the corrections up to weight
10 gain less than a factor of two over BP: an expansion around a poor point of
zeroth order has to repair a large error. Each level of the CVM is instead a
functional with its own stationary point, so that the error is set by the
size and shape of the basic cluster and is not inherited from the Bethe
solution. Already the plaquette $2\times2$ is three to five times more
accurate than the corrected BP in this range, and the strip $2\times8$ two to
three orders of magnitude; in the ordered phase the error of the CVM
decreases rapidly. The cost is a fraction of a second per point (below
$0.01$~s for $2\times2$--$2\times4$ and about $0.1$~s for $2\times6$ on a
laptop). Self-consistency has been part of the method from the outset
\cite{Kikuchi1951,YFW2005}; what limited its use is the poor convergence of
message iteration, which the Newton solver removes.

\paragraph{The plaquette as the baseline.} The first step beyond the pair
already does most of the work. The $2\times2$ plaquette has five unknowns, and
its equations are solved in closed form \cite{PaperII}: no iteration, no
messages, and a cost per point of the same order as that of BP itself. Yet its
free energy is more accurate than that of BP by a factor of about $200$ at
$\beta J=0.25$, $90$ at $0.30$ and $10$ at $0.40$--$0.45$
(Table~\ref{tab:bp-tn}); its critical point, $\beta_cJ=0.4123$, is much closer
to the exact $0.4407$ than the Bethe value $0.3466$; and between the Bethe and
the exact critical points, where BP orders spuriously, the bare plaquette beats
BP corrected by clusters up to weight ten. The natural zeroth approximation
for loopy graphs is therefore the plaquette and not the pair. In our view,
whoever uses BP on a lattice with short loops, whether to contract tensor
networks or for inference, should replace the pair (Bethe) approximation by the
plaquette and build any corrections on top of it.

\paragraph{Hierarchy of clusters.} In the loop cluster expansion the
hierarchy is set by one number, the cluster size $C$: rectangles, squares and
irregular loops enter together, the error oscillates with $C$, and a sequence
extrapolation is used \cite{Gray2025}. In the CVM the hierarchy is chosen:
strips $2\times n$, rectangles, zigzag clusters. Each step enlarges the
cluster in a known direction, $\beta_c(n)$ increases monotonically
(Sec.~\ref{sec:scaling}), and the excess of $\beta f$ at the exact critical
point decreases as $0.003/n^2$. Which clusters to add has to be understood
before they are added; self-consistency together with a controlled hierarchy
of clusters then gives monotonic, predictable convergence without
extrapolation (Sec.~\ref{sec:which}).

A comparison on identical regions---the loop cluster expansion restricted to
the rectangles $2\times n$ against the CVM with the same rectangles---would
separate the two effects; it is left for future work.

\section{New results obtained with the package}
\label{sec:findings}

The aim of this paper is the algorithm and the program. A solver that accepts
an arbitrary set of basic clusters, however, makes calculations possible that
were not made before, and several results of the preceding sections are, to
our knowledge, new. They are collected here.

\begin{enumerate}
\item \emph{Scaling along a series of clusters} (Sec.~\ref{sec:scaling}). The
strip series of Kikuchi and Brush is computed up to 22 sites and the zigzag
series up to 21. At the critical point the deviations of the pair
correlations from the exact solution decrease as $1/n$, and the magnetisation
follows a power law whose exponent, $0.1215$ in the variable $n$ and $0.127$
in the distance to the critical point, brackets the exact $1/8$; away from
the critical point the convergence is exponential with the exact correlation
length.
\item \emph{The interior of a cluster is bare} (Sec.~\ref{sec:etascaling}).
The effective fields of the interior sites of a basic cluster coincide with
the bare interaction parameters, as they must in the exact solution.
\item \emph{Which sets of clusters work} (Sec.~\ref{sec:which}). The overlap
identity \eqref{eq:overlap} and the first-order rule \eqref{eq:errrule} for
the error explain why a set made of two good approximations can be worse than
each of them, and why an elongated cluster must be taken in one orientation.
The same rule holds on the triangular and on the simple cubic lattice.
\item \emph{Triangular and simple cubic lattices} (Secs.~\ref{sec:tri}
and~\ref{sec:sc}). On the simple cubic lattice the classical approximations
are reproduced by the same program, and two isotropic sets of 23 and 20 sites
are introduced. On the triangular lattice a failing set is cured by a second
cluster.
\item \emph{The region of degeneracy} (Sec.~\ref{sec:deg}). The loss of the
solution at a given density inside the binodal is a fold of the branch that
starts from a coexisting phase, or an edge of the domain of cluster
probabilities reached at a finite distance and at a finite field; for the
strips $n\ge4$ the two follow each other closely. No line inside the binodal
is a line of zero field: all of them are boundaries of the loss of the
solution. The region is mapped for eight cluster sets along two paths; below
a second temperature the branch from the coexisting phase ends close to the
binodal. For the strip $2\times4$ the metastable structure is described
completely (Sec.~\ref{sec:meta24}): smooth mixture, expulsion of interfaces
from the cluster at the edge, and a flat face on which the approximation
builds the lever rule itself. The position of the region relative to the
critical point separates the working sets from the failing ones: for a
rectangle together with its rotated copy the region cuts the coexistence
curve, and for $2\times4+4\times2$ the disordered solution ends in a fold
beyond which lies a two-phase mixture inside the cluster. The natural
iteration gives no sign of the loss. For clusters of sixteen sites the
smallest probability at the loss reaches the rounding level of double
precision.
\item \emph{Generalised belief propagation} (Sec.~\ref{sec:gbp}). In the
language of messages the region of degeneracy is the place where no fixed
point with positive beliefs exists; for the plaquette the messages diverge
there, and the solution of the equations continues with a negative
probability of an unlike pair. For larger regions the failure of message
passing inside the binodal is the sign that the approximation has resolved
phase separation on the scale of its regions.
\item \emph{Loop and cluster corrections to belief propagation}
(Sec.~\ref{sec:bp-tn}). On the square-lattice Ising model the CVM with
$2\times n$ rectangles is compared with belief propagation and its cluster
corrections as used for tensor networks: between the Bethe and the exact
critical points the plaquette is three to five times more accurate than
belief propagation corrected up to weight ten, and $2\times8$ two to three
orders of magnitude. The plaquette, solved in closed form at the cost of
BP itself, should replace the pair approximation as the baseline.
\end{enumerate}

The results on the region of degeneracy are first results. They state a
problem whose study requires all that the package provides---the paths at a
fixed density, along the isotherm and through turning points, and the
assembled Jacobian---and, for the larger clusters, extended precision. For
the strip $2\times4$ the problem has been carried through
(Sec.~\ref{sec:meta24}), and the order in which this was done is the lesson
we draw from it: the structure of the solutions was first derived by
reasoning about what a cluster approximation can and cannot represent inside
the binodal, this made it possible to set up the calculation so that it
follows every branch, and the calculation then confirmed the picture. First
understand what is being computed and what the result should be, then
compute.

\section{Work in progress}
\label{sec:outlook}

The work on the package continues. Six extensions are planned, and one question is left open.

\emph{Interactions of arbitrary range.} The present version is restricted to
the nearest-neighbour pair interaction. The equilibrium conditions
$\Delta\eta_\nu=-\beta v_\nu$ hold for an interaction $v_\nu$ on any type of
subcluster of the basic cluster, so that pair interactions of second, third
and more distant neighbours and three- and four-site interactions enter
through the right-hand side alone.

\emph{Multicomponent systems.} For $M$ states per site the Hadamard matrix
of one site is replaced by the Helmert matrix of order $M$, and the equations
keep their form (Appendix~\ref{app:multi}). The numerical scheme with the
fast Jacobian is implemented for two states only and is to be extended to
$M>2$.

\emph{Larger blocks on the simple cubic lattice.} The blocks
$l\times m\times n$ generalise the rectangles of the square lattice
(Eq.~\eqref{eq:block3d}), so that the sequential enlargement and the scaling
with the cluster size carry over to three dimensions. The block
$3\times3\times2$ of 18 sites is computed here on one processor core; the
next blocks need more memory and a parallel version of the kernel. Our
hypothesis, which remains to be tested, is that with growing resources this
route leads to a record accuracy for the simple cubic lattice.

\emph{Other three-dimensional lattices.} The face-centred cubic lattice,
with the coordination number 12, and the body-centred cubic lattice are to be
added. A lattice enters the package only through its sites, bonds and point
group (Sec.~\ref{sec:geometry}), so that the algorithm does not change.

\emph{Kinetics.} The probabilities of the reaction clusters obtained by the
maximum-entropy extension give the rates of elementary mono- and bimolecular
stages in a non-ideal reaction system \cite{VT2023kin}, the rates of
adsorption and desorption in chemisorption and in physical adsorption
\cite{VT2024chem,VT2024phys}, and the transfer coefficients of label, mass and
momentum, also near the critical point \cite{VT2024transfer,VT2024crit}.
These calculations are to be included in the package.

\emph{Inhomogeneous systems.} The correlation factors can depend on the
position of the cluster \cite{VT2023het}. This covers sublattices (ordered
structures and non-uniform surfaces) and the transition region between vapour
and liquid with its surface tension \cite{VT2023st}.

\emph{The metastable region in detail.} In this paper the region inside the
binodal serves to illustrate the method; its full study is left to a
separate work. For $2\times4$ the points of path (i) in the middle of the
region were shown to be the limit of double precision of the $\xi$
parametrisation, not a loss of the solution (Sec.~\ref{sec:meta24}). We
expect the same for the dips of path (i) in the middle of the region for
$2\times5$, $2\times6$, $3\times3$ and the cross (Fig.~\ref{fig:degregion});
this has not been checked. A parametrisation in the logarithms of the
probabilities, which keeps the precision where some probabilities are very
small, is the tool for that study.

\section{Conclusion}

Written in the Hadamard basis, the cluster variation method for an arbitrary
set of basic clusters on any lattice reduces to three linear operations per
iteration---scattering the
correlation factors of the types into the clusters, the Hadamard transform to
probabilities, and the Hadamard transform of their logarithms---followed by
the collection of the net effective fields $\Delta\eta_\nu$, which must equal
the bare interactions. The arithmetic factors $\xi$ carry the consistency of
overlapping clusters; the geometric factors $\eta$ carry the equilibrium
conditions and, through their vanishing, the relation between small and large
clusters. The latter gives the maximum-entropy extension \eqref{eq:grow} and,
with it, an automatic procedure in which the cluster grows until the required
accuracy is reached. The procedure applies to any chain of clusters in which
each cluster is covered by smaller ones; the rectangles used here are only
its most transparent case. The same extension gives the probabilities of the
reaction clusters needed for the rates of elementary surface processes; this
is the subject of a later paper of the series.

The package \texttt{cvm-bulk} turns this scheme into a tool. A lattice and a
list of basic clusters are all that the user gives; orientations, overlaps,
M\"obius coefficients, types and tables follow from the lists of sites, on the
square, triangular and simple cubic lattices alike, and every table and
picture of this paper is produced by a script shipped with the package. The
accuracy is controlled from within, by the growth of the cluster: along a
series of clusters the cluster size acts as a finite-size scaling variable,
and the results converge to the exact ones where these are known. All calculations
of this paper ran on single cores of a laptop or of cloud machines. The work
parallelises without new ideas: the heavy part of every iteration is a set of
fast Walsh--Hadamard transforms of the cluster tables, which are independent
of each other and are themselves data-parallel, and different isotherms or
temperatures can be computed on separate cores.

A solver for arbitrary sets of clusters is also an instrument of research.
The results obtained with it are collected in Sec.~\ref{sec:findings}. Two of
them concern the method itself: the overlap identity with the first-order
rule for the error, which tells in advance which sets of clusters work, and
the region of degeneracy inside the binodal, whose position relative to the
critical point separates the working sets from the failing ones. For the
latter this paper gives first results and states the problem; its systematic
study, for which the package provides the paths and the Jacobian but which
requires extended precision for the larger clusters, is left for separate
work.

\section*{Acknowledgments}
This paper owes its existence to the encouragement of Andrea De Martino
(Politecnico di Torino); the author thanks him warmly for stimulating
discussions and for his constant support. The author is also grateful to
Yuri K.~Tovbin, his scientific supervisor in the early 1990s, for the
discussions from which this line of work grew and for the collaboration
renewed in 2018.

\appendix
\addtocontents{toc}{\protect\cvmtocappendix}
\makeatletter
\renewcommand{\@seccntformat}[1]{\ifcsname cvmprefix@#1\endcsname\csname cvmprefix@#1\endcsname\else\csname the#1\endcsname\quad\fi}
\newcommand{\cvmprefix@section}{Appendix \thesection.\quad}
\makeatother
\section{Multicomponent systems}
\label{app:multi}

For a lattice gas with $M$ states per site the local matrix $\mathbf{H}$ of
Eq.~\eqref{eq:H} is replaced by an $M\times M$ matrix $\mathbf{U}$ whose
columns are mutually orthogonal, $\mathbf{U}^{T}\mathbf{U}=M\mathbf{I}$, the
first column being constant. With $\D_\alpha=\mathbf{U}^{\otimes n_\alpha}$
one has $\D_\alpha^{T}\D_\alpha=M^{n_\alpha}\mathbf{I}$, and
Eqs.~\eqref{eq:xi}--\eqref{eq:dS}, \eqref{eq:Deta} and \eqref{eq:eq} keep
their form with $2^{n_\alpha}$ replaced by $M^{n_\alpha}$; a subcluster is now
labelled by assigning to every site one of the $M-1$ non-constant basis
functions or the constant one. Orthogonal bases of this kind for
multicomponent cluster expansions were introduced in Ref.~\cite{SDG1984}
as discrete Chebyshev polynomials and interpreted geometrically in
Ref.~\cite{CG1991}: the species are orthogonal vectors of length $\sqrt M$,
their common component along the diagonal $(1,\dots,1)$ gives the constant
column, and the rest lies in the hyperplane of the simplex of compositions.
Neither paper names the matrix or uses a fast transform. A convenient
real choice of $\mathbf{U}$ is the Helmert matrix, transposed and multiplied
by $\sqrt M$ so that its first column is constant and
$\mathbf{U}^{T}\mathbf{U}=M\mathbf{I}$; for $M=2$ it is $\mathbf{H}$, and
for $M=3$
\begin{equation}
\mathbf{U}=\begin{pmatrix}
1&\phantom{-}\sqrt{3/2}&\phantom{-}1/\sqrt2\\[2pt]
1&-\sqrt{3/2}&\phantom{-}1/\sqrt2\\[2pt]
1&0&-\sqrt2
\end{pmatrix}.
\end{equation}
For $M=3$ this matrix coincides with the Chebyshev basis of
Ref.~\cite{SDG1984} up to the order of the species and the sign of the last
column; for $M\ge4$ the two bases differ.

The statements of Secs.~\ref{sec:hadamard}--\ref{sec:consistency} carry over
to $M>2$. The numerical scheme,
including the fast Jacobian of Sec.~\ref{sec:jacobian}, has been implemented for $M=2$ only.

\section{Entropy formulas of the cluster sets}
\label{app:entropy}

The entropy per site of an approximation is $s=\sum_\alpha a_\alpha S_\alpha$,
where the clusters $\alpha$ are the basic clusters and their overlaps and the
M\"obius coefficients $a_\alpha$ are found by the package from the list of
basic clusters (Sec.~\ref{sec:cvmentropy}). For reference, this appendix
collects the formulas of the sets used in the paper, as printed by the
package: the function \texttt{cvm\_bulk.latex.entropy\_latex} writes them in
LaTeX with the pictures of the clusters, and \texttt{cluster\_tikz} gives the
picture of a single cluster (the method \texttt{entropy\_formula} prints the
same sums without pictures). A picture in square brackets
stands for the cluster of this shape in the orientation shown, the long side
of a rectangle being horizontal or vertical as drawn. For the symmetric sets
($2\times2$, $3\times3$, the star, the pair, and the like) a cluster that
has several orientations is shown once and its coefficient is the total over
the orientations; for the sets of two rectangles $m\times n+n\times m$ and for
the angle all orientations are written out term by term, each with its own
coefficient, so that the formula can be read directly as a list of
clusters. Sites that are not
nearest neighbours are joined by a dashed line.

\paragraph{General formulas.} For a rectangle (on the triangular lattice, a
parallelogram) $m\times n$ in one orientation the entropy is the mixed second
difference in both sizes,
\begin{equation}
s=S_{m\times n}-S_{m\times(n-1)}-S_{(m-1)\times n}+S_{(m-1)\times(n-1)} ,
\end{equation}
which for a strip reads $S_{2\times n}-S_{2\times(n-1)}-S_{1\times n}+
S_{1\times(n-1)}$ and for the square
$S_{n\times n}-2S_{n\times(n-1)}+S_{(n-1)\times(n-1)}$.

On the simple cubic lattice the natural generalisation holds: for a block
$l\times m\times n$ in one orientation the entropy is the mixed third
difference in the three sizes,
\begin{equation}
s=\sum_{i,j,k=0}^{1}(-1)^{i+j+k}\,S_{(l-i)\times(m-j)\times(n-k)} ,
\label{eq:block3d}
\end{equation}
that is, eight terms: the block, the three blocks shortened by one layer and
the block shortened in all three directions with the signs $+,-,-$, and the
three blocks shortened in two directions with the sign $+$. This formula was
given at the end of Ref.~\cite{VT2022}. We have checked it against the
M\"obius coefficients found by the package for the blocks
$2\times2\times2$, $3\times2\times2$, $3\times3\times2$, $4\times3\times2$,
$3\times3\times3$, $4\times4\times2$ and $4\times3\times3$. For the cube it
is Kikuchi's $S_8-3S_4+3S_2-S_1$, and for $3\times3\times2$ it is the formula
of the 18-site approximation quoted in Sec.~\ref{sec:sc}. The blocks on the
simple cubic lattice are thus the direct counterpart of the rectangles on the
square lattice.

For the zigzag of
$2L+1$ sites along one diagonal in its two phases \cite{KikuchiBrush1967},
\begin{equation}
s=2S[W_L]-2S[N_L]-S[E_{L+1}]+S[E_L],
\end{equation}
where $W_L$ is the zigzag, $N_L$ the zigzag without its last site, and $E_k$
a row of $k$ sites along the diagonal. For a set $A$ taken together with its
rotated copy $B$ the formula follows from the overlap identity
\eqref{eq:overlap}; for example, the set of strips $2\times n+n\times 2$ has
$s=s[2\times n]+s[n\times 2]-s[2\times2]$, where each $s[\cdot]$ is the
one-orientation formula above (for $2\times2$ it is
$S_{2\times2}-S_{1\times2}-S_{2\times1}+S_{1}$).

For the triangle tri($n$) with a side of $n$ sites on the triangular lattice,
in one orientation,
\begin{equation}
s=S_{{\rm tri}(n)}-2S_{{\rm tri}(n-1)}+S_{{\rm tri}(n-2)},\qquad n\ge2,
\label{eq:tri}
\end{equation}
where tri(1) is a site and tri(0) is absent. Indeed, the intersection of two
translated triangles of one orientation is again a triangle of the same
orientation, so that the overlaps are tri($n-j$), $j=1,2,\dots$, and
tri($n-j$) fits into tri($n$) in $N_j=\binom{j+2}{2}$ ways. The M\"obius
recursion $a_j=1-\sum_{i<j}a_iN_{j-i}$ with $a_0=1$ gives $a_1=-2$, $a_2=1$
and $a_j=1-(N_j-2N_{j-1}+N_{j-2})=0$ for $j\ge3$, because the second
difference of $\binom{j+2}{2}$ is unity. The numbers of sites, bonds and
elementary triangles in tri($k$) are $k(k+1)/2$, $3k(k-1)/2$ and $(k-1)^2$,
with the second differences 1, 3 and 2, so that the sum rules hold for
$n\ge3$. For both orientations of the triangle no general formula is seen:
the number of terms is 3, 5, 9, 12 for $n=2,\dots,5$. The trapezoid of two
rows of $n$ and $n-1$ sites and the row of $n$ hexagons, in one orientation,
have
\begin{equation}
s=S_{{\rm trap}(n)}-S_{{\rm trap}(n-1)}-S_{1\times(n-1)}+S_{1\times(n-2)},
\qquad
s=S_{3n+4}-S_{3n+1}-2S_{2n+2}+2S_{2n+1},
\end{equation}
where in the second formula the subscript is the number of sites.

\paragraph{Sum of the coefficients.} In terms of the statistical weights
$\Omega_\alpha=e^{S_\alpha}$ the entropy formula is a product, in which the
M\"obius coefficients are the powers \cite{VT2022}: the number of states
per site is
\begin{equation}
\omega=e^{s}=\prod_\alpha\Omega_\alpha^{\,a_\alpha};
\qquad\text{for example, for $2\times2$:}\quad
\omega=\frac{\Omega_{2\times2}\,\Omega_{1}}{\Omega_{1\times2}^{2}} .
\label{eq:omega}
\end{equation}
In the equal mixture of the two fully ordered states every cluster, a single
site included, has two configurations of probability $1/2$, so that
$\Omega_\alpha=2$ for all $\alpha$ and $\omega=2^{\sum_\alpha a_\alpha}$. The
exact number of states of this mixture is two for the whole lattice, that is,
one per site, so that the sum $\sum_\alpha a_\alpha$ should be zero. It is
zero for all sets listed
below except the pair approximation ($-1$ on the square and $-2$ on the
triangular lattice, that is, $1/2$ and $1/4$ of a state per site) and two
sets for which it is $+1$, two states per site: the angle in all
orientations (A$_3$ of Ref.~\cite{KikuchiBrush1967}) and the star K1 taken
alone. These two lose their disordered solution far above the critical
temperature, at $\beta J=0.2369$ and $0.2357$ (Sec.~\ref{sec:deg}); the star
together with the square has the sum zero and works. The role of the sum
follows from the behaviour of the CVM at $T\to0$ established in
Ref.~\cite{Schlijper1988} (Sec.~\ref{sec:which}): a positive sum makes the
equal mixture of the two ordered states the state of lowest free energy.

\paragraph{Square lattice.}
\begin{align*}
\text{pair (quasi-chemical):}\quad & 2\,S\bigl[\,\sqcluster[0.24]{0/0,1/0}\,\bigr] -3\,S[\bullet] \\[4pt]
\text{$2\times2$:}\quad & S\bigl[\,\sqcluster[0.24]{0/0,0/1,1/0,1/1}\,\bigr] -2\,S\bigl[\,\sqcluster[0.24]{0/0,1/0}\,\bigr] +S[\bullet] \\[4pt]
\text{$2\times3$, one orientation:}\quad & S\bigl[\,\sqcluster[0.24]{0/0,0/1,1/0,1/1,2/0,2/1}\,\bigr] -S\bigl[\,\sqcluster[0.24]{0/0,0/1,1/0,1/1}\,\bigr] -S\bigl[\,\sqcluster[0.24]{0/0,1/0,2/0}\,\bigr] +S\bigl[\,\sqcluster[0.24]{0/0,1/0}\,\bigr] \\[4pt]
\text{$2\times5$, one orientation:}\quad & S\bigl[\,\sqcluster[0.2]{0/0,0/1,1/0,1/1,2/0,2/1,3/0,3/1,4/0,4/1}\,\bigr] -S\bigl[\,\sqcluster[0.2]{0/0,0/1,1/0,1/1,2/0,2/1,3/0,3/1}\,\bigr] -S\bigl[\,\sqcluster[0.2]{0/0,1/0,2/0,3/0,4/0}\,\bigr] +S\bigl[\,\sqcluster[0.2]{0/0,1/0,2/0,3/0}\,\bigr] \\[4pt]
\text{$3\times3$:}\quad & S\bigl[\,\sqcluster[0.2]{0/0,0/1,0/2,1/0,1/1,1/2,2/0,2/1,2/2}\,\bigr] -2\,S\bigl[\,\sqcluster[0.2]{0/0,0/1,1/0,1/1,2/0,2/1}\,\bigr] +S\bigl[\,\sqcluster[0.2]{0/0,0/1,1/0,1/1}\,\bigr] \\[4pt]
\text{$3\times4$, one orientation:}\quad & S\bigl[\,\sqcluster[0.16]{0/0,0/1,0/2,1/0,1/1,1/2,2/0,2/1,2/2,3/0,3/1,3/2}\,\bigr] -S\bigl[\,\sqcluster[0.16]{0/0,0/1,0/2,1/0,1/1,1/2,2/0,2/1,2/2}\,\bigr] -S\bigl[\,\sqcluster[0.16]{0/0,0/1,1/0,1/1,2/0,2/1,3/0,3/1}\,\bigr] +S\bigl[\,\sqcluster[0.16]{0/0,0/1,1/0,1/1,2/0,2/1}\,\bigr] \\[4pt]
\text{$3\times3$ without a corner:}\quad & 4\,S\bigl[\,\sqcluster[0.2]{0/0,0/1,0/2,1/0,1/1,1/2,2/0,2/1}\,\bigr] -4\,S\bigl[\,\sqcluster[0.2]{0/0,0/1,0/2,1/0,1/1,1/2,2/1}\,\bigr] -2\,S\bigl[\,\sqcluster[0.2]{0/0,0/1,1/0,1/1,1/2,2/1,2/2}\,\bigr] -2\,S\bigl[\,\sqcluster[0.2]{0/0,0/1,1/0,1/1,2/0,2/1}\,\bigr] +4\,S\bigl[\,\sqcluster[0.2]{0/0,0/1,1/0,1/1,1/2,2/1}\,\bigr] \\[4pt]
& \quad -S\bigl[\,\sqcluster[0.2]{0/1,1/0,1/1,1/2,2/1}\,\bigr] +S\bigl[\,\sqcluster[0.2]{0/0,0/1,1/0,1/1}\,\bigr] \\[4pt]
\text{cross $4\times4$:}\quad & S\bigl[\,\sqcluster[0.16]{0/1,0/2,1/0,1/1,1/2,1/3,2/0,2/1,2/2,2/3,3/1,3/2}\,\bigr] -2\,S\bigl[\,\sqcluster[0.16]{0/1,1/0,1/1,1/2,2/0,2/1,2/2,3/1}\,\bigr] -2\,S\bigl[\,\sqcluster[0.16]{0/0,0/1,1/0,1/1,1/2,2/1,2/2}\,\bigr] +4\,S\bigl[\,\sqcluster[0.16]{0/0,0/1,1/0,1/1,1/2,2/1}\,\bigr] \\[4pt]
& \quad -S\bigl[\,\sqcluster[0.16]{0/1,1/0,1/1,1/2,2/1}\,\bigr] \\[4pt]
\text{K1 (star):}\quad & S\bigl[\,\sqcluster[0.24]{0/1,1/0,1/1,1/2,2/1}\,\bigr] -2\,S\bigl[\,\sqcluster[0.24]{0/0,1/0}\,\bigr] -2\,S\bigl[\,\sqdiag[0.24]{0/0,1/1}\,\bigr] +4\,S[\bullet] \\[4pt]
\text{K1 + $2\times2$:}\quad & S\bigl[\,\sqcluster[0.24]{0/1,1/0,1/1,1/2,2/1}\,\bigr] +S\bigl[\,\sqcluster[0.24]{0/0,0/1,1/0,1/1}\,\bigr] -4\,S\bigl[\,\sqcluster[0.24]{0/0,0/1,1/0}\,\bigr] +2\,S\bigl[\,\sqcluster[0.24]{0/0,1/0}\,\bigr] \\[4pt]
\text{zigzag, $L=1$ (B$_2$):}\quad & 2\,S\bigl[\,\sqcluster[0.24]{0/0,0/1,1/1}\,\bigr] -2\,S\bigl[\,\sqcluster[0.24]{0/0,0/1}\,\bigr] -S\bigl[\,\sqdiag[0.24]{0/0,1/1}\,\bigr] +S[\bullet] \\[4pt]
\text{zigzag, $L=2$ (B$_4$):}\quad & 2\,S\bigl[\,\sqcluster[0.24]{0/0,0/1,1/1,1/2,2/2}\,\bigr] -2\,S\bigl[\,\sqcluster[0.24]{0/0,0/1,1/1,1/2}\,\bigr] -S\bigl[\,\sqdiag[0.24]{0/0,1/1,2/2}\,\bigr] +S\bigl[\,\sqdiag[0.24]{0/0,1/1}\,\bigr] \\[4pt]
\text{zigzag, $L=3$:}\quad & 2\,S\bigl[\,\sqcluster[0.2]{0/0,0/1,1/1,1/2,2/2,2/3,3/3}\,\bigr] -2\,S\bigl[\,\sqcluster[0.2]{0/0,0/1,1/1,1/2,2/2,2/3}\,\bigr] -S\bigl[\,\sqdiag[0.2]{0/0,1/1,2/2,3/3}\,\bigr] +S\bigl[\,\sqdiag[0.2]{0/0,1/1,2/2}\,\bigr] \\[4pt]
\text{angle, all orientations (A$_3$):}\quad & S\bigl[\,\sqcluster[0.24]{0/0,0/1,1/0}\,\bigr] +S\bigl[\,\sqcluster[0.24]{0/0,1/0,1/1}\,\bigr] +S\bigl[\,\sqcluster[0.24]{0/1,1/0,1/1}\,\bigr] +S\bigl[\,\sqcluster[0.24]{0/0,0/1,1/1}\,\bigr] -3\,S\bigl[\,\sqcluster[0.24]{0/0,1/0}\,\bigr] -3\,S\bigl[\,\sqcluster[0.24]{0/0,0/1}\,\bigr] \\[4pt]
& \quad -S\bigl[\,\sqdiag[0.24]{0/0,1/1}\,\bigr] -S\bigl[\,\sqdiag[0.24]{0/1,1/0}\,\bigr] +5\,S[\bullet] \\[4pt]
\text{$2\times3+3\times2$ (A$_5$):}\quad & S\bigl[\,\sqcluster[0.24]{0/0,0/1,1/0,1/1,2/0,2/1}\,\bigr] +S\bigl[\,\sqcluster[0.24]{0/0,0/1,0/2,1/0,1/1,1/2}\,\bigr] -3\,S\bigl[\,\sqcluster[0.24]{0/0,0/1,1/0,1/1}\,\bigr] -S\bigl[\,\sqcluster[0.24]{0/0,1/0,2/0}\,\bigr] -S\bigl[\,\sqcluster[0.24]{0/0,0/1,0/2}\,\bigr] \\[4pt]
& \quad +2\,S\bigl[\,\sqcluster[0.24]{0/0,1/0}\,\bigr] +2\,S\bigl[\,\sqcluster[0.24]{0/0,0/1}\,\bigr] -S[\bullet] \\[4pt]
\text{$2\times4+4\times2$:}\quad & S\bigl[\,\sqcluster[0.2]{0/0,0/1,1/0,1/1,2/0,2/1,3/0,3/1}\,\bigr] +S\bigl[\,\sqcluster[0.2]{0/0,0/1,0/2,0/3,1/0,1/1,1/2,1/3}\,\bigr] -S\bigl[\,\sqcluster[0.2]{0/0,0/1,1/0,1/1,2/0,2/1}\,\bigr] -S\bigl[\,\sqcluster[0.2]{0/0,0/1,0/2,1/0,1/1,1/2}\,\bigr] -S\bigl[\,\sqcluster[0.2]{0/0,0/1,1/0,1/1}\,\bigr] -S\bigl[\,\sqcluster[0.2]{0/0,1/0,2/0,3/0}\,\bigr] \\[4pt]
& \quad -S\bigl[\,\sqcluster[0.2]{0/0,0/1,0/2,0/3}\,\bigr] +S\bigl[\,\sqcluster[0.2]{0/0,1/0,2/0}\,\bigr] +S\bigl[\,\sqcluster[0.2]{0/0,0/1,0/2}\,\bigr] +S\bigl[\,\sqcluster[0.2]{0/0,1/0}\,\bigr] +S\bigl[\,\sqcluster[0.2]{0/0,0/1}\,\bigr] -S[\bullet] \\[4pt]
\text{$3\times4+4\times3$:}\quad & S\bigl[\,\sqcluster[0.16]{0/0,0/1,0/2,1/0,1/1,1/2,2/0,2/1,2/2,3/0,3/1,3/2}\,\bigr] +S\bigl[\,\sqcluster[0.16]{0/0,0/1,0/2,0/3,1/0,1/1,1/2,1/3,2/0,2/1,2/2,2/3}\,\bigr] -3\,S\bigl[\,\sqcluster[0.16]{0/0,0/1,0/2,1/0,1/1,1/2,2/0,2/1,2/2}\,\bigr] -S\bigl[\,\sqcluster[0.16]{0/0,0/1,1/0,1/1,2/0,2/1,3/0,3/1}\,\bigr] \\[4pt]
& \quad -S\bigl[\,\sqcluster[0.16]{0/0,0/1,0/2,0/3,1/0,1/1,1/2,1/3}\,\bigr] +2\,S\bigl[\,\sqcluster[0.16]{0/0,0/1,1/0,1/1,2/0,2/1}\,\bigr] +2\,S\bigl[\,\sqcluster[0.16]{0/0,0/1,0/2,1/0,1/1,1/2}\,\bigr] -S\bigl[\,\sqcluster[0.16]{0/0,0/1,1/0,1/1}\,\bigr]
\end{align*}

\paragraph{Triangular lattice.}
\begin{align*}
\text{pair:}\quad & 3\,S\bigl[\,\tricluster[0.24]{0/0,1/0}\,\bigr] -5\,S[\bullet] \\[4pt]
\text{triangle:}\quad & 2\,S\bigl[\,\tricluster[0.24]{0/0,0/1,1/1}\,\bigr] -3\,S\bigl[\,\tricluster[0.24]{0/0,1/0}\,\bigr] +S[\bullet] \\[4pt]
\text{rhombus $2\times2$:}\quad & 3\,S\bigl[\,\tricluster[0.24]{0/0,0/1,1/0,1/1}\,\bigr] -4\,S\bigl[\,\tricluster[0.24]{0/0,0/1,1/1}\,\bigr] +S[\bullet] \\[4pt]
\text{hexagon:}\quad & S\bigl[\,\tricluster[0.2]{0/0,0/1,1/0,1/1,1/2,2/1,2/2}\,\bigr] -3\,S\bigl[\,\tricluster[0.2]{0/0,0/1,1/0,1/1}\,\bigr] +2\,S\bigl[\,\tricluster[0.2]{0/0,0/1,1/1}\,\bigr] \\[4pt]
\text{tri(3) + hexagon:}\quad & S\bigl[\,\tricluster[0.2]{0/0,0/1,1/0,1/1,1/2,2/1,2/2}\,\bigr] +2\,S\bigl[\,\tricluster[0.2]{0/0,0/1,0/2,1/1,1/2,2/2}\,\bigr] -6\,S\bigl[\,\tricluster[0.2]{0/0,0/1,1/0,1/1,2/1}\,\bigr] +3\,S\bigl[\,\tricluster[0.2]{0/0,0/1,1/0,1/1}\,\bigr] \\[4pt]
\text{two hexagons:}\quad & 3\,S\bigl[\,\tricluster[0.2]{0/0,0/1,1/0,1/1,1/2,2/0,2/1,2/2,3/1,3/2}\,\bigr] -6\,S\bigl[\,\tricluster[0.2]{0/0,0/1,0/2,1/0,1/1,1/2,2/1,2/2}\,\bigr] +S\bigl[\,\tricluster[0.2]{0/0,0/1,1/0,1/1,1/2,2/1,2/2}\,\bigr] +2\,S\bigl[\,\tricluster[0.2]{0/0,0/1,0/2,1/1,1/2,2/2}\,\bigr] \\[4pt]
\text{rhombus $3\times3$:}\quad & 3\,S\bigl[\,\tricluster[0.2]{0/0,0/1,0/2,1/0,1/1,1/2,2/0,2/1,2/2}\,\bigr] -2\,S\bigl[\,\tricluster[0.2]{0/0,0/1,1/0,1/1,1/2,2/1,2/2}\,\bigr] -6\,S\bigl[\,\tricluster[0.2]{0/0,0/1,1/0,1/1,2/0,2/1}\,\bigr] -4\,S\bigl[\,\tricluster[0.2]{0/0,0/1,0/2,1/1,1/2,2/2}\,\bigr] +12\,S\bigl[\,\tricluster[0.2]{0/0,0/1,1/0,1/1,2/1}\,\bigr] \\[4pt]
& \quad -3\,S\bigl[\,\tricluster[0.2]{0/0,0/1,1/0,1/1}\,\bigr] \\[4pt]
\text{three hexagons:}\quad & 2\,S\bigl[\,\tricluster[0.16]{0/0,0/1,0/2,1/0,1/1,1/2,1/3,2/1,2/2,2/3,3/2,3/3}\,\bigr] -3\,S\bigl[\,\tricluster[0.16]{0/0,0/1,1/0,1/1,1/2,2/0,2/1,2/2,3/1,3/2}\,\bigr] +S\bigl[\,\tricluster[0.16]{0/0,0/1,1/0,1/1,1/2,2/1,2/2}\,\bigr] \\[4pt]
\text{hexagon with side 3:}\quad & S\bigl[\,\tricluster[0.16]{0/0,0/1,0/2,1/0,1/1,1/2,1/3,2/0,2/1,2/2,2/3,2/4,3/1,3/2,3/3,3/4,4/2,4/3,4/4}\,\bigr] -3\,S\bigl[\,\tricluster[0.16]{0/0,0/1,0/2,1/0,1/1,1/2,1/3,2/0,2/1,2/2,2/3,3/1,3/2,3/3}\,\bigr] +2\,S\bigl[\,\tricluster[0.16]{0/0,0/1,0/2,1/0,1/1,1/2,1/3,2/1,2/2,2/3,3/2,3/3}\,\bigr] \\[4pt]
\text{rhombus $4\times4$:}\quad & 3\,S\bigl[\,\tricluster[0.16]{0/0,0/1,0/2,0/3,1/0,1/1,1/2,1/3,2/0,2/1,2/2,2/3,3/0,3/1,3/2,3/3}\,\bigr] -6\,S\bigl[\,\tricluster[0.16]{0/0,0/1,0/2,1/0,1/1,1/2,2/0,2/1,2/2,3/0,3/1,3/2}\,\bigr] -4\,S\bigl[\,\tricluster[0.16]{0/0,0/1,0/2,1/0,1/1,1/2,1/3,2/1,2/2,2/3,3/2,3/3}\,\bigr] -4\,S\bigl[\,\tricluster[0.16]{0/0,0/1,0/2,0/3,1/1,1/2,1/3,2/2,2/3,3/3}\,\bigr] \\[4pt]
& \quad +6\,S\bigl[\,\tricluster[0.16]{0/0,0/1,1/0,1/1,1/2,2/0,2/1,2/2,3/1,3/2}\,\bigr] +12\,S\bigl[\,\tricluster[0.16]{0/0,0/1,0/2,1/0,1/1,1/2,2/1,2/2,3/2}\,\bigr] +3\,S\bigl[\,\tricluster[0.16]{0/0,0/1,0/2,1/0,1/1,1/2,2/0,2/1,2/2}\,\bigr] -12\,S\bigl[\,\tricluster[0.16]{0/0,0/1,0/2,1/0,1/1,1/2,2/1,2/2}\,\bigr] \\[4pt]
& \quad +2\,S\bigl[\,\tricluster[0.16]{0/0,0/1,1/0,1/1,1/2,2/1,2/2}\,\bigr] \\[4pt]
\text{strip $2\times4$, one orientation:}\quad & S\bigl[\,\tricluster[0.2]{0/0,0/1,1/0,1/1,2/0,2/1,3/0,3/1}\,\bigr] -S\bigl[\,\tricluster[0.2]{0/0,0/1,1/0,1/1,2/0,2/1}\,\bigr] -S\bigl[\,\tricluster[0.2]{0/0,1/0,2/0,3/0}\,\bigr] +S\bigl[\,\tricluster[0.2]{0/0,1/0,2/0}\,\bigr] \\[4pt]
\text{triangle tri(4), one orientation:}\quad & S\bigl[\,\tricluster[0.2]{0/0,1/0,1/1,2/0,2/1,2/2,3/0,3/1,3/2,3/3}\,\bigr] -2\,S\bigl[\,\tricluster[0.2]{0/0,1/0,1/1,2/0,2/1,2/2}\,\bigr] +S\bigl[\,\tricluster[0.2]{0/0,1/0,1/1}\,\bigr]
\end{align*}

\paragraph{Simple cubic lattice.}
\begin{align*}
\text{cube:}\quad & S\bigl[\,\cubcluster[0.3]{0/0/0,0/0/1,0/1/0,0/1/1,1/0/0,1/0/1,1/1/0,1/1/1}\,\bigr] -3\,S\bigl[\,\cubcluster[0.3]{0/0/0,0/0/1,0/1/0,0/1/1}\,\bigr] +3\,S\bigl[\,\cubcluster[0.3]{0/0/0,0/0/1}\,\bigr] -S[\bullet] \\[4pt]
\text{star + cube:}\quad & S\bigl[\,\cubcluster[0.3]{0/0/0,0/0/1,0/1/0,0/1/1,1/0/0,1/0/1,1/1/0,1/1/1}\,\bigr] +S\bigl[\,\cubcluster[0.3]{0/1/1,1/0/1,1/1/0,1/1/1,1/1/2,1/2/1,2/1/1}\,\bigr] -3\,S\bigl[\,\cubcluster[0.3]{0/0/0,0/0/1,0/1/0,0/1/1}\,\bigr] -8\,S\bigl[\,\cubcluster[0.3]{0/0/0,0/0/1,0/1/0,1/0/0}\,\bigr] \\[4pt]
& \quad +12\,S\bigl[\,\cubcluster[0.3]{0/0/0,0/0/1,0/1/0}\,\bigr] -3\,S\bigl[\,\cubcluster[0.3]{0/0/0,0/0/1}\,\bigr] \\[4pt]
\text{$3\times3\times2$, one orientation:}\quad & S\bigl[\,\cubcluster[0.3]{0/0/0,0/0/1,0/1/0,0/1/1,0/2/0,0/2/1,1/0/0,1/0/1,1/1/0,1/1/1,1/2/0,1/2/1,2/0/0,2/0/1,2/1/0,2/1/1,2/2/0,2/2/1}\,\bigr] -2\,S\bigl[\,\cubcluster[0.3]{0/0/0,0/0/1,0/1/0,0/1/1,0/2/0,0/2/1,1/0/0,1/0/1,1/1/0,1/1/1,1/2/0,1/2/1}\,\bigr] -S\bigl[\,\cubcluster[0.3]{0/0/0,0/1/0,0/2/0,1/0/0,1/1/0,1/2/0,2/0/0,2/1/0,2/2/0}\,\bigr] +S\bigl[\,\cubcluster[0.3]{0/0/0,0/0/1,0/1/0,0/1/1,1/0/0,1/0/1,1/1/0,1/1/1}\,\bigr] \\[4pt]
& \quad +2\,S\bigl[\,\cubcluster[0.3]{0/0/0,0/1/0,0/2/0,1/0/0,1/1/0,1/2/0}\,\bigr] -S\bigl[\,\cubcluster[0.3]{0/0/0,0/1/0,1/0/0,1/1/0}\,\bigr]
\end{align*}

The two isotropic sets of 20 and 23 sites on the simple cubic lattice
(Fig.~\ref{fig:scclusters}) have 18 and 33 terms, with clusters from 20 to 7
and from 23 to 4 sites; they are printed by the package and are not
reproduced here. In both the sum of the coefficients is zero.

\end{document}